\documentclass[a4paper,11pt]{article}
\usepackage[T1]{fontenc}
\usepackage{tikz}
\usepackage{amsmath,amssymb,mathpazo,booktabs,enumitem,xcolor,microtype}
\usepackage[a4paper,margin=24mm,headheight=14pt,headsep=12pt]{geometry}
\usepackage{fancyhdr}\usepackage[colorlinks=true,urlcolor=teal,linkcolor=teal,citecolor=teal,bookmarksnumbered=true]{hyperref}
\definecolor{teal}{HTML}{00655D}\definecolor{navy}{HTML}{15374A}
\setlist{leftmargin=1.6em,topsep=3pt,itemsep=3pt,parsep=1pt}
\newcommand{\tagto}[2]{\hyperlink{dst.#1}{#2}}
\newcommand{\ct}[1]{\tagto{cite.r#1}{#1}}
\newcommand{\ci}[1]{\cite{r#1}}
\newcommand{\ttn}[1]{\tagto{theorem.#1}{#1}}
\newcommand{\thm}[1]{Theorem~\ttn{#1}}
\newcommand{\lem}[1]{Lemma~\ttn{#1}}
\newcommand{\co}[1]{Corollary~\ttn{#1}}
\newcommand{\app}[1]{Appendix~\tagto{appendix.#1}{#1}}
\newcommand{\sx}[1]{Section~\tagto{section.#1}{#1}}
\newcommand{\ssx}[1]{Section~\tagto{subsection.#1}{#1}}
\newcommand{\prop}[1]{Proposition~\tagto{theorem.#1}{#1}}
\newcommand{\eqn}[1]{\tagto{equation.#1}{(#1)}}
\newcommand{\sub}[2]{\subsection*{#1\quad #2}\hypertarget{dst.subsection.#1}{}\label{sec:subsection.#1}\addcontentsline{toc}{subsection}{#1~ #2}\nobreak\ignorespaces}
\newcommand{\sect}[2]{\section*{\color{navy}#1\quad #2}\markboth{#1\quad #2}{#1\quad #2}\hypertarget{dst.section.#1}{}\hypertarget{dst.appendix.#1}{}\label{sec:section.#1}\label{sec:appendix.#1}\addcontentsline{toc}{section}{#1~ #2}\nobreak\ignorespaces}
\newcommand{\statement}[2]{\par\addvspace{7pt}\noindent\hypertarget{dst.theorem.#1}{}\textbf{#2}\enspace\ignorespaces}
\newcommand{\stat}[3]{\statement{#1}{#2.}#3\par\addvspace{7pt}}
\hypersetup{pdftitle={Superpolylogarithmic Hardness and Approximation Algorithms for Directed Steiner Tree and Node-Weighted Group Steiner Tree},pdfauthor={Amir Belgi and Zeev Nutov}}

\newcommand{\lead}[1]{\par\addvspace{5pt}\noindent\textbf{#1}\enspace\ignorespaces}
\newcommand{\pf}{\par\addvspace{7pt}\noindent\textit{Proof.}\enspace\ignorespaces}

\newcommand{\OPT}{\mathrm{OPT}}\newcommand{\F}{\mathbb F}
\newcommand{\Yes}{\textnormal{\textsc{Yes}}}\newcommand{\No}{\textnormal{\textsc{No}}}
\newcommand{\eps}{\varepsilon}

\newcommand{\gap}{\par\smallskip\noindent}
\newcommand{\done}{\unskip\nobreak\hfill\penalty50\hskip.75em\hbox{$\square$}}
\begin{document}
\setlength{\abovedisplayskip}{5pt}\setlength{\belowdisplayskip}{5pt}
\setlength{\abovedisplayshortskip}{2pt}\setlength{\belowdisplayshortskip}{3pt}

\thispagestyle{plain}
\begin{center}
{\Large\bfseries\color{navy}Superpolylogarithmic Hardness and Approximation Algorithms\\
for Directed Steiner Tree and Node-Weighted Group Steiner Tree\par}
\medskip
\begin{tabular}{c@{\qquad}c}
\large Amir Belgi&\large Zeev Nutov\\
\small Independent Researcher, Israel&\small The Open University of Israel, Ra'anana, Israel
\end{tabular}
\end{center}
\begingroup\small\leftskip=19pt\rightskip=19pt
\centerline{\textbf{Abstract}}\vspace{4pt}
\par
In 1999 Charikar et al.\ gave a polynomial-time $O(k^\epsilon)$-approximation for Directed Steiner Tree (DST) with $k$ terminals for every fixed $\epsilon>0$. They asked whether a polylogarithmic approximation is possible in polynomial time. A ratio of $O(\log^2 k/\log\log k)$ is known in quasi-polynomial time.

Under the Satisfiability Hypothesis (SH) we rule out every deterministic polynomial-time polylogarithmic approximation for DST, even on unit-cost layered digraphs of maximum total degree three. Our elementary reduction detects a single missed Vertex Cover edge by parity without a PCP theorem. Fixing one history at each merge and counting paths by their first error gives a partial coverage bound. This extends the hardness to Node-Weighted Group Steiner Tree on chordal graphs with disjoint leaf groups.

For both problems on $n$ vertices, SH rules out ratio $2^{(\log n)^\alpha}$ in deterministic time $n^{O((\log n)^\beta)}$ for fixed $\alpha>0,\beta\ge0$ with $\alpha+\beta<1$. In polynomial time this excludes $2^{(\log n)^{1-\epsilon}}$ for every fixed $0<\epsilon<1$. For $k\le n$ terminals or groups the boundary is attainable for rational $0<\alpha\le1$. Under polynomial-clause CNF-ETH the exponent of $n$ needed for a polylogarithmic ratio is $\Theta(\log k/\log\log k)$. For DST we obtain ratio $O(j^2 k^{1/j})$ in time $n^{j+O(1)}$ for $1\le j\le\lceil\log k\rceil$.

Put $x=\log k$. On unit-cost layered digraphs of height at most $2^{x^\theta}$ for fixed rational $0<\theta<1$, the exponent drops to $\Theta(x^\theta/\log x)$. With indegree bounds, a polylogarithmic gap takes $\Theta(x^\theta/\log x)$ rounds of flow Lasserre and $2^{\Theta(x^\theta)}$ rounds of flow Sherali--Adams or either hierarchy on cuts. These bounds are unconditional. The exponential lower bound persists when cut Lasserre and flow Sherali--Adams must agree on every shared purchase moment.\par\endgroup
\sect{1}{Introduction}
In \textbf{Directed Steiner Tree} (DST) we buy arcs reaching $k$ distinct terminals from a root $s$ outside the terminal set. In \textbf{Node-Weighted Group Steiner Tree} we buy a connected vertex set containing $s$ and meeting $k$ groups in an undirected graph. Costs are nonnegative rationals, $n$ counts vertices and $\OPT$ denotes the minimum cost. A $\rho$-approximation returns a feasible solution of cost at most $\rho\OPT$ on feasible inputs. Logarithms are binary unless written $\ln$. In layered digraphs each arc advances one layer. Height counts transitions.

Charikar et al.~[\ct{13}, p.~89], building on Zelikovsky~\ci{52}, obtained $O(k^\eps)$ in time $n^{O(1/\eps)}$ for every fixed $\eps>0$. They asked whether polynomial time suffices for a polylogarithmic ratio. Randomized rounding~\ci{28} and a deterministic algorithm~\ci{26} give $O(\log^2 k/\log\log k)$ in quasi-polynomial time. Chalermsook et al.~\ci{12} asked the analogous question for vertex costs. For edge costs a polynomial-time polylogarithmic ratio has long been known~[\ct{25}, \ct{16}]. Recent deterministic bounds include $O(\log n\log k)$~\ci{30} and $O(\log^2(2k))$~\ci{6}.

We obtained the hardness tradeoff under the Satisfiability Hypothesis independently and concurrently with related work (\ssx{1.7}). Our later results determine the time exponent for a polylogarithmic ratio, its dependence on height, and the round thresholds for the flow and cut formulations.

\sub{1.1}{Two negative answers and a time tradeoff}
The \textbf{Satisfiability Hypothesis} (SH) of Stearns and Hunt~\ci{49} excludes deterministic time $2^{O(L^{1-\delta})}$ for CNF-SAT of bit length $L$ for every fixed $0<\delta<1$. Equivalently one may use fixed-power Weak ETH for 3-SAT in the number of variables~[\ct{42}, Theorem~2.4]. The subexponential algorithms in~\ci{42} do not save a fixed power.

\statement{1}{Theorem 1.} Under SH, neither DST nor Node-Weighted Group Steiner Tree admits a deterministic polynomial-time $O((\log n)^{c})$-approximation for any fixed $c>0$. For DST this holds on layered digraphs with unit costs, maximum total degree three, the root first and all terminals last. For vertex costs it holds on chordal graphs with disjoint groups of leaves and positive integer costs at most $k$.

A proposed cover of a graph may miss just one edge. We give that edge a chance of at least $1/4$ to expose the error in a parity test. The difficulty is that different terminals can use different covers and their paths can merge. We fix a history at each merge before asking which parity answer was wrong. This bounds the number of terminals reached per unit of cost, even when only a fraction are reached. The same count applies after replacing paths by paid vertices.

\statement{2}{Theorem 2.} Assume SH. For both problems and every fixed $\alpha>0, \beta\ge0, \alpha+\beta<1$, no deterministic algorithm achieves ratio $2^{(\log n)^{\alpha}}$ in time $n^{O((\log n)^{\beta})}$. This holds with the restrictions of Theorem~\ttn{1} and $\log k=\Theta(\log n)$.

In particular, under SH no deterministic polynomial-time algorithm achieves ratio $2^{(\log n)^{1-\varepsilon}}$ for any fixed $0<\varepsilon<1$. Appendix~\tagto{appendix.A}{A} obtains the whole tradeoff by replacing the parity tests with polynomial evaluations in the same graph. A prefix takes $O(\log k)$ bits, which keeps the two logarithms comparable. The proofs of Theorems~\ttn{1} and \ttn{2} use neither the sum-check nor the longer-address encoding introduced later.

For either problem, Appendix~\tagto{appendix.B}{B} attains the boundary $\beta=1-\alpha$ for fixed rational $0<\alpha\le1$ and $k\le n$. For a hypothetical polynomial-time polylogarithmic approximation, the elementary parity proof gives a SAT algorithm in time $2^{O(L^{7/8})}$. The polynomial proof gives $2^{L^{1/2+o(1)}}$ without using a PCP theorem.

\sub{1.2}{What changes at degree three?}

For vertex costs a bound on the maximum degree already gives a positive result. In the budgeted problem we maximize the number of groups met by a connected set containing $s$ within the budget. A ratio $\rho$ guarantees at least $1/\rho$ of optimum coverage within that budget.

\statement{3}{Theorem 3.} One deterministic polynomial-time algorithm achieves ratios $O(F\log^{2}(2k))$ for Node-Weighted Group Steiner Tree and $O(F\log(2k))$ for its budgeted version. One may take $F=1+\Delta$ for maximum degree $\Delta$. For a graph $H_{0}$ with $r\ge2$ vertices and $t$ edges one may also take
\[ F=\begin{cases}r\sqrt{\log(2+t/r)}&\text{if the graph has no $H_0$ minor},\\r+t&\text{if it contains no subdivision of $H_0$}.\end{cases}\]

The algorithm needs no knowledge of $H_{0}$.

Both logarithmic exponents are tight up to $\varepsilon$ on subcubic trees under the assumption in~[\ct{31}]. Section~\tagto{section.8}{8} proves the theorem by giving a walk a short list of possible return vertices. If a parent is missing, the walk visits several branches before paying once to return.

\textbf{Induced subgraphs and costs.} Suppose the input excludes each member of a fixed finite family as an induced subgraph and has at most $D(n)$ distinct positive costs, where $D$ is computable and nondecreasing. Under $\mathrm{FPT}\ne\mathrm{W}[1]$, both vertex-cost problems admit deterministic polynomial-time polylogarithmic approximation exactly when $D$ is bounded or the family contains a forest with at most one vertex of degree at least three per component. Section~\tagto{section.7}{7} proves this and the corresponding threshold for DST with at most $n^{D(n)}$ simple paths from the root to terminals.

\sub{1.3}{Faster approximation for Directed Steiner Tree}
For $k\ge4$ put $H(k)=\log k/\log\log k$ and $H=\lceil H(k)\rceil$.
\stat{4}{Theorem 4}{For $2\le k\le n$ and every integer $1\le j\le\lceil\log k\rceil$, DST admits a deterministic $O(j^2 k^{1/j})$-approximation in time $n^{j+O(1)}$, with the additive constant independent of $j$.}
\noindent Hajiaghayi and Yun~[\ct{30}, Theorem~12.3] obtain $O(j^3 k^{1/j})$ in the same time. \app{B} gives a short proof for time $n^{O(j)}$ and transfers the guarantee to vertex costs. \app{C} obtains the leading coefficient one in the exponent and extends the guarantee to integer submodular quotas. For every fixed $\eps>0$ the ratio is $O_\eps((\log k)^{2+\eps}/(\log\log k)^2)$ in time $n^{O_\eps(H)}$.

\sub{1.4}{How much time does a polylogarithmic ratio require?}
\thm{2} still permits a running time of $n^{O(\log k/(\log\log k)^2)}$. Hajiaghayi and Yun~[\ct{30}, Section~22] ask for the right power of $\log\log k$. Under the following hypothesis we determine the entire exponent up to a constant factor.

\lead{Polynomial-clause CNF-ETH.}For some constants $d>1$, $\rho>0$, satisfiability on $N$ variables with at most $N^d$ clauses of arbitrary width cannot be decided in time $O(2^{\rho N})$~[\ct{38}, Hypothesis~2.11]. We may increase $d$ if needed. For all constants $a,\eps>0$, counting satisfying assignments of formulas with at most $aN$ clauses of arbitrary width takes $O(2^{\eps N})$ time~[\ct{38}, Proposition~6.1]. Clauses are sets of literals. We abbreviate the polynomial-clause hypothesis to CNF-ETH.

\stat{5}{Theorem 5}{Assume polynomial-clause CNF-ETH. For each fixed $c>0$, neither problem admits a deterministic $O((\log n)^c)$-approximation in time $n^{o(H)}$, even with the restrictions of \thm{1}. For vertex costs one may impose diameter four, root eccentricity three and $O(H)$ distinct costs.}
\noindent Thus for $k\le n$ the exponent needed for some polylogarithmic ratio has order $\Theta(H)$. Both \thm{4} and the earlier $O(j^3 k^{1/j})$ guarantee suffice for this upper bound.

\lead{Why this exponent?}Split the variables into $h$ blocks. A path chooses a partial assignment in each block and uses one sum-check to claim that the number of unsatisfied clauses is zero. Charge a terminal to its first false block answer. If all block answers are correct, a false initial sum must first agree with the true sum at some round. A polynomial root bound limits the challenges that can cause this first agreement.

The decisive distinction is between the record stored at a vertex and the label requested by a terminal. A long record is affordable in the graph. Keeping the label short gives $\log n=\Theta(N/h)$ and $\log k=\Theta(h\log N)$ for $h=\lceil N^{1/4}\rceil$, hence $H=\Theta(h)$ and $H\log n=\Theta(N)$. Sections~\tagto{section.9}{9}--\tagto{section.10}{10} prove the count and the encoding. \sx{11} treats other ratios and terminal counts. In particular, \thm{26} gives a product lower bound along arbitrarily large pairs $(n,k)$ within a specified range. The proof chooses these pairs.

\lead{Scope of the reductions.}The parity and polynomial-evaluation reductions proving Theorems~\ttn{1} and~\ttn{2} are elementary and use no PCP theorem. Neither does the sum-check proof of \thm{5}. The auxiliary reduction in \lem{27}, used for the product bound and \co{28}, invokes a PCP theorem and parallel repetition.

\lead{Conventions.}Running times allow a polynomial factor in the input length with absolute exponent. For each lower bound on algorithms, the corresponding randomized hypothesis gives the same exclusion for success probability at least $2/3$ on every feasible instance and worst-case time over random tapes.

\sub{1.5}{How much does height help?}
With arbitrary prices even $aH$ transitions suffice for the time lower bound of \thm{5}, for every fixed $a>0$ (\co{30}). At unit costs a short path is cheap. We exploit this by varying the number of terminals sought at each iteration.

\stat{6}{Theorem 6 (Unit costs and height)}{Put $x=\log k$, $k\ge4$. For unit-cost layered DST of height $D_h$ the ratio in \thm{4} improves to $O(j^2\min\{D_h,k\}^{1/j})$ in the same time. Fix rational $0<\theta<1$ and restrict $D_h\le 2^{x^\theta}$. The following bounds hold for deterministic algorithms.}
\begin{enumerate}[label=\textit{(\roman*)}]
\item \textit{Under polynomial-clause CNF-ETH no $O((\log n)^c)$-approximation takes time $n^{o(x^\theta/\log x)}$ for any fixed $c>0$. For every fixed $\eps>0$ we obtain ratio $O_{\theta,\eps}(x^{2\theta+\eps}/(\log x)^2)$ in time $n^{O_{\theta,\eps}(x^\theta/\log x)}$.}
\item \textit{Under SH, ratio $2^{x^\alpha}$ in time $n^{O((\log n)^\beta)}$ is impossible for fixed $\alpha>0$, $\beta\ge0$ with $\alpha+\beta<\theta$. For rational $0<\alpha\le\theta$ the boundary $\beta=\theta-\alpha$ is attainable.}
\end{enumerate}
\noindent\textit{Both lower bounds hold with maximum total degree three, the root first, all terminals last and $\log k=\Theta(\log n)$.}

\gap The proof is in \ssx{11.6}. At unit costs the upper bounds require only that some optimum has its branches within distance $D_h$ of $s$, counting internal terminals as branches. Private tails can be arbitrarily long. For a supplied integer $D_b\ge2$, \prop{33} gives ratio $1+\ln D_b$ in time $2^{O(D_b)}n^{O(1)}$, polynomial for $D_b=O(\log n)$. Propositions~\tagto{theorem.32}{32} and~\tagto{theorem.33}{33} both extend to weighted graphs.

\lead{Which relaxation captures the time bound?}For the height class of \thm{6} we determine the number of rounds needed for a polylogarithmic gap, without a complexity assumption. Both formulations have indegree bounds. All lower bounds hold at maximum total degree three.
\par\smallskip
\noindent\begin{tabular*}{\linewidth}{@{\extracolsep{\fill}}lcc@{}}
\toprule
Formulation & Lasserre & Sherali--Adams\\\midrule
Flow & $\Theta(x^\theta/\log x)$ & $2^{\Theta(x^\theta)}$\\
Cut & $2^{\Theta(x^\theta)}$ & $2^{\Theta(x^\theta)}$\\\bottomrule
\end{tabular*}

\gap For flows we keep only a few layers of each path. Positivity of one square bounds the charge to a shared arc across all histories (\thm{62}). Theorems~\ttn{64} and~\ttn{66} give lower bounds. In particular, after $\lfloor x^\beta\rfloor$ flow Lasserre rounds, $0<\beta<\theta$, the worst gap is $2^{x^{\theta-\beta+o(1)}}$.

One graph witnesses both exponential lower bounds (\thm{67}). The moments of a single purchase distribution satisfy cut Lasserre and extend to flow Sherali--Adams. We route small sets of terminals in distinct copies. Parity hides the entrances used at merges. \lem{69} lets us buy the paid arcs of each route while preserving the observed purchase law when its terminal is forgotten.

\sub{1.6}{The ratio at the optimal time exponent}
Hajiaghayi and Yun~[\ct{30}, Theorem~12.4 and Section~22] attain $O_\eps(H\log k)$ in time $n^{O_\eps(H(\log k)^\eps)}$. They ask whether $O(H\log k)$ is possible in $n^{O(H)}$ time and whether shorter descriptions can preserve their LP second moment bound.

On unit-cost layered digraphs of height at most $2^{(\log k)^\theta}$ for fixed rational $0<\theta<1$, \thm{6}(i) gives $o(H\log k)$ by taking $\eps<2(1-\theta)$. \app{E} gives other sufficient conditions. One is at most $n^{(\log k)^{1-\eps}}$ simple root-to-terminal paths for fixed $0<\eps<1$. Another is a partition of some compressed optimum into $2^{O(H)}$ rooted subtrees of height $O(H)$, in particular if there are only $2^{O(H)}$ branch vertices after adding private sinks. A separate condition allows at most $2^{O(H)}$ nonleaves of input indegree at least two. We can mix different pieces or exempt a few expensive edges per path.

For the second question, \app{F} gives sharp bounds for explicit trees with separate occurrences fixed before costs. For $n>k^2$, $1\le J\le\log k$ and LP value required to be at most $\OPT$, the optimal worst-case size at joint depth at most $J$ is $n^{\Theta(Jk^{1/J})}$. Costs in $\{1,2\}$ suffice for the lower bound. The upper bound preserves the second moment guarantee for all nonnegative costs. We also quantify the effect of allowing a loss and of choosing an expansion after seeing the costs. Both questions remain open in general.

\sub{1.7}{Related work and guide to the proofs}
\lead{Independent and concurrent work.}We obtained the original hardness results~\ci{9} independently and concurrently with work on DST and Santa Claus by Azar, Panigrahi and Vardi~\ci{3}, Bamas, Laekhanukit, Li and Rohwedder~\ci{4}, Hajiaghayi and Yun~\ci{30}, W.~Li~\ci{37}, and Shah and Viswanathan~\ci{48}. Azar et al.\ submitted their preprint a few hours before ours on December 18, 2026. They give the range $\alpha+\beta<2/3$ and announce related vertex-cost hardness. Hajiaghayi and Yun~[\ct{30}, Theorem~11.2] give the DST tradeoff of \thm{2} in their second version of December 17, 2026. W.~Li~[\ct{37}, Theorem~1.9] also gives this tradeoff. Bamas et al.\ relate DST to Santa Claus and Directed Telephone Multicast. Hajiaghayi and Yun~[\ct{30}, Theorem~8.1] count by the first flag with one history per vertex, including partial coverage. Shah and Viswanathan~[\ct{48}, Theorem~6 and Lemma~9] use a first false claim on unit-cost DAGs.

\lead{Subsequent results.}Our first version contained the Vertex Cover reduction, the SH tradeoff and the transfer to chordal graphs with disjoint leaf groups. We subsequently added the algorithms, structural classifications, tight time exponent, height bounds and hierarchy results. Our sum-check uses ideas of W.~Li~\ci{37}, Ragavan~\ci{45} and Liu~\ci{39}. For the relation to~[\ct{30}, Corollary~18.3] and their encoding see Sections~\tagto{subsection.G.2}{G.2} and~\tagto{subsection.G.5}{G.5}.

\lead{Earlier bounds.}See~[\ct{18}, \ct{35}] for the DST question. Halperin and Krauthgamer~\ci{31} excluded polynomial-time $\log^{2-\eps}n$ approximations unless NP has quasi-polynomial-time Las Vegas algorithms. Grandoni et al.~\ci{28} give matching quasi-polynomial-time hardness under the Projection Games Conjecture and $\mathrm{NP}\not\subseteq\bigcap_{0<\eta<1}\mathrm{ZPTIME}(2^{n^\eta})$. The flow LP has gaps $\Omega(\sqrt{k})$ for $k$ polylogarithmic in $n$~\ci{53} and $\Omega(n^{0.0418})$~\ci{36}. For related results see~[\ct{20}, \ct{24}, \ct{15}].
\par\medskip
{\small\noindent
\begin{tabular*}{\linewidth}{@{\extracolsep{\fill}} lrl @{}}
\toprule
\textbf{Proofs in the main text}&\textbf{Page}&\textbf{Appendices and first pages}\\
\midrule
Parity and partial coverage, \S\S2--5&\pageref{sec:section.2}& A\quad SAT tradeoff (\pageref{sec:appendix.A})\\
Vertex costs and diameter, \S6&\pageref{sec:section.6}& B--C\quad Algorithms (\pageref{sec:appendix.B}, \pageref{sec:appendix.C})\\
Structural restrictions, \S\S7--8&\pageref{sec:section.7}& D\quad Applications (\pageref{sec:appendix.D})\\
Sum-check and encoding, \S\S9--10&\pageref{sec:section.9}& E\quad Special cases (\pageref{sec:appendix.E})\\
Time and terminal counts, \S11&\pageref{sec:section.11}& F\quad Explicit expansions (\pageref{sec:appendix.F})\\
Height and distances, \S\S11.4--11.7&\pageref{sec:subsection.11.4}& G\quad Diameter and hierarchy gaps (\pageref{sec:appendix.G})\\
\bottomrule
\end{tabular*}\par}

\sect{2}{From a vertex cover to a partition}

We first prove Theorem~\ttn{1}. The test has two jobs. A fixed bad cover should pass few tests. A path that changes an answer to pass a test should lose access to most of the labels requested by terminals. We give the two arguments separately.

A direct reduction from Vertex Cover illustrates the difficulty. For a graph with $q$ edges, put an arc from a new root to each vertex and, for each edge, arcs from its two ends to a new terminal. All arcs cost one. The chosen neighbors of the root must cover the edges, and each terminal needs one final arc. Conversely a cover and one such arc per edge suffice. Thus $\OPT_{\rm DST}=q+\OPT_{\rm VC}$. A difference of one in cover size may give a ratio arbitrarily close to one. We use the special form of the covers coming from $3$-SAT to amplify this difference.

Convert a CNF formula of bit length $L$ to $3$-SAT with $O(L)$ clauses and variables. Split a long clause by replacing $A\vee B$ by $(A\vee y)\wedge(\bar y\vee B)$ with a fresh variable until all clauses are short. Repeat literals in short clauses, omit unused variables and handle empty clauses or an empty formula directly. Write \Yes{} and \No{} for the satisfiable and unsatisfiable cases.

For each variable put an edge between its two literals. For each clause put a triangle on its three occurrences. Join each occurrence to its literal in the variable pair. Call these last edges \textbf{links}, and denote their set by $E$, of size $m$. Occurrences give different links even when their literals coincide.

If there are $N$ variables and $a$ clauses, then $m=3a$. The disjoint pairs and triangles need at least $N+2a$ vertices in any cover. Equality forces one vertex per pair and two per triangle.

A vertex cover with one vertex per pair and two per triangle leaves a true occurrence out of each triangle if we declare the selected literal in every pair true. Indeed, the omitted occurrence's link must be covered at its variable end. Conversely a satisfying assignment gives this cover by omitting a true occurrence in each clause.

Distribute the pairs and triangles cyclically among $h$ stages, keeping each intact. A stage chooses one literal per pair and takes all links at that literal. Each triangle takes any subset of at most two of its links. The \textbf{choice} $F_{i}$ is the union of the links taken at stage $i$. Its list can be generated in $2^{O(m/h+1)}\mathrm{poly}(m)$ time, with two options per pair and seven per triangle.

\statement{7}{Lemma 7.} In \Yes{} the choices can partition $E$. In \No{} every sequence of choices misses a link, even if overlaps are allowed.

\pf Let the pairs take the true occurrences under a satisfying assignment. The triangles can take exactly the remaining links since each has at most two false occurrences. Conversely, if the choices cover $E$, every triangle omits a link covered by a pair. Declaring the selected literal of each pair true satisfies all clauses.\done

\sect{3}{Parity tests and short records}

Set $h=\lceil m^{1/8}\rceil$ and $p=2h^{4}$. Name the links by distinct pairs $a<b$ of points in $[p]$, possible since $\binom p2\ge m$. Identify a set of links $F$ with its strictly upper triangular binary matrix. For a subset of points with indicator $x, x^{\top}Fx$ is the parity of the number of its internal links.

A \textbf{test} is a list of $h$ nonzero vectors $x_{j}\in\mathbb{F}^{p}_{2}$, with repetitions allowed. There are $M=(2^{p}-1)^{h}$ tests. Stage $i$ proposes a row of bits $u_{ij}$. A reply is \textbf{legal} if each column sums to $x^{\top}_{j}Ex_{j}$ over $\mathbb{F}_{2}$. The answer in that row is \textbf{correct} if $u_{ij}=x^{\top}_{j}F_{i}x_{j}$ for every $j$. We can check legality without knowing the choices.

\statement{8}{Lemma 8.} A partition passes every test with correct replies. A sequence missing a link passes at most a fraction $\eta=(3/4)^{h}$.

\pf A partition gives the required column sums by linearity. If a sequence misses $a<b$, fix all coordinates except $x_{a},x_{b}$ in one column. Add the four parity equations obtained by varying those coordinates. Every other monomial cancels. The missed pair contributes one on the right and zero on the left. At least one equation fails. Removing the zero vector, which passes, can only increase the failure fraction. The columns are independent.\done

\textbf{Example.} For a triangle with three identical literal labels, name its links by $(1,2),(1,3),(2,3)$. If only the first is taken, the question on all three points passes because the two missed links cancel. The question on $\{1,3\}$ fails. The four-equation argument finds a constant failure rate without having to locate either missed link.

\textbf{A wrong bit.} A \textbf{record} of $F$ stores $(z, Fz)$ for any $z\in\mathbb{F}^{p}_{2}$. Given $x\ne 0$, choose the first $a$ with $x_{a}=1$. For a proposed bit $u$ output the \textbf{label}
\[z+(x^{\top}Fz+uz_{a})x.\]

Pair $z$ with $z+x$. Both outputs stay in that pair. Their difference is $(1+x^{\top}Fx+u)x$, so the pair gives both labels for truth and only one for error. The record can be chosen before the question $x$ is known.

\statement{9}{Lemma 9.} Each choice has $t=2^{ph^{2}}$ records with a common set of $t$ labels. For a fixed test the correct row realizes all labels. The union over all incorrect rows has size at most $\xi t$ for $\xi=h2^{-h}$.

\pf Use $h$ independent copies at each of the $h$ positions of a row. The seed has $ph^{2}$ bits. With correct answers each copy gives a permutation. At a fixed wrong position the bit is forced, so even allowing all other bits to vary gives at most $2^{-h}t$ labels. Sum over the $h$ possible wrong positions.\done

\sect{4}{The directed graph}

A terminal requests a test and one label at each stage. Thus $k=Mt^{h}$. Start at $s$, the empty sequence of records. At a prefix $\sigma$ of length $i-1$, give each choice $F_{i}$ its own \textbf{private path} with fresh vertices after its start and length
\[\ell_{i}=k/t^{i-1}=Mt^{h-i+1}.\]

For each record $w$ of this choice add one exit arc from the end of the path to $\sigma w$. Identify equal prefixes. At a full prefix enumerate tests and legal replies, compute the labels from the records, and add one arc to each resulting terminal. Omit duplicates. All arcs have cost one. The lengths depend only on the stage, hence the graph is layered.

\begin{figure}[htbp]
\centering
\begin{tikzpicture}[x=1cm,y=1cm,>=stealth,
 vertex/.style={circle,fill=navy,inner sep=1.6pt}, every node/.style={font=\small}]
\node[vertex,label=left:$\sigma$] (s) at (0,0) {};
\node[vertex] (a) at (4,.78) {};
\node[vertex] (b) at (4,-.78) {};
\node[vertex,label=above:$\sigma w_1$] (c) at (7.3,1.15) {};
\node[vertex,label=right:$\sigma w$] (d) at (7.3,0) {};
\node[vertex,label=below:$\sigma w_2$] (e) at (7.3,-1.15) {};
\draw[->,teal,thick] (s) -- node[above,sloped,black] {choice $F$, length $\ell_i$} (a);
\draw[->,navy] (s) -- node[below,sloped,black] {choice $F'$, length $\ell_i$} (b);
\draw[->,navy] (a)--(c);
\draw[->,teal,thick] (a)--(d);
\draw[->,dashed,navy] (b)--(d);
\draw[->,navy] (b)--(e);
\draw[->,navy] (8.1,0)--(9.25,0) node[right,align=left,black]{later choices\\and final arcs};
\end{tikzpicture}
\caption{Two choices admit record $w$. Keeping the upper arrival at $\sigma w$ preserves all later choices and makes truth unambiguous along that history. The lower path can still serve $\sigma w_2$.}
\end{figure}
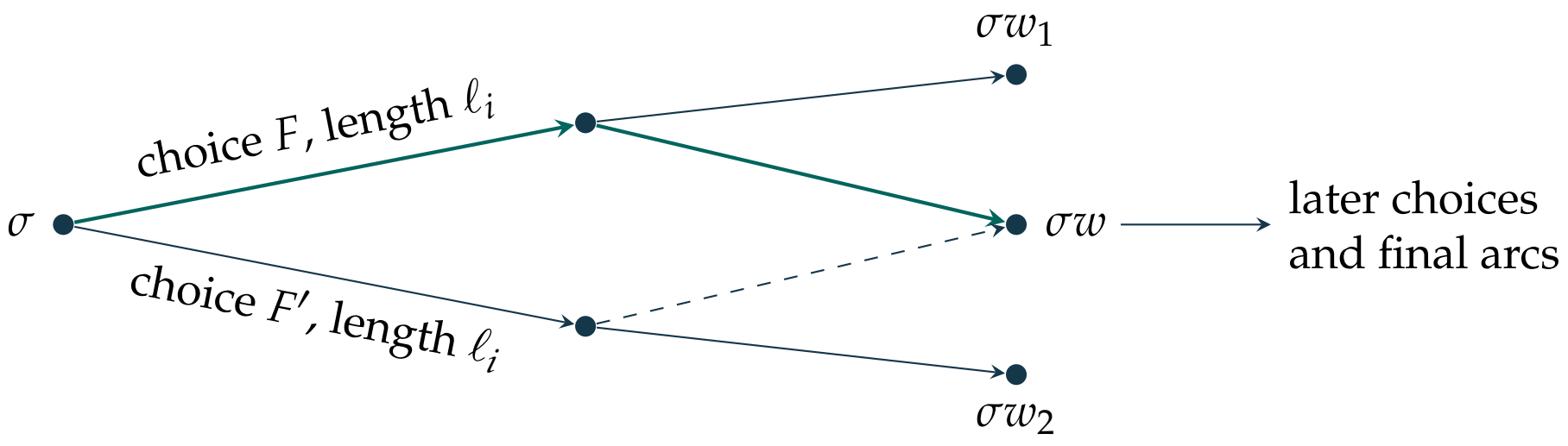

\textbf{Cost in \Yes.} Use the partition at every prefix, buying all exits of the prescribed choice. At stage $i$ the cost is $t^{i-1}(\ell_{i}+t)=k+t^{i}\le2k$. For each test, every label tuple can be realized using the correct reply, so one last arc per terminal suffices. The total is at most $(2h+1)k$.

\sect{5}{Counting the terminals}

The argument uses just the two fractions $\eta,\xi$. It also works if we allow all exits of every complete private path for free.

\statement{10}{Lemma 10 (Partial coverage).} Each choice and test determine a unique correct answer. Legality depends only on the test and reply, and the label is computed from the record, test and stage answer. Suppose that in \No{} every fixed choice sequence passes at most $\eta M$ tests with correct answers, and that for each choice and test the union over all wrong answers gives at most $\xi t$ labels. If complete private paths of total length $P$ serve $q$ terminals, then
\[q\le(\xi+\eta)P.\]

\pf At each reached nonempty prefix retain one incoming exit from a reached predecessor. This preserves reachability and fixes one history up to each prefix. Now choose one final arc and a legal reply witnessing it for each reached terminal. All records in the prefix are unchanged, so the reply gives the same terminal. Its correctness may depend on the history we kept.

\textbf{First wrong answer at stage $i$.} Charge the terminal to the private path at this stage. For a fixed path and test, the earlier choices and records are fixed. Their answers are correct, so all earlier labels are fixed too. This path fixes the present choice but can use any exit. Allow all later labels. The number of charges to the path is at most
\[M\cdot1\cdot(\xi t)\cdot t^{h-i}=\xi\ell_{i}.\]

An arbitrary wrong answer would not determine the earlier labels.

\textbf{No wrong answer.} Charge the last private path. It fixes all choices and all but the last record. At most $\eta M$ tests pass. Only the last label can vary for each, giving at most $\eta Mt=\eta\ell_{h}$ additional charges. Summing proves the bound.\done

\textbf{A useful variant.} We may flag some answers instead of all wrong ones. If, before a first flag, at most $A$ earlier label sequences are possible for the fixed path and test, the first count gains a factor $A$. If all flagged answers at a choice together give at most $\xi t$ labels and every fixed choice sequence admits at most $\eta M$ unflagged legal test--reply pairs, the two counts give $q\le(A\xi+\eta)P$.

\textbf{Size.} A prefix needs at most $2ph^{3}=O(h^{7})$ bits. Enumerate each distinct prefix once, merging by sorting. A stage has $2^{O(m/h+1)}\mathrm{poly}(m)$ choices. At a full prefix try at most $M2^{h^{2}}$ test--reply pairs. Since $\log k\le ph+ph^{3}$ and lengths are at most $k$, both the construction time and order are $2^{O(m^{7/8})}$. This is why we balanced $m/h$ against $h^{7}$.

\sub{5.1}{Reducing the degree}

The following construction is also used in~[\ct{30}, Lemma $8.2$] and~[\ct{37}, Proposition $17.2$].

\statement{11}{Lemma 11.} A simple unit-cost layered digraph with the root alone in the first layer and all terminals in the last, at positive depth, can be made to have maximum total degree three with polynomial growth in order. The new graph preserves layering, the terminal count and root-to-terminal paths bijectively. For a computable integer $P$,
\[P\mathrm{OPT}\le\mathrm{OPT}^{\prime}\le2P\mathrm{OPT}.\]

\pf Put $b=\lceil\log n\rceil, P=2b+1$. Give each internal vertex inward and outward binary trees of depth $b$ with an arc between their roots in that order. At the root keep only the outward tree and at each last-layer vertex only the inward tree. Assign distinct leaves to the incident arcs of each direction and prune unused branches, keeping the tree roots. For each old arc join its assigned outgoing and incoming leaves by a private path of length $P$. For layer $i$, starting at zero, put the inward and outward roots at levels $2Pi-1$ and $2Pi$ when present. The difference between the two leaf levels is $2P-1-2b=P$.

Routes through the trees are forced by the old arcs, proving the bijection. Lifting a solution costs at most $P+2b+1=2P$ per arc, including the connector at its tail. Conversely, retain root-to-terminal paths in a new solution. Each distinct projected arc uses its own full path of length $P$.\done

\sect{6}{Node-Weighted Group Steiner Tree}

The construction uses only the graph and the cost per terminal. It will also apply to the polynomial tests of Appendix~\tagto{appendix.A}{A} and the assignment and check stages of Section~\tagto{section.9}{9}.

\sub{6.1}{One clique at each prefix}

Consider $b$ stages of private paths and exits. A state is a prefix. It has a unique parent state, although several choices at the parent can reach it. Assume the choice prices, namely the private lengths, start at $k$ and decrease by a factor of at least two per stage. In the parity construction $b=h$. Use only reachable states.

Make a clique of choices at every state before a stage, pricing each choice at its private length. Join $s$ to the initial clique and each choice to the entire clique of every next state it can enter. At a final choice attach one leaf for every distinct demand it can realize using a final exit and arc. Leaves for one demand form a group. Price $s$ and leaves at one. An empty group certifies failure. The size increases by at most a polynomial factor.

All same-level and earlier neighbors of a vertex form a clique. Indeed the entering choices lie at a common parent state and each sees the entire next clique. Deleting leaves, then choices in reverse level order, then $s$, is a perfect elimination order, so the graph is chordal. A shortest path from $s$ inside a connected purchased set moves only forward. The first sideways or backward step would give a shortcut between the two neighbors of the departing vertex.

Thus a directed strategy with private cost at most $k$ per stage serving all demands gives a connected solution of cost at most
\[U=1+(b+1)k.\]

Conversely, all purchased choices with free exits serve every group met by a connected solution containing $s$. Any bound $q\le\lambda P$ on the number $q$ served at private cost $P$ therefore applies to its choice cost alone. The root eccentricity is at most $b+1$, all prices are integers in $[1,k]$, and there are at most $b+1$ prices. Chordality and projection work at arbitrary prices. With the stated prices each forward path uses less than $2k$ in choice costs.

\textit{Proof of Theorem~\ttn{1}.} Put $\lambda=(3/4)^{h}+h2^{-h}$. With the original unit paths, the cost in \Yes{} is at most $(2h+1)k$, and Lemma~\ttn{10} requires at least $k/\lambda$ in \No{}. Degree reduction loses at most a factor two. The clique construction costs at most $1+(h+1)k$ in \Yes{} and at least $k/\lambda$ in \No{}. Both gaps are $2^{\Omega(h)}$, while $\log n=O(m^{7/8})$.

Reject an unreachable terminal or empty group. Otherwise accept only a verified feasible solution strictly below the \No{} threshold, multiplying the directed threshold by the scaling factor in Lemma~\ttn{11} after degree reduction. A polynomial-time polylogarithmic approximation distinguishes the cases for all large $m$. Solving bounded $m$ directly, the total time is $2^{O(L^{7/8})}$, contradicting SH.\done

\sub{6.2}{Diameter and partial coverage}

\statement{12}{Lemma 12 (Diameter four).} Suppose a connected graph has $k$ nonempty groups of leaves at distance at least three from $s$, with a perfect elimination order beginning with those leaves and ending at $s$. Take $4k$ copies sharing only $s$, with $K=4k^{2}$ distinct groups. For every pair of copies add a vertex of cost $K$ adjacent to all nongroup vertices in those copies, including $s$. Join the new vertices into a clique. The new graph is chordal of diameter four and root eccentricity three. If instead the pair vertices also see the group members of their copies, both distances are two. In either version, if within each copy $q\le\lambda P$ for rooted solutions with charge $P$ at most the total cost outside $s$, then at total cost $C$ a rooted solution satisfies
\[q\le\max\{\lambda,1/(2k)\}C.\]

\pf Use the given orders up to $s$, then $s$, then the new clique. The new neighbors of each deleted vertex see all its surviving original neighbors. Nongroup vertices in any two copies have a common new neighbor. Leaves in different copies have distinct nonadjacent parents, and each parent is at distance two from $s$ in the new graph. This proves the distances, including the variant by direct adjacency to the pair vertices. Every purchased pair vertex can account for at most $2k$ groups, at rate $2k/K$. In every untouched copy the selected paths to $s$ stay in the copy until reaching $s$. The charges are disjoint.\done

\textbf{The cost of serving a fraction.} Write $\lambda$ for the upper bound on terminals served per unit of private cost in \No{}. In every construction here $\lambda\ge1/(2k)$. Indeed when every group is nonempty, one forward path of choice cost less than $2k$ serves one group. Thus Lemma~\ttn{12} preserves the rate.

Let $k^{\prime}$ be $k$ or $K$, and put $B=1+(b+1)k^{\prime}$. In \Yes{} take the same solution in each copy to cover all groups for at most $B$.

In \textbf{Connected Budgeted Maximum Coverage} we maximize the number of elements covered by a connected vertex set of cost at most $B$~[\ct{19}]. Give each group one element covered by its members only. With a prescribed root this is budgeted Node-Weighted Group Steiner Tree. Ratio $\rho$ means covering at least $1/\rho$ of optimum.

\statement{13}{Corollary 13.} The exclusions of Theorems~\ttn{2} and \ttn{5} hold for vertex costs at diameter four and root eccentricity three. They hold also for coverage with or without a prescribed root, even with coverage ratio $R_{0}\ge1$ and budget violation $L_{0}\ge1$ whose product is at most the corresponding excluded ratio. For arbitrary disjoint groups all these exclusions hold at diameter and root eccentricity two.

\pf In \No{} a rooted solution of cost $C$ meets at most $\lambda C$ groups. An unrooted solution meeting any group can connect its member to $s$ within its original copy at extra cost at most $2+2k\le B$ for large instances. Thus $q\le\lambda(C+B)$ in either case.

Accept exactly when a verified output violates this last inequality. In \Yes{} a successful output has $q\ge k^{\prime}/R_{0}$ and $C\le L_{0}B$, so
\[\lambda R_{0}(C+B)/k^{\prime}\le2\lambda(b+2)R_{0}L_{0}=o(1).\]

For Theorem~\ttn{2} this follows from $\lambda=2^{1-g}$ and the size estimate in Appendix~\tagto{appendix.A}{A}. For Theorem~\ttn{5} use $\lambda=D/p$ and the prime range of Section~\tagto{subsection.9.3}{9.3}. For minimization set $R_{0}=1$. The enlargement is polynomial and $\log k^{\prime}=\Theta(\log k)$, so the time calculations are unchanged.\done

\sub{6.3}{The diameter threshold}
For disjoint groups let $D$ be the diameter, $r_s$ the root eccentricity and $\mathcal H_j=\sum_{i=1}^j1/i$. Coverage is the fraction of optimum attained within budget. The last column gives the hard cases of \co{13} on chordal graphs with integer costs in $[1,k]$.
\par\smallskip
{\small\noindent\begin{tabular*}{\linewidth}{@{\extracolsep{\fill}}lllll@{}}
\toprule
Members&Restriction&Minimization&Coverage&Hard instances\\
\midrule
Leaves&$D\le3$ or $r_s\le2$&$\mathcal H_k$ or $\mathcal H_{\max\{1,k-1\}}$, resp.&$1-1/e$&$D=4,\ r_s=3$\\
Arbitrary&$r_s\le1$&Exact&Exact&$D=r_s=2$\\
\bottomrule
\end{tabular*}\par}
\smallskip\noindent\app{G} proves these deterministic polynomial-time bounds, determines the LP gaps for minimization and studies the hierarchies. For leaves the logarithmic guarantee is asymptotically optimal and $1-1/e$ is best possible unless $\mathrm{P}=\mathrm{NP}$.

\sect{7}{Dichotomies and running time exponents}

Assume $\mathrm{FPT}\ne\mathrm{W}[1]$ in the form that $q$-Clique on $N$ vertices has no algorithm in time $f(q)N^{O(1)}$ for any computable $f$. Let $D$ be a computable nondecreasing function from positive integers to positive integers. A polylogarithmic ratio means $O(\log^{c}(2k))$ for some constant $c$. Write $\Pi$ for the number of simple directed paths from $s$ to a terminal, including paths through earlier terminals.

\statement{14}{Theorem 14.} Assume $\mathrm{FPT}\ne\mathrm{W}[1]$. For $\Pi\le n^{D(n)}$, DST admits a deterministic polynomial-time polylogarithmic approximation if and only if $D$ is bounded. The hard instances can be layered with unit costs and total degree at most three.

A subdivided star is a tree with at most one vertex of degree at least three, so paths and isolated vertices qualify. A subdivided star forest is a disjoint union of such trees. Let $d$ count distinct positive vertex costs.

\statement{15}{Theorem 15.} Assume $\mathrm{FPT}\ne\mathrm{W}[1]$. Exclude each member of a fixed finite family $\mathcal{F}$ of nonempty graphs as an induced subgraph and require $d\le D(n)$. Node-Weighted Group Steiner Tree admits a deterministic polynomial-time polylogarithmic approximation if and only if $D$ is bounded or $\mathcal{F}$ contains a subdivided star forest. The criterion is the same for the budgeted version.

Take $\mathcal{F}=\varnothing$ for costs alone or $D(n)=n$ for exclusions alone.

\sub{7.1}{Paths and a common lower bound}

\textbf{The path tree.} Check reachability. Starting with the empty path at $s$, extend a simple prefix to a new neighbor only if, after deleting the prefix vertices, the neighbor can reach a terminal. Allow zero-length continuations and continue also past terminals. A shortest continuation in arcs is simple. Thus we enumerate precisely the prefixes of counted paths, at most $1+n\Pi$, in time polynomial in the input size and $\Pi$. See~[\ct{34}, Section $3$] and the use of path enumeration for Red-Blue Set Cover in~[\ct{11}].

Charge each tree edge for the arc appended and group the occurrences of each terminal. An optimum arborescence pruned to its terminal paths lifts at equal cost by uniqueness of root paths. A rooted subtree meeting all groups projects by paying once per distinct arc. Group sizes are at most $\Pi$, giving randomized ratio $O(\log(2\Pi)\log(2k))$ by~[\ct{25}]. By~[\ct{6}, Corollary $2$] the deterministic ratio is $O(\log^{2}(2k))$ in time polynomial in the input size and $\Pi$, without knowing $D$. This proves the upper bound in Theorem~\ttn{14}.

\textbf{One Clique construction.} Use the reduction of Hajiaghayi and Yun~[\ct{30}, Sections $8$--$9$] from $q$-Clique on $N$ vertices. Take
\[q\ge3,\quad h=\binom q2,\quad \lceil\log N\rceil\ge(32h^2q(q+5))^2,\quad \epsilon=N^{-1/(512q^{12})}.\]

In the normalized layered graph each of $h$ stages has two transitions. A stage-$i$ choice costs $F^{1-i}$ and has $F$ free extensions. A final free arc leads to a terminal. With test set $\mathcal{C}$ there are $k=|\mathcal{C}|F^{h}\ge N$ terminals, each also having a private fallback path through the layers. All resulting orders satisfy $N\le k\le n\le N^{O(1)}$ with an effective absolute exponent.

For DST apply~[\ct{30}, Lemma $8.2$]. Private chains and the prescribed ports in the binary trees lift and project paths bijectively. Thus in the unit-cost degree-three graph, by~[\ct{30}, ($16$)--($17$)],
\[\Pi\le n^{2h+1},\quad \text{gap}\ge1/(3(h+1)\epsilon).\]

For comparison, with at most $\ell$ transitions the layered algorithm of~[\ct{30}, Section $12.3$] gives ratio $O(\ell\log(2k))$ in time $n^{O(\ell)}$. Before unit conversion, multiplying by $F^{h-1}$ gives nonnegative integer costs of $O(\log n)$ bits and $\ell=2h+1$.

For vertex costs delete the fallback paths, unused in yes instances, and unreachable vertices. Reject if a terminal disappears. Use the choice cliques and terminal leaves of Section~\tagto{section.6}{6} with prices one for $s$ and leaves, and $kF^{1-i}$ at stage $i$. The latter are integers in $[1,k]$ since $F^{h}$ divides $k$. A yes witness costs $h$ before scaling, so $B=1+(h+1)k$ suffices. In a no instance a connected set containing $s$ of cost $C$ meeting $z$ groups gives normalized choices of cost at most $C/k$ reaching a fraction at least $z/k$. By~[\ct{30}, Theorem $8.1$ and ($16$)],
\[z/k\le2\epsilon C/k.\]

Taking $z=k$ or $C\le B$ gives gap at least $1/(2(h+2)\epsilon)$ for minimization or coverage, with at most $h+1$ distinct costs.

\textbf{The cutoff.} For unbounded $D$, eventually $D(n)\ge D(N)\ge2h+1$ for each fixed $q$. Both gaps eventually dominate any fixed polylogarithm of $k$. The first cutoff is computable by monotone search. For the second use integer upper bounds on constants and exponents and eventual monotonicity of $N^{1/(512q^{12})}/\log^{c}N$. Brute force below these cutoffs and approximation above them would decide Clique in time $f(q)N^{O(1)}$ for computable $f$, a contradiction. This proves Theorem~\ttn{14} and the analogous criterion for $\ell\le D(n)$ on weighted layered graphs. For vertex costs even a computable extra time factor $f_{0}(d)$ is absorbed by $\max_{1\le i\le h+1}f_{0}(i)$.

\textbf{Avoiding forbidden graphs.} Suppose $D$ is unbounded and $\mathcal{F}$ contains no subdivided star forest. In the vertex-cost construction replace each edge by a path of fixed even length $a$ larger than every forbidden order. Give all new vertices price one. This preserves the cost set and can only increase $D(n)$. Cycles are longer than $a$ and branch vertices are at distance at least $a$. Every subgraph of order less than $a$ is therefore a subdivided star forest.

A tree on $U$ of cost $C$ has $|U|\le C$, so its subdivision costs $C+(a-1)(|U|-1)\le aC$. Projection to old vertices preserves connectivity and groups met whenever an old vertex is present. At budget $aB$ a yes instance still covers all groups and a no instance covers at most $2\epsilon aB$. Both gaps survive on bipartite graphs with disjoint groups of leaves and prices in $[1,k]$. This proves necessity in Theorem~\ttn{15}. With unrestricted costs the same subdivision preserves the SH bounds of Section~\tagto{section.6}{6}. Increase $\alpha$ slightly while keeping $\alpha+\beta<1$ to absorb constant losses and polynomial growth in order. For unrooted coverage use the bound with $C+B$ after projection whenever a group is met.

\sub{7.2}{What to save on a walk}

A star rooted at a leaf illustrates the point of saving a vertex. When only the center has positive cost, saving it pays for all returns at once. We use the budget argument of Appendix~\tagto{appendix.B}{B} for both structural algorithms and again in Section~\tagto{section.8}{8}. Reject an unaffordable root, prepay it and set its cost to zero. Write $B$ for the remaining budget. Orient edges both ways, charging the destination. Save a vertex on a stack to return to it for free by popping. The walk starts at $s$ with empty stack. Its traversals project to a connected set within its cost, apart from the prepaid root. Ordinary stacks with $b$ slots give $O(n^{b+1})$ states including the current vertex.

For the analysis take a feasible comparison tree and follow a costliest root-to-leaf path of cost $\Lambda$ once. At each vertex explore its hanging branches before advancing, saving the attachment in the bottom slot and popping on return. The forest off this path costs $C_{\rm off}\le B-\Lambda$. Suppose the excursions cost at most $AC_{\rm off}$ altogether and every visited state can be recreated for at most $\Lambda$. For depth-first excursions the latter follows by walking the tree path and saving the indicated ancestors. With one witness per group met, Lemma~\ttn{35} with $\lceil A\rceil$ then gives ratio $O(A\log(2k))$ at budget $B$. Only the analysis knows the tree.

For minimization check feasibility and zero residual optimum by reachability. Double guesses from the least positive cost until reaching the cost of a feasible tree. For a guess between the residual optimum and twice it, repeat the budget algorithm on the remaining groups, keeping the original $k$ for state and witness bounds. Each round covers a fraction $\Omega(1/(A\log(2k)))$, so $O(A\log^{2}(2k))$ rounds suffice. Abandon stalled guesses, use at most $k$ successful rounds per guess, and take the cheapest successful union, restoring the root cost once.

\textbf{A shared return bound.} Prune to at most $k$ witness paths. Let $W$ be the largest cost in the off-path forest, zero for an empty forest. Fix $0\le\delta\le W/k$. Give each leaf $u$ height $H_{u}=\max\{c(u),\delta\}$. At a nonleaf $v$ choose a tallest child $z$ and use one of two rules throughout the forest.

\noindent Peak height $H_{v}=\max\{c(v),H_{z}\}$. \quad Additive height $H_{v}=c(v)+H_{z}$.

The first bounds all vertex costs below $v$, including its own. The second bounds the whole cost of any path descending from $v$. For $R\ge1$, summing over parent--child edges of this forest gives
\[ \sum_{vy}\min\{c(v),RH_y\}\le\begin{cases}RC_{\rm off}&\text{for peak heights},\\(R+1)C_{\rm off}&\text{for additive heights}.\end{cases}\tag{\hypertarget{dst.equation.1}{1}}\]

Indeed, with peak heights the term for $z$ is at most $R(c(v)+H_{z}-H_{v})$. With additive heights it is at most $c(v)$, while $c(v)+H_{z}-H_{v}=0$. Charge every other child $RH_{y}$. The sum of $c(v)+\sum_{y}H_{y}-H_{v}$ over nonleaves telescopes to $C_{\rm off}$ plus the total increase at leaves due to the floor, less the sum of root heights. The increase is at most $k\delta\le W$, covered by the root heights.

\textbf{Cost intervals.} For rational $R\ge1$ and each positive input cost $W$, cover the costs in $(RW/k,W]$ by as few intervals $[a, Ra]$ as possible. Let $d_{k,R}$ be the maximum such number, zero for all-zero costs. Starting each interval at the least uncovered cost reaches farthest right, so is optimal. Thus $d_{k,R}\le d_{k,1}\le d$. For $1,k+1,(k+1)^{2},\ldots$ we have $d_{k,1}\le1$. For costs $1,3,7, k=8$ and $R=2$, two intervals suffice, whereas the window $(W/k,W]$ would need three.

\statement{16}{Lemma 16.} In time $n^{O(d_{k,R}+1)}$ deterministic algorithms give ratios $O(R\log(2k))$ for budgeted Node-Weighted Group Steiner Tree and $O(R\log^{2}(2k))$ for meeting all groups.

\pf Use $d_{k,R}+1$ slots, computing the parameter before prepaying $s$. Use depth-first excursions and peak heights with floor $W/k$. On descending an off-path tree edge $vy$, save $v$ exactly when $c(v)>RH_{y}$. Every saved cost above the bottom lies in $(RW/k,W]$, and a nested saved parent $u$ has $c(u)\le H_{y}<c(v)/R$. Thus each interval covers at most one simultaneous save. For $W=0$ or $R\ge k$ only the bottom slot is needed. Every return costs at most $\min\{c(v), RH_{y}\}$. Including entries, \eqn{1} gives $A=R+1$.\done

The Clique instances also satisfy $d_{k,R}\le h+1$, so the cost criterion holds with $d_{k,R}$ in place of $d$ for fixed $R$, including after subdivision.

\textbf{A marked tree.} For bounded $D$ take $R=1$. Otherwise suppose a forbidden graph consists of $w$ subdivided stars. Write $S_{r,\ell}$ for $r\ge2$ paths of length $\ell\ge1$ sharing just their initial vertex. For suitable $r,\ell$ the forbidden graph is induced in $w$ disjoint copies of $S_{r,\ell}$. Thus this induced union is excluded.

Put $A=\max\{r,w\}$. In the graph induced by an optimum connected solution construct a spanning tree rooted at $s$ with fewer than $A$ unmarked children per vertex and at most $\ell$ marked edges per root path. Delete the current root $v$ and consider the components.
\begin{itemize}
\item If before deletion the graph contains an induced $S_{r,\ell}$, attach each component by one edge from $v$ and recurse from its other end. Mark precisely the edges into components without such a star. Fewer than $w$ components contain one since they are pairwise anticomplete.
\item Otherwise fewer than $r$ components contain a vertex at distance at least $\ell$ from $v$. Shortest paths in $r$ such components truncated after $\ell$ edges would induce the star. Attach these components by one unmarked edge each and recurse. In each remaining component together with $v$ take a breadth-first tree from $v$ and mark all its edges.
\end{itemize}
The first rule marks at most once per root path, upon entering a star-free subproblem. The second marks only a final segment of at most $\ell-1$ edges. After the bottom save, save the parent on each marked edge inside the excursion. Every off-path vertex is paid for on entry and once per unmarked child, at most $A$ times. Thus $\ell+1$ slots give ratios $O(A\log(2k))$ and $O(A\log^{2}(2k))$ in time $n^{O(\ell+1)}$. This proves Theorem~\ttn{15}.

\textbf{Growing arms.} For fixed $w,r$ and unrestricted costs the same boundedness criterion holds when the excluded induced union has $\ell=D(n)$. Along an induced path in the chordal Clique graph no internal level can be a weak maximum by the clique property of Section~\tagto{section.6}{6}. Levels decrease then increase with at most one horizontal step. Hence the path has at most $2h+3$ edges. For $\ell\ge h+2$ this excludes even one $S_{r,\ell}$, which contains an induced path of length $2\ell$. Apply the same cutoff as above.

\sub{7.3}{Sharp running time exponents}
Fix rational numbers $\alpha,\gamma,\delta$ with $0<\alpha<1$ and $\gamma,\delta\ge0$. Let $1\le k\le n$, $n\ge2$. Measure deterministic time by $n^{O((\log n)^\beta)}$ for $\beta\ge0$. The cost restriction is $d\le(\log n)^\delta$, or $d_{k,R}\le(\log n)^\delta$ for fixed rational $R\ge1$. The graph restriction excludes an induced disjoint union of $w$ copies of $S_{r,\ell}$, for fixed $w\ge1$, $r\ge2$ and $\ell=\lceil(\log n)^\gamma\rceil$.
\stat{17}{Corollary 17}{Assume SH. The table gives the least possible $\beta$ for each guarantee. The last two rows apply to Node-Weighted Group Steiner Tree and its budgeted version without budget violation.}
\noindent\begin{tabular*}{\linewidth}{@{\extracolsep{\fill}}lcc@{}}
\toprule
Restriction&Ratio $2^{(\log n)^\alpha}$&Polylogarithmic ratio\\\midrule
DST with $\Pi\le n^{\lceil(\log n)^\gamma\rceil}$ & $\min\{\gamma,1-\alpha\}$ & $\min\{\gamma,1\}$\\
Cost restriction & $\min\{\delta,1-\alpha\}$ & $\min\{\delta,1\}$\\
Cost and graph restrictions & $\min\{\gamma,\delta,1-\alpha\}$ & $\min\{\gamma,\delta,1\}$\\\bottomrule
\end{tabular*}

\pf The path tree gives exponent $\gamma$. In \co{38} take $j=\lceil2\lceil\log n\rceil^{1-\alpha}\rceil$. The log ratio is at most $(\log n)^\alpha/2+O(\log\log n)$, giving exponent $1-\alpha$ for the first guarantee at large $n$. Taking $j=\lceil\log(2k)\rceil$ gives exponent one for a polylogarithmic ratio. For vertex costs put $y=\lfloor\lfloor\log n\rfloor^\alpha\rfloor$ and $R'=\max\{2,R,2^{\lfloor y/2\rfloor}\}$, using $R=1$ if necessary. The window shrinks as $R$ grows. For $j>0$ greedy intervals the last starts above $(R')^jW/k$ and at most at $W$. Hence
\[
 d_{k,R'}\le\min\{d_{k,R},\log k/\log R'\},\qquad O(R'\log^2(2k))\le 2^{(\log n)^\alpha}
\]
for large $n$. Apply \lem{16}. For a polylogarithmic ratio take $R'=\max\{2,R\}$ instead, giving $O(\log(2k))$ intervals. The marked tree gives exponent $\gamma$ using arms of length $\lceil\lceil\log n\rceil^\gamma\rceil$, since longer arms can be truncated. Use the better bound and solve bounded orders directly.

For the first guarantee suppose $\beta$ is below the indicated minimum. Take rational $\theta$ strictly between them and $\tau=1/(1+\theta)$ in \app{A}. With $m$ links use $b=h=\lceil m^{1-\tau}\rceil$ stages. Since $\log k\ge m^\tau$, we have $b=O((\log k)^\theta)$. In the first row contract private paths to get $2b+1$ transitions. Restoring the paths and applying \lem{11} preserve paths bijectively. Thus $\Pi\le n^{2b+1}\le n^{\lceil(\log n)^\gamma\rceil}$ eventually. In the last two rows the chordal construction uses at most $b+1\le(\log n)^\delta$ prices eventually, and in the last row $\ell\ge b+2$ excludes even one $S_{r,\ell}$. The SH contradiction applies since $\tau(1+\beta)<1$ and $\tau(2-\alpha)>1$. For the last column take rational $0<\alpha<1-\beta$ whenever $\beta$ is below its minimum. This also excludes every fixed polylogarithm.\done

\sect{8}{Excluding subdivisions}

We prove Theorem~\ttn{3}. A subdivision replaces edges by paths of positive length with pairwise disjoint new interiors. The algorithm uses short lists of possible expensive parents. A missing parent can have many children. We group these children around a few centers, regardless of the sizes of their subtrees, and pay once per group for returning to the parent. Use the budget setup of Section~\tagto{subsection.7.2}{7.2}, with costs $c$ after prepaying the root.

\sub{8.1}{Lists of possible parents}

At scale $d>0$, vertices of cost at most $d$ are cheap, the others expensive. Consider the bipartite incidence graph of any disjoint connected cheap sets and any selected expensive vertices, recording adjacency in $G$. Write $D^{\ast}$ for the largest minimum degree of a nonempty such graph over all scales, zero if there are no edges. We prove the ratios with $F=1+D^{\ast}$.

\textbf{Bounding $D^{\ast}$.} Expensive vertices keep at most their original degree, so $D^{\ast}\le\Delta(G)$. Each incidence graph is a minor. If $G$ excludes an $r$-vertex, $t$-edge minor $H, r\ge2$, its incidence graphs have average degree $O(r\sqrt{\log(2+t/r)})$ by Reed and Wood~[\ct{46}, Theorems $1$ and $2$], using their linear bound when $2t/r$ is bounded.

Now suppose $G$ excludes subdivisions of $H$. For $t=0$ we have $n<r$. Otherwise minimum degree at least $4(10t+r)$ in an incidence graph gives a $(10t+r)$-connected subgraph by Mader~[\ct{41}]. Choose $r$ expensive vertices there to represent $H$, including isolates. For each incidence of an edge of $H$ reserve a cheap set adjacent to the corresponding vertex. Minimum degree at least $10t+r$ permits $2t$ distinct reservations greedily. Delete the $r$ chosen vertices. The remainder is $10t$-connected, so Thomas and Wollan~[\ct{51}, Corollary $1.3$] give disjoint paths linking the reserved sets in prescribed pairs. Reattach the chosen vertices and lift each path by joining entry and exit inside every cheap set it uses, allowing coincident points. Each set is used at most once, yielding a forbidden subdivision. Thus $D^{\ast}=O(r+t)$.

Fix a threshold $a>0$. Give every edge $xy$ of the cheap induced graph $G_{a}$ length $(c(x)+c(y))/2$. Use these same distances for all radii at this threshold. Write $B^{a}_{d}(y)$ for a closed ball in $G_{a}$.

\statement{18}{Lemma 18.} For any finite set of positive rational radii $d\le a$, each cheap vertex $x$ can be given a list $L_{a}(x,d)$ of at most $D^{\ast}$ expensive vertices per radius in polynomial time. For each expensive $v$ there are at most $D^{\ast}$ centers in $G_{a}$, common to all radii, with the following property. If a cheap neighbor $y$ of $v$ has $v\notin L_{a}(x,d)$ for some $x\in B^{a}_{d}(y)$, then $y$ is within $3d$ of one of the centers.

For the single radius $a$ this partitions the exceptional neighbors into at most $D^{\ast}$ sets of diameter at most $6a$.

\pf Start with all pairs $(x,d)$ and all expensive vertices active, and lists empty. While both types remain, scan the active pairs in order of increasing radius. Keep $(x,d)$ as a site if $x$ is farther than $2d$ from every earlier site. Thus every active $(x,d)$ has a site within $2d$, and two sites are separated by more than twice the larger radius.

Assign each cheap vertex with a reachable site to a nearest site, breaking ties by a fixed order. Each cell is connected since preference for a different site along a shortest path would hold at the start as well. By separation, the cell of a site $(x,d)$ contains $B^{a}_{d}(x)$.

Choose a minimum-degree vertex in the incidence graph of the cells and active expensive vertices. For a cell, record its active expensive neighbors in the list of its site and deactivate just that pair. For an expensive vertex, record the sites of its adjacent cells as its centers and deactivate the vertex. Recompute after every deletion. Each recorded set has size at most $D^{\ast}$ and each step removes one active object.

For $x,y,v,d$ in the statement, the pair $(x,d)$ cannot have been deleted with $v$ still active, as its cell would have included $y$ and its list would contain $v$. Hence $v$ was deleted first. At that step some site was within $2d$ of $x$, hence within $3d$ of $y$. The site assigned to $y$ is at least as close and was recorded for $v$.\done

\lead{Sharpness of the lists.}On an edge-deletion-closed class let $\sigma$ be the supremum of $D^*$ over graphs and prices. A common bound $b$ on lists and centers must satisfy $2b\ge\sigma$. Retain only a spanning tree in each chosen cheap set and one edge per incidence. Give tree vertices cost zero and all others cost two. At radius one orient each incidence out of its cheap tree if a fixed representative lists the neighbor, and out of the neighbor otherwise. Distinct trees require distinct centers, so outdegrees are at most $b$. For excluded $K_r$ subdivisions take $K_{a,a}$, $a=\lfloor r^2/16\rfloor$. A subdivision needs at least $r^2/4-r/2>2a$ internal vertices for same-side pairs for large $r$. Thus the order $r^2$ is necessary for these lists.

\sub{8.2}{One return per center}

Try zero and every positive cost for the largest off-path cost $W$. For $W=0$, ordinary depth-first excursions using only a bottom return cost zero. Otherwise for $\mu=4,8,16,\ldots$ put
\[L=\lceil\log_{\mu}k\rceil, a_{i}=W/\mu^{i}\quad(0\le i\le L).\]

For every $W>0$ use Lemma~\ttn{18} at each threshold $a_{i}, 1\le i\le L$, with radii $a_{i},\ldots,a_{L}$. Stop when every chosen degree is at most $\mu$. This bounds both list lengths and center counts by $\mu=O(1+D^{\ast})$.

\textbf{States.} Keep the current vertex $x$, an optional bottom return vertex and a stack of saves. A save $(v,i,j)$ requires
\[1\le i\le j\le L, a_{i}<c(v)\le a_{i-1}, c(x)\le a_{j}, v\in L_{a_{i}}(x, a_{j}).\]

The intervals $[i,j]$ are disjoint in increasing order up the stack. Choose subsets for their left and right endpoints, then use the lists at $x$ to fill the saves. This gives at most $n(n+1)(4\mu)^{L}\le n(n+1)\mu^{2L}\le n(n+1)\mu^{2}k^{2}$ states per guess.

Travel in one move along a cheapest path to any other reachable vertex, paying for all vertices after the first. On departure one may save the current vertex in an empty bottom slot below an empty stack, or push a save for it. Alternatively pop the last save for a free return, using the bottom slot last. Check validity at endpoints only. The paths project to a connected set since every pop revisits a vertex.

\textbf{Comparison walk.} Use the path and hanging branches of Section~\tagto{subsection.7.2}{7.2}, saving each attachment in the bottom slot. Take the additive heights there with $\delta=a_{L}\le W/k$. At each off-path vertex $v$ process its children $y$ as follows. Round $H_{y}$ up to the smallest scale $d=a_{j}\ge H_{y}$. If there is no such scale, or $c(v)\le d$, visit the subtree of $y$ and pay to return to $v$.

Otherwise $d<c(v)\le W$, so $a_{i}<c(v)\le a_{i-1}$ for some $1\le i\le j$. This threshold $a_{i}$ depends only on $v$. The whole subtree of $y$ lies in $B^{a_{i}}_{d}(y)$ since every downward path from $y$ costs at most $H_{y}$. If all its vertices list $v$ at this threshold and radius, save $(v,i,j)$ on entry and pop on return. Any save inside this subtree starts strictly after $j$, since all costs there are at most $a_{j}$.

For all remaining children, of any radius $d_{y}$, assign $y$ to a center within $3d_{y}$ given by Lemma~\ttn{18}. For each nonempty class enter one child from $v$, cycle through the children of the class, exploring each subtree in turn, and pay once to return to $v$. A jump from $y$ to $z$ costs at most
\[3d_{y}+3d_{z}+(c(z)-c(y))/2\]
by the path through their common center in $G_{a_{i}}$. Hence a cycle costs at most $6\sum_{y}d_{y}$. A singleton needs no jump. The jump interiors never become current vertices. All these walks restore their incoming saves, so every surrounding save remains valid. Following the tree path to any current vertex, making just the indicated saves along the way, recreates its state for at most $\Lambda$.

\textbf{Cost.} Descents cost at most $C_{\rm off}$. The at most $\mu$ class returns per parent cost at most $\mu C_{\rm off}$ in total. Each ordinary return or share of the cycle bound costs at most $6\min\{c(v),\mu H_{y}\}$, since $H_{y}\ge\delta$ and $d_{y}\le\mu H_{y}$ when rounded. By \eqn{1} these charges total at most $6(\mu+1)C_{\rm off}$. Thus $A=7(1+\mu)$ suffices in Section~\tagto{subsection.7.2}{7.2}. Keeping the best result over $W$ proves Theorem~\ttn{3}.

\statement{19}{Corollary 19.} Let $f$ be normalized, monotone and submodular, given by a value oracle. Let $B_{0}$ cover the root and for $1\le\kappa\le n$ let $W_{\kappa}$ maximize $f(Y)$ over $|Y|\le\kappa$ with $Y\cup\{s\}$ contained in a connected set of cost at most $B_{0}$. A deterministic polynomial-time algorithm returns a connected set $X$ containing $s$ within budget with $f(X)\ge W_{\kappa}/O((1+D^{\ast})\log(2\kappa))$. For integer-valued $f$, minimizing cost to reach value $K\ge1$ admits ratio $O((1+D^{\ast})\log^{2}(2K))$.

\pf Retain only paths to $Y$ in a comparison tree, use $\kappa$ for $k$ and one witness per vertex of $Y$ in Appendix~\tagto{appendix.B}{B}. For $\kappa=n$ this compares with the full optimum.

For minimization round $K$ up, check feasibility and zero residual optimum by reachability, and truncate $f$ at the integer quota. For the union $X$ so far and deficit $u>0$ use $f(X\cup S)-f(X)$. Scan an optimum tree, retaining vertices of positive successive residual marginal. By submodularity a skipped vertex stays redundant. By integrality at most $\min\{n,u\}$ retained vertices witness value $u$. With this witness bound and a guess between the residual optimum and twice it, each round reduces the deficit by a fraction $\Omega(1/((1+D^{\ast})\log(2K)))$. Use doubling as in Section~\tagto{subsection.7.2}{7.2}. Every successful round adds a vertex, giving polynomially many calls even for large $K$.\done

\textbf{Tightness on trees.} Halperin and Krauthgamer~[\ct{31}] exclude $O(\log^{2-\varepsilon}(2k))$ on edge-weighted trees for fixed $0<\varepsilon<1$ unless NP has quasipolynomial-time Las Vegas algorithms. Try every root, make it free and charge each other vertex for its parent edge. Attach a private free leaf per group occurrence and replace fan-outs by free binary trees below the charged vertices. These are subcubic trees with disjoint groups of leaves. Solutions lift at equal cost and project by contracting the free trees and deleting the extra leaves. A budgeted ratio $O(\log^{1-\varepsilon}(2k))$ would give the excluded ratio by repetition. Theorem~\ttn{3} applies to every proper class closed under topological minors, since omitting a graph excludes all its subdivisions. On unrestricted graphs Section~\tagto{subsection.7.1}{7.1} excludes both polylogarithmic ratios unless $\mathrm{FPT}=\mathrm{W}[1]$.

\sect{9}{One sum-check for the time exponent}

We now prove Theorem~\ttn{5}. In Sections~\tagto{section.3}{3}--\tagto{section.5}{5} the record and label lengths were comparable. Here a vertex may store a longer record, whereas a terminal must still name its label in $O(\log N)$ bits. We will take $h=\lceil N^{1/4}\rceil$ blocks, with $\log n=\Theta(N/h)$ and $\log k=\Theta(h\log N)$. Hence $H=\Theta(h)$ and $H\log n=\Theta(N)$.

Use the sum-check protocol~[\ct{40}] in the layered construction of W. Li~[\ct{37}, Sections $13$--$14$ and $17$]. The first $h$ choices specify an assignment, one block at a time. The next $R$ propose sums, one variable of a polynomial at a time. A false initial sum can become true only at a root of a nonzero polynomial.

\sub{9.1}{Counting unsatisfied clauses}

Use a grid $B^{R}, B=[m], m\ge2$, with a distinct point per clause. Split the $N$ variables as evenly as possible among $h$ blocks. An assignment to block $i$ defines a polynomial $g_{i}$ by interpolation over a prime field $\mathbb{F}_{p}$. On the grid its value is one at a clause with no true literal in this block and zero elsewhere, including unused points. Its degree in each variable is at most $m-1$. Hence
\[ F=\prod_{i=1}^h g_i,\quad \sum_{x\in B^R}F(x)=\#\{\text{unsatisfied clauses}\},\quad\deg_{x_j}F\le D=h(m-1).\tag{\hypertarget{dst.equation.2}{2}}\]

Take $p$ larger than the number of clauses, $m$ and $D$. The sum is zero precisely for satisfying assignments.

For a point $z\in\mathbb{F}^{R}_{p}$, the true claims and round polynomials are
\[ a_j^*=\sum_{y\in B^{R-j}} F(z_{\le j},y),\qquad P_j^*(X)=\sum_{y\in B^{R-j}}F(z_{<j},X,y).\]

Thus $a^{\ast}_{0}$ is the sum in \eqn{2}, $\sum_{v\in B}P^{\ast}_{j}(v)=a^{\ast}_{j-1}, a^{\ast}_{j}=P^{\ast}_{j}(z_{j})$, and $a^{\ast}_{R}=F(z)$. The polynomial $P^{\ast}_{j}$ is determined before $z_{j}$.

\sub{9.2}{Requested labels and the graph}
For each assignment to block $i$ form the Boolean table $T_i(v,u)=[g_i(v)=u]$ indexed by $(v,u)\in\F_p^R\times\F_p$. Use $L=\lceil\log(p^{R+1})\rceil$ address bits and pad with zeros. Each table needs $t$ records of at most $w$ bits each. At an address the public function on the records must give all $t$ labels for a true entry and at most $p^{-2}t$ for a false one. \lem{23} supplies such records. For fixed $z$ the union over all wrong proposals $u\ne g_i(z)$ has size at most $(p-1)t/p^2<t/p$.

Each terminal requests a vector $z\in\F_p^R$ and one label per block, so $k=p^Rt^h$. Use private paths and unit exits as in \sx{4}. A state stores the records so far and, once the checks begin, the previous challenges and claims. Identify equal states.

\lead{Assignment stages.}At a prefix of $i-1$ records, each assignment to block $i$ has a private path of length $A_i=p^Rt^{h-i+1}$. Its $t$ exits append one record each.

\lead{Check stages.}Start with $a_0=0$. In round $j$, each polynomial $P_j$ of degree at most $D$ with $\sum_{v\in B}P_j(v)=a_{j-1}$ has a private path of length $C_j=p^{R-j+1}$. Its $p$ exits append the challenge $z_j$ and the claim $a_j=P_j(z_j)$. Deleting this pair recovers the parent state.

\lead{Final arcs.}For each tuple $(u_i)_{i=1}^h$ with $\prod_i u_i=a_R$ draw an arc to the terminal requesting $z$ and the labels read at $(z,u_i)$. Omit duplicates. All arcs have unit cost and advance one layer.

\stat{20}{Lemma 20}{In \Yes\ all terminals can be reached for at most $(2h+2R+1)k$, with private cost at most $k$ per stage. In \No\ complete private paths of total cost $P_0$ serve at most $(D/p)P_0$ terminals, even with free exits.}
\pf For a satisfying assignment take the true polynomials and all exits. The private costs are $t^{i-1}A_i=k$ at block $i$ and $t^hp^{j-1}C_j=k$ at round $j$. Each stage uses at most $k$ exits. True answers give all labels, so one final arc per terminal suffices.

In \No\ fix one arrival per reached state in increasing stage order. Keep its selected private path and exit, extending the history already fixed at its parent. A different polynomial leading to this state has the same stored evaluation. Thus the records, challenges and claims used by every subsequent choice are unchanged. Now fix a final arc and a witnessing tuple for each served terminal.

Charge the first wrong block answer to its assignment path. For a fixed path and $z$, the earlier records and correct replies determine all preceding labels. The current reply has fewer than $t/p$ possible labels over all errors. This gives at most $p^R(t/p)t^{h-i}=A_i/p$ charges.

Otherwise $a_R=a_R^*$ but $a_0\ne a_0^*$. Charge the first check path with $a_j=a_j^*$. Its history and polynomial are fixed before $z_j$. The grid sums of $P_j$ and $P_j^*$ differ, so they agree on at most $D$ exits. The remaining challenges determine $z$, hence all answers and labels. The path receives at most $Dp^{R-j}=(D/p)C_j$ charges. The rules use disjoint types of paths.\done

\lead{Size.}Let $2^Z$ bound preprocessing and work per record and label. For $p$ and grid size polynomial in $N$, the log of the larger of order and construction time satisfies
\[
  X=O\big(N/h+hw+(R+D+h)\log p+L+Z+\log N\big). \tag{\hypertarget{dst.equation.3}{3}}
\]
There are at most $(h+1)2^{hw}$ record prefixes and $2^{\lceil N/h\rceil}$ assignments per block. Per full prefix there are at most $(R+1)p^{2R}$ check states, with at most $p^{D+1}$ polynomials each and $p^h$ final proposals per last state. Tables take $2^L\operatorname{poly}(N)$ time each. Path lengths and exit counts are at most $k$, and $\log t\le w$. Merge by sorting. First-stage choices give $\log n\ge\lfloor N/h\rfloor$.

\sub{9.3}{Choosing the two lengths}

Round $d,c$ up to positive integers where needed. Fix a rational $0<\zeta<1/2$, taking $\zeta=1/4$ unless indicated. On $N$ variables with at most $N^{d}$ clauses take
\[m=\lceil N^{\zeta}\rceil, R=\lceil d/\zeta\rceil, N^{d+c+6}<p<2N^{d+c+6}.\]

Here and below Bertrand's postulate supplies the prime and trial division finds it in polynomial time. The grid holds all clauses. Fix an integer $A_{0}$ with $L\le A_{0}\log N$. Lemma~\ttn{23} with $\varepsilon=\zeta/A_{0}$ gives $w\le N^{\zeta}, \log t=\Theta(L)$ and $Z=L^{O(1)}$. We can use the same label set for every block count $h$.

\statement{21}{Lemma 21.} For all large $N$ and $1\le h\le\lceil N^{1/2-\zeta}\rceil$, the resulting degree-three instances have a computable budget $U_{h}$ and satisfy, with $L_{0}=\lceil\log N\rceil$,
\[ \log n_h=\Theta(N/h)\le AN/h,\quad x_h=\log k_h=R\log p+h\log t=\Theta(hL_0)\le BhL_0,\tag{\hypertarget{dst.equation.4}{4}}\]
\[ \Yes\quad\OPT\le U_h,\qquad\No\quad\OPT>N^{c+2}U_h.\tag{\hypertarget{dst.equation.5}{5}}\]

Construction and verification take at most $2^{AN/h}$ time. The integers $A,B\ge2$ depend only on $c,d,\zeta$. For $c=1, \zeta=1/4$ they depend only on $d$.

\pf Both $hw$ and $D$ are $O(\sqrt N)$, so all terms after $N/h$ in \eqn{3} are $o(N/h)$ uniformly. Lemma~\ttn{11} preserves these orders. Take $U_{h}=2P(2h+2R+1)k_{h}$. The gap from Lemma~\ttn{20} after degree reduction is at least $p/[2D(2h+2R+1)]>N^{c+2}$.\done

Directed case of Theorem~\ttn{5}. Set $\zeta=1/4$ and $h=m$. Now $\log n=\Theta(N^{3/4}),\log k=\Theta(h\log N)$ and $H(k)=\Theta(h)$. Thus $H(k)\log n=\Theta(N)$ while the gap dominates $(\log n)^{c}$. An algorithm taking time $n^{o(H(k))}$ would decide satisfiability in $2^{o(N)}$ time, including construction and verification. In fact if $H(k)\log n\le C_{c,d}N$, any fixed $0<\gamma_{c}<\rho/(2C_{c,d})$ excludes time $n^{\gamma_{c}H(k)}$ by the same argument, where $\rho$ is the constant in the hypothesis.\done

\textbf{Vertex costs.} Apply Section~\tagto{section.6}{6} with $b=h+R, \lambda=D/p$ and $h=m$. In the graph before adding the vertices of Lemma~\ttn{12} the root eccentricity is $O(H)$, and there are $O(H)$ prices. The extra vertices give diameter four with at most one extra price. Since $k\ge p$, the rate stays $D/p$. The number of groups is either $k$ or $4k^{2}$, and the logarithm of the order is $O(N/h)$. The gap is at least $p/((b+2)D)$. This proves the vertex-cost part of Theorem~\ttn{5} with the same time calculation.

Szeider's $u\times u$ Clique Hypothesis~[\ct{50}] also suffices for the deterministic $n^{o(H(k))}$ exclusion. Use $\lceil\log u\rceil$ bits to select one vertex per row. Forbid each invalid name and each nonadjacent pair in distinct rows by one clause per forbidden pattern. This yields $O(u^{4})$ clauses on $N=u\lceil\log u\rceil$ variables, so the algorithm would give time $2^{o(u\log u)}$.

\statement{22}{Corollary 22.} For every fixed rational $0<\theta<1$, Theorem~\ttn{5} holds on families with $\log k=\Theta((\log n)^{\theta})$. In particular a polylogarithmic ratio in time $2^{o((\log n)^{1+\theta}/\log\log n)}$ is excluded there.

\pf In Lemma~\ttn{21} take
\[\zeta=\frac{1-\theta}{2(1+\theta)},\qquad h=\left\lfloor(N^\theta/L_0)^{1/(1+\theta)}\right\rfloor.\]

Indeed $h\le N^{1/2-\zeta}$, and $\log k=\Theta(hL_{0})=\Theta((N/h)^{\theta})$. The same order bounds hold for vertex costs. The first clique already contains at least $2^{\lfloor N/h\rfloor}$ choices, and the conversions increase order only polynomially. As before $H(k)\log n=\Theta(N)$ and the gap dominates $(\log n)^{c}$.\done

\sect{10}{Many labels from one short seed}

We prove the encoding used for the sharp time exponent. In the identities of Ragavan~[\ct{45}, Lemma $4.4$] and Liu~[\ct{39}, Lemma $10$], a single bit controls the shift. Here a vector controls it. This keeps the total seed length linear when the required image fraction is exponentially small. Work over $\mathbb{F}_{2}$ throughout. A table is an arbitrary function $T$: $\mathbb{F}^{L}_{2}\to\mathbb{F}_{2}$. A record consists of a seed and data computed from that seed and the table.

\statement{23}{Lemma 23.} Fix $\varepsilon>0$. For every sufficiently large $L$ there is a common label set of size $t=2^{\Theta_{\varepsilon}(L)}$ with $\log t\ge2L$. Each table has $t$ distinct records of at most $2^{\varepsilon L}$ bits each. A public function of a record and an address $a$ gives a label. Over all records of $T$, the image is the whole label set if $T(a)=1$, and has size at most $2^{-2L}t$ if $T(a)=0$. The construction, enumeration for one table, and label computation take $2^{\mathrm{poly}(L)}$ time.

\textbf{The identity we need.} We will obtain $q=O_{\varepsilon}(L), r=\Theta_{\varepsilon}(L)$, and a public linear map $\Delta_{a}$: $\mathbb{F}^{r}_{2}\to \mathbb{F}^{q}_{2}$ for each address $a$. For each $Y\in\mathbb{F}^{q}_{2}$ we store a short table from which we can read a vector $P_{Y}(a)\in\mathbb{F}^{r}_{2}$ at any address $a$. We require
\[P_{Y+\Delta_a(b)}(a)=P_Y(a)+T(a)b\qquad (b\in\mathbb F_2^r).\tag{\hypertarget{dst.equation.6}{6}}\]

Store the seed $(Y,b)$ and the table. Its label at $a$ is
\[\big(Y+\Delta_{a}(b), P_{Y}(a)\big).\]

Fix the first output $Y^{\prime}$. For each $b$ there is exactly one possible $Y=Y^{\prime}+\Delta_{a}(b)$. The second output is then $P_{Y'}(a)+T(a)b$. If $T(a)=1$ it runs through all $2^{r}$ values. If $T(a)=0$ it is constant. Thus one shift of $r$ bits reduces the false image by a factor $2^{r}$.

Use $J=\lceil2L/r\rceil=O_{\varepsilon}(1)$ independent copies at the same address, taking all tuples of seeds and concatenating their labels. Then $t=2^{J(q+r)}$, the true image is full, and the false fraction is $2^{-Jr}\le2^{-2L}$. We next construct \eqn{6} and bound the storage.

\textbf{A code for the shift.} Let $H_{2}$ be binary entropy. Choose a small rational constant $\delta>0$ with $2\delta<1/2$ and $H_{2}(2\delta)+2\delta<\varepsilon$. Put $s=16\lfloor\delta L/16\rfloor$ and $r=s/16$. Choose a linear code $C$: $\mathbb{F}^{r}_{2}\to\mathbb{F}^{s}_{2}$ whose nonzero messages have weight greater than $s/4$ after encoding. A uniform random matrix fails with probability at most $2^{r+sH_{2}(1/4)-s}<1$ by the Hamming ball bound. Exhaustive search over $2^{sr}$ matrices suffices.

Fix one minimum-weight representative $v_{0}$ for each coset of the code. Define $f(v)=b$ when $v=v_{0}+Cb$. Then
\[f(v+Cb)=f(v)+b,\quad f(v)=0\ \text{ if }\operatorname{wt}(v)\le s/8.\tag{\hypertarget{dst.equation.7}{7}}\]

Indeed two such small vectors in the same coset would differ by a codeword of weight at most $s/4$. In the unique multilinear expansion $f(v)=\sum_{S\subseteq[s]}f_{S}\prod_{i\in S}v_{i}$, every coefficient with $|S|\le s/8$ vanishes, since $f_{S}=\sum_{U\subseteq S}f(\mathbf{1}_{U})$.

\textbf{Assigning positions.} Choose $s$ sets $H_{i}\subseteq[L]$ of size at most a constant $K=K(\delta)$ such that any $s/8$ of them miss fewer than $s$ positions. To see existence, sample $K$ positions per group independently with replacement. The probability that some $s/8$ groups miss a common $s$-set is at most $2^{s+L}\exp(-Ks^{2}/(8L))<1$ for large enough constant $K$. Exhaustive search takes $2^{O_{\delta}(L\log L)}$ time.

We include the combinatorial lemma of Liu~[\ct{39}, Lemma $7$] for completeness. The proof counts all cells of an arrangement, including those on its hyperplanes.

\statement{24}{Lemma 24.} For each $S\subseteq[s]$ there are binary weights $\mu_{S}$ on tuples $(U_{i}\subseteq H_{i})_{i\in S}$. The empty tuple has weight one for $S=\varnothing$. For nonempty $S$, each tuple of weight one consists of disjoint sets missing at most $|S|-1$ positions of $\bigcup_{i\in S}H_{i}$. For $I\subseteq S$, summing $\mu_{S}$ over all extensions of a fixed tuple on $I$ gives its weight under $\mu_{I}$ in $\mathbb{F}_{2}$. For $s=O(L)$ the weights can be found in time $2^{\mathrm{poly}(L)}$.

\pf Give the $M$ incidences $(i,j), j\in H_{i}$, distinct offsets $b_{ij}$ from $2^{0},\ldots,2^{M-1}$. For a vector of real scores $x\in\mathbb{R}^{s}$, award position $j$ to the unique maximizer of $x_{i}+b_{ij}$ among eligible $i\in S$. A tie at the top leaves it unassigned. For every such tie draw one edge between two tied groups, labeled by $j$. A cycle, including a pair of parallel edges, would give by telescoping a signed sum of distinct powers of two equal to zero. The largest term exceeds the sum of the others. Hence the graph is a forest and there are at most $|S|-1$ ties for nonempty $S$.

Partition score space by the signs of all pairwise comparisons at all positions using all groups. On each nonempty cell the assignment for every $S$ is fixed. Let $\mu_{S}(U)$ be the parity of the number of cells inducing $U$.

Any feasible conjunction of prescribed strict comparisons contains an odd number of cells. Start with its relatively open convex solution set and insert the comparison hyperplanes one at a time. Each nonempty relatively open piece remains one piece or splits into three, including the section on the hyperplane. This also proves that the total cell count is odd.

Prescribe any collection of wins for groups in $I$. The corresponding strict comparisons are feasible among $S$ exactly when they are feasible among $I$, since one can lower all scores outside $I$. Thus the two counts agree modulo two for every event requiring a tuple to contain a prescribed set of wins. Subtracting strict supersets in descending order gives agreement for exact tuples.

This parity argument proves existence. To find the weights, solve the stated conditions as a linear system over $\mathbb{F}_{2}$. Set forbidden tuples to zero, fix the empty weight to one and impose the marginal equations. There are at most $2^{O(s+\sum_{i}|H_{i}|)}$ variables and equations, so Gaussian elimination takes $2^{\mathrm{poly}(L)}$ time.\done

\noindent\textit{Completion of the proof of \lem{23}.} Use a seed bit $Y_i(\alpha)$ per row $i$ and pattern $\alpha$ on $H_i$. Let $Y_i[U,x]$ sum the bits in that row whose patterns agree with $x$ on $U\subseteq H_i$.

\lead{Stored sums.}For each $x\in\F_2^L$, $S$ with $f_S\ne0$ and tuple of weight one put $B=[L]\setminus\bigcup_{i\in S}U_i$. In an initially zero vector table add
\[
 T(x)f_S\prod_{i\in S}Y_i[U_i,x]\quad\text{to entry }(B,x|_B).
\]
Sum entries $(B,a|_B)$ over $B$ to read $P_Y(a)$. Since $|S|>s/8$ the sets miss fewer than $s$ positions and the tuple misses fewer than $s$ more. Hence $|B|\le2s$.

\lead{Cancellation.}Put $c=Cb$. Shift $Y_i(a|_{H_i})$ by $c_i$ in each row, defining $\Delta_a(b)$. This adds $c_i[x|_{U_i}=a|_{U_i}]$ to $Y_i[U_i,x]$. Expand, keeping the old factors precisely on $I\subseteq S$. The tests on $B$ and the shifted sets together require agreement outside $\bigcup_{i\in I}U_i$. This depends only on the retained tuple. Summing over extensions therefore gives its weight $\mu_I$ by \lem{24}. Writing $v_I=\prod_{i\in I}v_i$, the remaining coefficient is
\[
 \sum_{S\supseteq I} f_S\prod_{i\in S\setminus I} c_i
 =[v_I]f(v+c)=[v_I]\big(f(v)+b\big)=f_I+[I=\varnothing]b.
\]
The extra term requires $x=a$, so the change is precisely $T(a)b$, proving \eqn{6}. The seed has $q=\sum_i2^{|H_i|}=O_\eps(L)$ bits. The table uses at most $r\sum_{j\le2s}\binom Lj2^j\le r2^{L(H_2(2\delta)+2\delta)}$ bits. The strict entropy inequality absorbs all seeds and the constant number of copies. All searches and sums take $2^{\mathrm{poly}(L)}$ time.\done

\sect{11}{Trading time for approximation}
Sections~11.1--11.4 assume polynomial-clause CNF-ETH for their time lower bounds. In \lem{21}, $\log n_h\log k_h=\Theta(N\log N)$ for every permitted block count. To exploit the polynomial gap, we choose $h$ so that the logarithm of the allowed ratio is of order $\log N$.

\textbf{Trying several sizes.} It suffices to specify polynomially many trials on the same formula, each accepting only on a verified solution below its \No{} threshold. Skip instances with unreachable terminals. A solution is a subset of the arcs, encoded by its incidence vector. Verification scans this vector and checks reachability and cost in polynomial time. Reject malformed outputs. Give each trial a limit of $2^{\lfloor\rho^{\prime}N\rfloor}$ steps for a fixed rational $\rho/8<\rho^{\prime}<\rho/2$, including construction, reachability, running the algorithm and verification. Accept if any trial accepts. In \No{} none can accept. In \Yes{} it suffices that one trial fits and succeeds, with probability at least $2/3$ in the randomized case. This would contradict the hypothesis, after solving bounded cases directly. We need never identify the successful trial in advance.

\sub{11.1}{A prescribed ratio}

Write $x=\log k$. Let $f$ be eventually positive and nondecreasing with
\[f(x)=\Omega(\log x),\qquad f(x)=o(x),\qquad f(2x)=O(f(x)).\tag{\hypertarget{dst.equation.8}{8}}\]

\statement{25}{Theorem 25.} Assume CNF-ETH. For every $f$ satisfying \eqn{8}, no uniform DST algorithm has both ratio $2^{O(f(x))}$ and worst-case time $n^{o(x/f(x))}$, even on the graphs of Lemma~\ttn{21}.

\pf Suppose the ratio is at most $2^{af(x)}$ for a fixed $a>0$ and large $k$. In Lemma~\ttn{21} use $c=1$. Consider the largest $h\le\lfloor N^{1/4}\rfloor$ with $af(x_{h})\le\log N$. Every fixed positive $h$ qualifies eventually since $x_{h}=\Theta(h\log N)$ and $f(x)=o(x)$, so the chosen $h$ tends to infinity. At the cap, $\log x_{h}=\Theta(\log N)$ gives $f(x_{h})=\Omega(\log N)$. Otherwise $x_{h+1}\le2x_{h}$ and $af(x_{h+1})>\log N$ give the same bound by doubling. Hence
\[f(x_{h})=\Theta(\log N), x_{h}/f(x_{h})=\Theta(h).\]

This trial takes $2^{o(N)}$ time including construction and verification, and its ratio is at most $N$. Try every block count, testing for a feasible solution of cost at most $NU_{h}$. Neither $a$ nor $f$ needs to be computed.\done

For an efficiently computable $j=\Theta(x/f(x))$, Theorem~\ttn{4} gives $\log(2\cdot\text{ratio})=O(\log j+x/j)= O(f(x))$ in time $n^{O(x/f(x))}$. The cubic dependence on $j$ in~[\ct{30}, Theorem $12.3$] also suffices for this order. For $f(x)=\omega(\log x)$, taking $j\ge2x/f(x)$ of this order attains $2^{f(x)}$ itself for large $k$. For fixed rational $\varepsilon>0, u=\lceil x\rceil$ and $j=\lceil u/(\varepsilon\lfloor\log u\rfloor)\rceil$, Theorem~\ttn{4} gives ratio $O_{\varepsilon}(x^{2+\varepsilon}/(\log x)^{2})$ in time $n^{O_{\varepsilon}(x/\log x)}$.

\begin{center}\begin{tabular}{ll}\toprule Allowed ratio, $x=\log k$&Order of the exponent in base $n$\\\midrule Some $x^{O(1)}$&$x/\log x$\\ $2^{(\log x)^2}$&$x/(\log x)^2$\\ $2^{\sqrt{x}}$&$\sqrt{x}$\\ $2^{x^\gamma(\log x)^\delta}$, $0<\gamma<1$&$x^{1-\gamma}/(\log x)^\delta$\\ $2^{x/\log x}$&$\log x$\\\bottomrule\end{tabular}\end{center}

Take fixed rational $\gamma,\delta$ for the algorithmic examples. In the square-root example $h=\Theta(\log N)$, so $\log k=\Theta((\log N)^{2})$ and $\log n=\Theta(N/\log N)$. Here $2^{\sqrt{\log k}}$ is polynomial in $N$, whereas $2^{\sqrt{\log n}}$ would exceed the proved gap.

\sub{11.2}{A product without a prescribed ratio}

Use the worst-case measures of~[\ct{30}, Section $11$]. Fix a uniform algorithm with finite worst-case time and approximation guarantee. Take feasible, simple, unit-cost layered inputs of maximum total degree three, with the root in the first layer, nonempty terminal set in the last layer and positive depth. Use consecutive vertex names and a canonical encoding. Thus the domain at bounded order is finite. Let $T(n,k)$ and $r(n,k)$ be the separate maxima of time and ratio on this domain with at most $n$ vertices and at most $k$ terminals, taking one on an empty domain. For randomized algorithms take the worst time over tapes and the least ratio attained with probability at least $2/3$ on each instance. Set
\[\tau(n,k)=\log\max\{n,T(n,k)\}, \lambda(n,k)=\log(2r(n,k)).\]

Both are nondecreasing in both arguments. Their maxima may be witnessed by different inputs. The lower bounds also apply to larger finite worst-case measures on a more general domain.

\statement{26}{Theorem 26.} Assume CNF-ETH for deterministic algorithms and its bounded-error version for randomized algorithms. Fix $b>0$ and $0<\theta\le1$. There is $\delta>0$ such that for every uniform DST algorithm there are pairs $(n,k)$ with arbitrarily large $n$ for which
\[b\log\log n\le\log k\le(\log n)^\theta,\quad\tau(n,k)\lambda(n,k)\ge\delta\log n\log k.\tag{\hypertarget{dst.equation.9}{9}}\]

The union of shortest paths has ratio at most $k$ in polynomial time, attaining this order uniformly. Theorem~\ttn{4} and~[\ct{30}, Theorem $12.3$] attain it at the polylogarithmic end as well. The hard pairs can move within the indicated range. Theorem $11.1$ of~[\ct{30}] treats the prescribed curve $\log k= \lceil(\log n)^{\theta}\rceil$ for each rational $0<\theta\le1$ with a power saving in its hypothesis.

If the ratio stays small at all our sizes, we use a smaller instance. This is the only step of the product proof that uses a PCP.

\statement{27}{Lemma 27.} For each fixed rational $0<\eta<1/10$ there is a deterministic reduction from the formulas in our hypothesis to this graph class, with a computable budget $V$. Both the order and construction time are at most $2^{N^{3\eta}}$ for large $N$. In \Yes{}, $\mathrm{OPT}\le V$. In \No{}, $\mathrm{OPT}>N^{\eta}V$.

\pf Put $q=\lceil N^{2\eta}\rceil$. The constant-gap PCP theorem followed by parallel repetition of the clause-versus-variable game~[\ct{32}, Theorem $2.24$ and Lemma $3.2$] gives a bipartite projection game with perfect completeness and soundness at most $1/(100q^{2})$. Indeed an unsatisfied constant fraction bounds one-round success away from one. With $O(\log N)$ repetitions the size is $2^{O(\log^{2}N)}$ and the alphabets have size $N^{O(1)}$, since the input length is polynomial in $N$. A left label gives a satisfying three-bit assignment for each clause in the question tuple. A right label is a tuple of answer bits. Repeated coordinates may be answered independently. Each edge projects the left answers to the queried bits. Use the uniform distribution on the edge multiset $E$, delete isolated vertices and put $M=|E|$.

Make a set of price $\deg(v)$ per label of each vertex $v$. For each edge $e=uv$ from left to right and subset $U$ of the right alphabet of size at most $q$, make an element $(e,U)$. Only endpoint labels can cover it. A left label covers it if its projection lies in $U$, a right label if it lies outside $U$. A satisfying labeling covers all elements at price $2M$. Every element is coverable in either case. If $U$ is the entire right alphabet, any left label covers it. Otherwise a right label outside $U$ does.

For a cover, list the purchased labels at each vertex. If its price is below $qM/4$, the expected sum of the two list sizes on a uniform edge is below $q/4$. On at least three quarters of the edges both sizes are at most $q$. Taking the right list itself as $U$ forces a left label projecting into that list. Independent uniform choices from all lists, arbitrary on empty lists, now satisfy at least $3/(4q^{2})$ of the edges in expectation. This contradicts soundness in \No{}.

To implement the prices in a layered graph let $K$ be the number of elements and $\Delta$ the largest degree. Start with one path of length $\Delta K$ from the root. For each set of price $d$, branch off at depth $(\Delta-d)K$ with a private path of length $dK$. From its end draw one arc to each covered element, making the elements the terminals. All arcs cost one. \Yes{} costs at most $(3M+1)K$, since $\Delta\le M$. \No{} costs at least $qMK/4$ on private paths alone. Use Lemma~\ttn{11} and take $V=2P(3M+1)K$. The gap is at least $q/32>N^{\eta}$ for large $N$. The logarithm of the time and order, including degree reduction, is $O(\log^{2}N+q\log N)=o(N^{3\eta})$.\done

\textit{Proof of Theorem~\ttn{26}.} Decrease $\theta$ to a positive rational if needed. Take $a=\theta/5, \eta=a/10, h_{\max}= \lfloor N^{a}\rfloor$ and use $A,B$ of Lemma~\ttn{21} with $c=1$. For $h_{0}\le h\le h_{\max}$ set
\[X_{h}=\lceil AN/h\rceil, Y_{h}=Bh\lceil\log N\rceil, (n^{+}_{h}, k^{+}_{h})=(2^{X_{h}},2^{Y_{h}}).\]

Fix $h_{0}$ with $Bh_{0}>2b$ and $A/h_{0}<\rho/16$. Both $(X_{h},Y_{h})$ and the adjacent $(X_{h-1},Y_{h})$ for $h>h_{0}$ lie in the logarithmic range of \eqn{9} for large $N$, since $a<\theta(1-a)$. Choose $\delta$ so that $2\delta Bh_{0}<\eta$ and $8AB\delta/\eta<\rho/16$. Suppose an algorithm has $\tau\lambda<\delta\log n\log k$ throughout the range for all sufficiently large $n$.

First crossing. Let $h$ be the first index with $\lambda(n^{+}_{h}, k^{+}_{h})\ge\eta\log N$, if any. Since $\tau\ge\log n$, at $h_{0}$ we have $\lambda<\delta Y_{h_{0}}<\eta\log N$. The pair $(n^{+}_{h-1},k^{+}_{h})$ dominates both consecutive pairs. Using the lower bound on $\lambda$ from index $h$ we get
\[ \tau(n^+_{h-1},k^+_{h-1})\le\tau(n^+_{h-1},k^+_h)<\frac{\delta X_{h-1}Y_h}{\eta\log N}\le\frac{8AB\delta}{\eta}N.\]

At $h-1$ the ratio is below $N^{\eta}$, so the trial testing cost at most $NU_{h-1}$ succeeds. The construction, verification and running time fit the limit.

No crossing. Here $\lambda(n^{+}_{h_{\max}},k^{+}_{h_{\max}})<\eta\log N$. Use Lemma~\ttn{27} with the smaller bounds $n^{\prime}=2^{\lceil N^{1/3}\rceil}$, $k^{\prime}=2^{\lceil N^{3\eta}\rceil}$. They contain the auxiliary graph and are dominated by the last pair, since $1/3<1-a$ and $3\eta<a$. They meet the required range since $3\eta<\theta/3$. Thus the ratio is below $N^{\eta}$, and $\lambda\ge1$ gives $\tau(n^{\prime},k^{\prime})=O(N^{1/3+3\eta})=o(N)$. Test cost at most $N^{\eta}V$. Trying all block counts and this smaller graph gives the contradiction. The rational powers in the cutoffs admit integer comparisons.\done

\statement{28}{Corollary 28.} Assume CNF-ETH. For rational $0<\theta<1$, evaluate $\tau_{x},\lambda_{x}$ at $(2^{x},2^{\lceil x^{\theta}\rceil})$. If $\lambda_{x}= O(\log x)$, then $\tau_{x}\lambda_{x}\ge cx^{1+\theta}$ for infinitely many integers $x$, for some $c>0$.

\pf Suppose $\tau_{x}\lambda_{x}=o(x^{1+\theta})$, and bound the ratio by $x^{C}$ eventually. Use Corollary~\ttn{22} with allowed power larger than $C+2$. For $x=\lceil C_{0}N/h\rceil$ with $C_{0}$ large, the two size bounds contain this graph and $x^{1+\theta}=\Theta(N\log N)$. If $\lambda_{x}\ge\eta\log N$, where $\eta=\theta/50$, then $\tau_{x}=o(N)$ and the gap beats $x^{C}$. Otherwise use Lemma~\ttn{27} at $x^{\prime}=\lceil N^{1/3}\rceil$ on the same curve. Its bounds contain the smaller graph, $\lambda_{x'}\le\lambda_{x}<\eta\log N$, and $\tau_{x'}=o((x^{\prime})^{1+\theta})=o(N)$. Run both trials, using the strict \No{} threshold for the first and $N^{\eta}V$ for the second.\done

\sub{11.3}{Comparable logarithms of the two sizes}
When $\log k=\Theta(\log n)$ the parameter choice of \co{22} would require $\zeta=0$. We use the binary grid and a different encoding in \sx{9}. This gives a loss smaller than any fixed power of $\log n$.
\stat{29}{Theorem 29}{Assume CNF-ETH. For each fixed $c>0$ there is $C>0$ such that no deterministic DST algorithm achieves ratio $O((\log n)^c)$ in time
\[
 n^{o\left(\log n\,/\,2^{C(\log\log\log n)^2}\right)} .
\]
This holds for unit-cost layered digraphs of maximum total degree three with $\log k=\Theta(\log n)$.}

\noindent\textit{Proof of \thm{29}.} Round $c,d$ up to positive integers. In \sx{9} choose
\[
 m=2,\qquad R=d\lceil\log N\rceil,\qquad N^{8d+c}<p<2N^{8d+c}.
\]
Then $2^R\ge N^d$, the individual degree is $D=h$ and the address length is $L=\lceil(R+1)\log p\rceil=O(\log^2 N)$. All calculations take place over $\F_p$.

\lead{Encoding a block.}Use the binary map of Hajiaghayi and Yun~[\ct{30}, Appendix B.2, equation (32)]. It has one distinct record per seed. Claiming a bit gives the full image for truth and half for error. The seed and record lengths and logarithms of preprocessing and evaluation time are $2^{O((\log L)^2)}$. Indeed, in their notation $w_0=O(L)$, $J,T\le2^{O((\log L)^2)}$ and the work is $2^{O(w_0+J+T)}$. Claim bit one at the address of the proposed value in the Boolean table $T_i$. With $\lceil2\log p\rceil$ independent copies the false fraction is at most $p^{-2}$, as required by \lem{20}.

For a sufficiently large fixed integer $C_0$ put $W=2^{C_0\lceil\log\lceil\log N\rceil\rceil^2}$. The combined record length and log work per record, including preprocessing, are at most $W$. Append $W$ independent seed bits and copy them unchanged to the label. Thus $w=O(W)$ and $\log t=\Theta(W)$ with the same image fractions.

\lead{Balancing the sizes.}Choose $h=\lceil\sqrt{N/W}\rceil$. By \eqn{3}, using $Z\le W$ and $W=N^{o(1)}$,
\[
 \log k=R\log p+h\log t=\Theta(\sqrt{NW}),\qquad
 \log k\le\log n=O(N/h+hW)=O(\sqrt{NW}).
\]
\lem{11} preserves these orders. By \lem{20} the gap after reducing degrees is at least $p/[2h(2h+2R+1)]$, exceeding every constant times $(\log n)^c$. Construction takes $2^{O(\sqrt{NW})}=2^{o(N)}$ time. As $\log\log\log n=\log\log N-1+o(1)$, for sufficiently large $C$ the denominator in the theorem is at least $W$. Hence the algorithm would decide satisfiability in $2^{o(N)}$ time.

The exclusion holds for Node-Weighted Group Steiner Tree as well. Use $h+R$ stages in \sx{6}. Private prices start at $k$ and decrease by a factor of at least two. The construction preserves the rate $h/p$ on choice cost, with $k$ groups or $4k^2$ at diameter four. Both logarithms retain their order.\done

\sub{11.4}{Few transitions with arbitrary prices}
\stat{30}{Corollary 30}{For every fixed $a>0$ and $k\ge4$, layered DST with at most $aH$ transitions admits a deterministic $O_a(H\log k)$-approximation in time $n^{O_a(H)}$. Under CNF-ETH, for any fixed $c>0$, time $n^{o(H)}$ is insufficient for ratio $O((\log n)^c)$ even with terminals last and prices in $\{1,\ldots,k\}$ constant on each transition.}
\pf In the path tree of \ssx{7.1} give every terminal occurrence a private free chain to the last layer, preserving continuations through the occurrence. Lifting and projection preserve the optimum. At depth $\ell\le aH$ this takes $n^{O(\ell+1)}$ vertices. Apply the deterministic $O((\ell+1)\log(2k))$ rounding of~[\ct{30}, Section~12.3].

For the lower bound take $h=\lceil N^{1/4}\rceil$, $R=4d$ in \lem{21} with an integer $c'\ge c$ in place of $c$. Before reducing degrees, contract each private path to one arc of its length. There are $2(h+R)+1$ transitions and $k=p^Rt^h$ terminals. Since $\log t\ge2\log p\ge 2(d+c'+6)\log N$ and $\log\log k=(1/4+o(1))\log N$, choosing $c'$ large enough gives $2(h+R)+1\le aH$. Still $H=\Theta_{a,c,d}(h)$, the order only decreases and the gap suffices as in \thm{5}.\done

\sub{11.5}{Paying to reach a subtree}
Assume all $k\ge2$ terminals are reachable. Prune a feasible out-tree $T$ and attach a private free leaf to each terminal. This lets us mark a terminal even when it lies on the path to another. Write $B(T)$ for the root and all vertices with at least two children in the augmented tree.

\stat{31}{Proposition 31 (Grouping)}{For integers $r\ge1$, $b\ge2$, any $r$ marked private leaves can be partitioned into groups of size at most $b$ in edge-disjoint subtrees rooted in $B(T)$. At most $2r/b$ groups have a root different from $s$.}
\pf Work upwards from the marked leaves. A mark starts as a singleton. Each child passes at most one nonempty remainder of size at most $b/2$, together with the subtree joining it to that child. Add these items one at a time, extending each by its edge to the current vertex. Close a group as soon as its size exceeds $b/2$ and start afresh. It has size at most $b$ and uses at least two children. Pass the remainder up, closing it at $s$ if necessary. Only the remainder uses the edge to the parent. This proves edge-disjointness, and counting marks gives the bound.\done

\gap If $\OPT=0$, use free reachability. Otherwise define
\[
 R_{\rm br}=\min_{T\ \mathrm{optimal}}\max_{v\in B(T)} d_G(s,v),
 \qquad \rho_{\rm br}=kR_{\rm br}/\OPT .
\]
Distances allow shortcuts outside $T$. We have $0\le\rho_{\rm br}\le k$ since each path in an optimum costs at most $\OPT$.

\stat{32}{Proposition 32}{For $1\le j\le\lceil\log k\rceil$ there is a deterministic $O(1+j^2\rho_{\rm br}^{1/j})$-approximation for DST in time $n^{j+O(1)}$. The algorithm needs neither $R_{\rm br}$ nor $\rho_{\rm br}$.}
\pf Take all freely reachable terminals. While terminals remain, add the tree of least cost per new terminal among the trials below. Always use original costs. Charge this density to each terminal first reached in that iteration. Finally prune the union to an out-tree.

With $r>0$ terminals left, let $U_a$ be the minimum cost to reach at least $a$ of them. For each $1\le a\le r$ we can obtain a tree with positive gain and
\[
 \frac{\text{cost}}{\text{number of newly reached terminals}}
       \le O(j)a^{1/j-1}U_a . \tag{\hypertarget{dst.equation.10}{10}}
\]
For $a=1$ take a shortest path to a closest remaining terminal. Otherwise start \app{C} afresh with the residual count truncated at $a$. Run only the first round for each budget, doubling from the least positive arc cost until reaching or exceeding the sum of all costs. At some $U_a\le B\le2U_a$, \lem{39} gains at least $a/2$ units and \ssx{C.5} bounds cost per credited unit by $O(jB)a^{1/j-1}$. Actual gain is at least credited gain. For $j>\lceil\log a\rceil$ use $j'=\lceil\log a\rceil$, since $j'a^{1/j'}\le2j$. Discard stalled trials. All loops outside the first round cost polynomial factors.

\lead{Charging the greedy steps.}Fix an optimum $T$ attaining $R_{\rm br}$. While $z=rR_{\rm br}/\OPT\ge2$, use \prop{31} with $b=\lfloor z\rfloor$. Reconnecting the tops to $s$ costs at most $(2r/b)R_{\rm br}\le4\OPT$. Thus some group of size $a\le b$ has $U_a/a\le5\OPT/r$. By \eqn{10} we pay at most $O(j)z^{1/j}\OPT/r$ per new terminal. Charge a gain of $g$ to indices $r,\ldots,r-g+1$. Since $r^{1/j-1}$ is nonincreasing, this prefix costs at most
\[
 O(j)(\rho_{\rm br}/k)^{1/j}\OPT\sum_{r=1}^k r^{1/j-1}\le O(j^2)\rho_{\rm br}^{1/j}\OPT .
\]
\lead{The remaining terminals.}Let $S$ be the set left when $z$ first falls below two. Whenever a terminal $t\in S$ is covered, its charge is at most $d_G(s,t)$ by the singleton trial in that iteration. In $T$ the tails from the last vertex of $B(T)$ on each path to the corresponding private leaf are edge-disjoint. A shared edge would be followed by another branch. The remaining cost is therefore at most
\[
             \sum_{t\in S}d_G(s,t)\le |S|R_{\rm br}+\OPT<3\OPT .
\]
This includes $S=\varnothing$ and gives exactness when $R_{\rm br}=0$.\done

\sub{11.6}{Matching bounds for unit-cost layers}
\noindent\textit{Proof of \thm{6}.} Each terminal requires a distinct entering arc. Thus $\OPT\ge k$. If some optimum has all branch vertices within distance $D_h$ of $s$, then $R_{\rm br}\le\min\{D_h,\OPT\}$ and $\rho_{\rm br}\le\min\{D_h,k\}$. The ratio follows from \prop{32}. In particular this applies to a layered graph of height $D_h$.

\lead{Upper bounds.}Let $x=\log k$, $u=\lceil x\rceil$ and $D_h\le2^{x^\theta}$. For (i) fix rational $0<e<\eps$ and take $j=\lceil u^\theta/(e\lfloor\log u\rfloor)\rceil$. Then $D_h^{1/j}\le u^e$. For (ii) and $0<\alpha\le\theta$ take $j=\lceil2u^{\theta-\alpha}\rceil$. The log ratio is at most $x^\alpha/2+O(\log x)$ and $x\le\log n$. Both choices are at most $u$ eventually and use integer comparisons. Solve bounded $k$ exactly. At $\alpha=\theta$ this uses $j=2$ and only the branch bound. In the layered case shortest paths also suffice since $kD_h\le D_h\OPT$.

\lead{Increasing the terminal count.}The following construction also applies to the hierarchy gaps in \app{G}. Start with a unit-cost layered instance of order $n_0$, height $D_0$ and $k_0$ terminals, with the root first, all terminals last and total degree at most three. For our time lower bounds we obtain it using \lem{11}. Reject unreachable terminals before invoking any approximation. Identify the leaves of a full outward binary tree of height $p$ with the roots of $2^p$ disjoint copies. We require the old root to have outdegree at most two, as in \lem{11}. Layering, the last layer of terminals and the degree bound are preserved. Every connecting edge is forced, so
\[
 n=2^p(n_0+1)-1,\quad k=2^pk_0,\quad D_h=p+D_0,\quad
 \OPT=2^p\OPT_0+2^{p+1}-2 .\tag{\hypertarget{dst.equation.11}{11}}
\]
A gap between $U\ge1$ and $GU$ retains a factor at least $G/3$. In both reductions private lengths start at $k_0$ and decrease by factors at least two. Including exits and the final arc costs only $O(k_0)$ transitions. Thus $D_0=O(k_0\log n_0)$ after degree reduction.

\lead{Lower bound for (i).}Use \co{22} with the stated $\theta$ and the desired power $c$ rounded up in \lem{21}. Write $X=\log n_0$. We have $\log k_0=\Theta(X^\theta)$ and $X^{1+\theta}/\log X=\Theta(N)$. Take $p=C\lceil X\rceil$ for a sufficiently large constant integer $C$. Indeed $\log(D_0+p)\le\log k_0+O(\log X)\le x^\theta$ since $x\ge CX$. Now $x=\Theta(\log n)=\Theta(X)$. Using $\log k_0=\Theta(h\log N)$ and $X=\Theta(N/h)$ in \co{22}, we get
\[
 \frac{x^\theta}{\log x}\log n
   =\Theta\left(\frac{X^{1+\theta}}{\log X}\right)
   =\Theta\left(\frac{(N/h)h\log N}{\log X}\right)=\Theta(N).
\]
The gap is at least $N^{\lceil c\rceil+2}/3$ and exceeds every constant times $(\log n)^c$. Construction and verification cost $2^{O(X)}=2^{o(N)}$. A purported $n^{o(x^\theta/\log x)}$ algorithm would therefore decide satisfiability in $2^{o(N)}$ time, contradicting CNF-ETH.

\lead{Lower bound for (ii).}Choose rationals $a>\alpha$, $b>\beta$ with $a+b<\theta$. With $m$ links let $X=m^{1/(1+b)}$, $h=\lceil X^b\rceil$, $g=\lceil X^a\rceil$. In \ssx{A.3} use $d=\lceil\lceil\log m\rceil^{1/3}\rceil$, $r=\lceil m^{1/d}\rceil=X^{o(1)}$. Then $d(r-1)\le2^g$ eventually. The reply length $2gdr$ is $gX^{o(1)}$, the address length is $O((\log m)^{4/3})$ and \lem{34} gives $\log t_0=X^{o(1)}$. Writing $\ell$ for the evaluation alphabet's bit length, we obtain
\[
 \log k_0=2gd+3h(2gdr)\ell\log t_0=hgX^{o(1)}=X^{a+b+o(1)} .
\] The order and work are at most $2^{O(X)}$ since $m/h\le X$. The log gap is at least $g-O(\log h)$ after degree reduction.

Take $p=\lceil X\rceil$ in \eqn{11}. Now $x=\Theta(\log n)=\Theta(X)$, $\log(D_0+p)=o(X^\theta)$ and the log gap dominates $x^\alpha$. Total time is $2^{O(X^{1+\beta})}$, saving a fixed power since $X^{1+\beta}=m^{(1+\beta)/(1+b)}$ and $m=O(L)$ in the SAT bit length. This contradicts SH. All rational power roundings can be made by integer comparisons.\done

\lead{Why padding is needed.}In (i) the unpadded graph has $\log k_0=\Theta((\log n_0)^\theta)$. Its time lower bound is already sharp in the old terminal count. The copies increase the logarithm of that count to order $\log n_0$ while increasing the height by only $O(\log n_0)$. This is what makes the lower bound hold simultaneously with the height restriction and $k=n^{\Theta(1)}$.

\sub{11.7}{A logarithmic guarantee in the height}
Discard unreachable vertices. For each terminal $t$ subtract $b_t=\min_{e\in\delta^-(t)}c_e$ from all prices of arcs entering $t$. Let $c^0$ be the resulting prices and $d(v)$ the new distance from $s$. For $R\ge0$ put
\[
             p_R(v)=(d(v)-R)_+,\qquad A_R=\sum_t(b_t+p_R(t)).
\]
\stat{33}{Proposition 33}{Given an integer $D_b\ge2$, suppose some optimum $T$ has $kR\le D_b A_R$ for $R=\max_{v\in B(T)}d(v)$. A deterministic DST algorithm takes time $2^{O(D_b)}n^{O(1)}$ and has ratio at most $1+\ln D_b$, and at most $\ln D_b-\ln\ln D_b+o(1)$ as $D_b$ grows. At unit costs it suffices that every branch of some optimum is within original distance $D_b$ of $s$.}
\pf At unit costs $A_R\ge k$ and distances only decrease. Choose the largest $R\in\{d(v):v\in V\}$ with $kR\le D_b A_R$. Zero qualifies. The radius of $T$ is a candidate, so every branch of $T$ has $d(v)\le R$. Write $p=p_R$ and set $c'(u,v)=c^0(u,v)+p(u)-p(v)$. These prices are nonnegative by the triangle inequality. Telescoping caps the root distances at $\min\{d(v),R\}$.

For any pruned feasible out-tree $S$ let $q_S(v)$ count children after adding the private leaves. Since every terminal is entered once, summing over the original arcs gives
\[
 c'(S)+A_R=c(S)+\sum_{v\in V(S)\setminus\{s\}}(q_S(v)-1)p(v).
\]
Every $q_S(v)\ge1$, and $p$ vanishes on $B(T)$. Hence $c(S)\le c'(S)+A_R$ with equality on $T$. The modified optimum is $\OPT-A_R$. If $A_R=0$ then $R=0$ and free reachability suffices. Otherwise use units of $A_R/k$. Restoring the original prices adds at most $k$ to a pruned tree. All root distances are at most $D_b$, so shortest paths give $W\le kD_b$ for the scaled modified optimum $W$.

\lead{Exact quotas.}Put $b=8D_b$. With $r$ terminals left find a cheapest tree reaching at least $a$ of them for each $1\le a\le\min\{b,r\}$. Add the witness of least modified cost per new terminal. Repeat with unchanged prices and prune the final union.

On the remaining terminals use a perfect hash family~[\ct{43}, Theorem~3(iii)] to try $a$-colorings in $2^{O(a)}n^{O(1)}$ time, making every prescribed $a$-set colorful in some trial. Give each color a sink with free incoming arcs from its members. Covering the sinks requires $a$ distinct terminals and some trial admits an optimum quota tree. For the minimum cost $F(v,S)$ from $v$ to the sinks in $S$ use modified distances $d'$ for singletons and otherwise take
\[
 F(v,S)=\min_{w,\,\varnothing\ne I\subsetneq S}
        \{d'(v,w)+F(w,I)+F(w,S\setminus I)\}.
\]
Split at the first branch for one inequality. For the other take the union and prune. The time per coloring is $3^an^{O(1)}$, hence $2^{O(D_b)}n^{O(1)}$ overall.

\lead{Density and cost.}Apply \prop{31} in a modified optimum. The groups cost at most $W$ and reconnecting their tops adds at most $(2r/b)D_b=r/4$. Thus some group of $a$ marks costs at most $a(W/r+1/4)$ including reconnection. Its quota trial costs no more. Singletons give density at most $D_b$. Charge $1/4+\min\{D_b,W/r\}$ per gain as in \prop{32}. This bound is nonincreasing in $r$, so for $z=W/k$ the original cost in the chosen units is at most
\[
 k+k/4+\int_0^k\min\{D_b,W/y\}\,dy
       = k+k/4+W(1+\ln(D_b/z))
\]
by continuity at zero. Dividing by the original optimum $k+W$ gives ratio at most
\[
 1+\frac{1/4+z\ln(D_b/z)}{1+z}\le 1+\ln D_b
\]
since $1/4+z\ln(1/z)\le1/4+1/e<\ln2$. The maximum on the left occurs at $\ln(D_b/z_*)=5/4+z_*$ and equals $\ln D_b-\ln z_*$. Since $z_*\sim\ln D_b$, the assertion follows.\done

\lead{Scope.}Entrance prices may vanish. A unit path with every nonroot vertex required has branch radius zero after subtraction. At unit costs direct arcs are optimal if all terminals are adjacent to $s$. A branch bound of one alone admits the Set Cover incidence graph with $s$ joined to the sets and all elements required. Its optimum is $k$ plus the minimum cover size.

\sect{12}{What remains open}

\textbf{One curve at a time.} Theorem~\ttn{25} addresses a prescribed ratio. The product in Theorem~\ttn{26} allows the terminal count to vary. Can one prove the conclusion of Corollary~\ttn{28} for arbitrary ratios on every prescribed curve, including $\theta=1$? Theorem~\ttn{29} improves on every fixed power of $\log n$ below one in the exponent, but $2^{C(\log\log\log n)^{2}}$ still exceeds $\log\log n$ asymptotically.

\textbf{The best ratio.} Can the $O(H\log k)$ ratio of~[\ct{28}, \ct{26}] be attained in $n^{O(H)}$ time on unrestricted DST~[\ct{30}, Section $22$]? Theorem~\ttn{4} and Appendix~\tagto{appendix.E}{E} approach this question from different directions. A product bound up to constants cannot distinguish this ratio from $(\log k)^{3}$, since the logarithms have the same order. The lower bounds in Appendix~\tagto{appendix.F}{F} count separate occurrences. For the independent sampler with shared children, we study guarantees at mixtures of prescribed solutions in~[\ct{7}]. Selecting a special optimum is a separate question.

\textbf{The assumption.} Can SH alone give the $n^{o(H)}$ exclusion? A simulation in $2^{o(N)}$ time violates polynomial-clause CNF-ETH but need not save a fixed power in the bit length of the SAT input.

\sect{A}{Polynomial evaluations for the time tradeoff}

We prove Theorem~\ttn{2} using the same $m$ links, choices $F_{1},\ldots,F_{h}\subseteq E$ of Section~\tagto{section.2}{2} and the graph of Section~\tagto{section.4}{4}. We change only the tests and the records. For positive integers $g,d$ with $d(\lceil m^{1/d}\rceil-1)\le 2^{g}$, our two error fractions will satisfy $\eta,\xi\le2^{-g}$. The first bound concerns a missed link. The second must hold for the union over all incorrect answers of one stage.

\sub{A.1}{Two evaluations}

Put $r=\lceil m^{1/d}\rceil$ and give each link a different address in $\{0,\ldots,r-1\}^{d}$. For a set $F$ of links let
\[P_F(X)=\sum_{e\in F}\prod_{\nu=1}^d X_\nu^{j_\nu(e)}\quad\text{over }\mathbb F_2,\]
where $j_{\nu}(e)$ is digit $\nu$ of the address of $e$.

\textbf{Detecting a missed link.} Use all $M=2^{2gd}$ tests $x=(x_{1},\ldots,x_{d})$, where each $x_{\nu}\in\mathbb{F}_{2}[T]$ has degree below $2g$, including the zero polynomial. Stage $i$ should return $y_{i}=P_{F_{i}}(x)$. This fits in $D=2gdr$ bits since its degree is at most $d(r-1)(2g-1)$. A reply gives $h$ such $D$-bit strings $u_{i}$, interpreted as coefficient vectors. It is legal when $\sum_{i}u_{i}=P_{E}(x)$. A partition passes every test.

A missed link contributes a monomial with coefficient one to $Q=P_{E}+\sum_{i}P_{F_{i}}$. The probability that $Q(x)=0$ is at most
\[\eta=d(r-1)2^{-2g}\le2^{-g}\]
for large $m$. Indeed, a univariate polynomial over the integral domain $\mathbb{F}_{2}[T]$ has at most its degree many distinct roots, by successive division by monic linear factors. In $d$ variables expose the first $d-1$ coordinates. By induction the leading coefficient in the last variable vanishes with probability at most $(d-1)(r-1)2^{-2g}$. Otherwise the last coordinate contributes at most $(r-1)2^{-2g}$.

\textbf{Detecting an incorrect answer.} Choose $3D$ different points $a$ of a field $K$ of characteristic two and size $3D\le|K|<(3D)^{2}$. We can build it by repeated quadratic extensions of $\mathbb{F}_{2}$. In each field $z^{2}+z$ takes equal values at $z$ and $z+1$. Find a missing value $c$ by enumeration and adjoin a root of the irreducible quadratic $Z^{2}+Z+c$. This squares the size and doubles the binary representation length. Stop at the first size at least $3D$. All arithmetic tables take polynomial time in $D$.

For a choice $F$ make one table of the $\ell=\log|K|$ bits of $P_{F}(v)$ for every $v\in K^{d}$. A test $x$ and point $a$ specify the entry containing the true value
\[y(a)=P_{F}(x_{1}(a),\ldots,x_{d}(a)).\]

If $u\ne y$, then $u-y$ has fewer than $D$ roots in $K$. Thus the proposed values $u(a)$ disagree with the table in more than $2D$ bit positions, counting a separate position for every point and bit.

\sub{A.2}{Reading a bit with a short record}

\noindent Hajiaghayi and Yun~[\ct{30}, Lemma~10.2 and Appendix~A] give the bit guarantee for $N_0\ge4$. We give a direct proof using restricted intersections~[\ct{29}, \ct{27}] and shifted queries~[\ct{22}, \ct{1}], ordering the subset sizes to keep the record length $O(\log t_0)$.

\statement{34}{Lemma 34.} Every binary table of length $N_{0}\ge2$ has $t_{0}$ distinct records with a common set of $t_{0}$ labels, where $t_{0}$ depends only on $N_{0}$. Given a record, a position and a proposed bit, a public rule gives a label. Over all records the true bit gives every label and the false bit gives exactly half. A record uses $O(\log t_{0})$ bits, with $\log t_{0}=2^{O(\sqrt{\log N_0}\log\log(4N_0))}$. Individual records and labels take polynomial time in $N_{0}$.

\pf Put $w=\lceil\log(2N_{0})\rceil$. Let $a$ be the least power of two at least $\sqrt w$ and $b$ the least power of three at least $a$. Give the positions distinct names, each a set of size $s=ab-1$ in $[2s]$. Choosing one element from each of $s$ pairs suffices since $2^{s}\ge N_{0}$. Mark the names whose table bit is one.

Call the subsets of size $a-1$ red and those of size $b-1$ blue. Two names $S,H$ meeting in $j$ points have common subset counts
\[\binom{j}{a-1}\bmod 2=[a\mid j+1],\qquad\binom{j}{b-1}\bmod 3=[b\mid j+1].\]

For the first equality, write $j=va+u, 0\le u<a$, and read the coefficient of $X^{a-1}$ in $(1+X)^{j}= (1+X^{a})^{v}(1+X)^{u}$ modulo two. The same argument works modulo three. Both indicators equal one precisely for $S=H$, since $a,b$ are coprime and $1\le j+1\le ab$.

A seed consists of a coloring $z$ of all blue sets by $\mathbb{Z}/3\mathbb{Z}$ and a bit. The color $z(H)$ of a name is the sum of the colors of its blue subsets. The record stores the seed and, for each red set and each color, the parity of the number of marked names of that color containing the red set.

To read position $S$, let $z^{+}$ add one to each blue subset of $S$. Pair $(z,0)$ with $(z^{+},1)$. This partitions the seeds because the shift is invertible. Both records recover $z$ and hence the same color $c=z(S)$. Each sums its own stored parities for color $c$ over the red subsets of $S$, obtaining $f_{0}, f_{1}$, respectively. A marked name can affect $f_{0}+f_{1}$ only if it shares an odd number of red sets with $S$ and its color changes. Only $S$ qualifies, and its color changes from $c$ to $c+1$. Thus $f_{0}+f_{1}$ in $\mathbb{F}_{2}$ is the requested bit.

For a proposed bit $u$ the respective labels are $(z, f_{0})$ and $(z, f_{1}+1+u)$. They differ exactly for a true proposal. If $A,C$ count red and blue sets, then $A\le C$ since $a-1\le b-1\le s$. We have $t_{0}=2\cdot3^{C}$, and the record takes at most $1+2C+3A=O(\log t_{0})$ bits. Finally $C\le (2s)^{b-1}=2^{O(\sqrt w\log w)}$. Enumerating subsets and scanning the marked names for a given seed takes polynomial time.\done

\textbf{Combining the bits.} Use Lemma~\ttn{34} on the table of length $N_{0}=|K|^{d}\ell$. Take independent records for all $3D\ell$ point--bit pairs, even for repeated addresses. A stage has $t=t^{3D\ell}_{0}$ records and as many labels. A correct answer realizes all labels. Each wrong $u$ realizes at most a $2^{-2D}$ fraction. Since the same polynomial $u$ supplies all proposed bits, the union over wrong answers has fraction at most
\[\xi=2^{D}2^{-2D}=2^{-D}\le2^{-g}.\]

\sub{A.3}{Balancing the two sizes}

For $k=Mt^{h}$ the partition costs at most $(2h+1)k$ in \Yes{}. In \No{}, Lemma~\ttn{10} bounds the number of terminals served at private cost $P$ by $2^{1-g}P$. Serving all costs at least $2^{g-1}k$.

\textbf{Counting prefixes.} Lemma~\ttn{34} uses at most as many red sets as blue sets. Thus a prefix fits in $O(h\log t)=O(\log k)$ bits, where
\[\log k=2gd+3hD\ell\log t_{0}\ge hD.\]

At each distinct prefix enumerate the $2^{O(m/h+1)}$ choices and their $t$ records, merging equal prefixes by sorting. At a full prefix try $M2^{hD}\le k^{2}$ test--reply pairs. Each private path has length at most $k$. Computing a table and processing individual records take polynomial time in $m,N_{0},D$. Hence if $X$ is the larger of the logarithms of graph order and construction time, then
\[\log k\le X=O(m/h+\log k+\log N_{0}+\log m).\]

\textbf{Parameters.} Fix a rational $1/2\le\tau<1$. For $z=\lceil\log m\rceil$ and $s=\lceil z^{5/6}\rceil$, take
\[h=\lceil m^{1-\tau}\rceil, g=\lceil m^{2\tau-1}\rceil2^{s}, d=\lceil z^{1/3}\rceil, r=\lceil m^{1/d}\rceil.\]

All roundings use integer comparisons. Since $\log r=O(z^{2/3})$ and $g\ge2^{s}$, we have $d(r-1)\le2^{g}$ for large $m$, as needed for the missed-link bound. Now $\ell=O(\log D)=O(z)$, so $\log N_{0}=O(z^{4/3})$ and $\log t_{0}=2^{O(z^{2/3}\log z)}$ by Lemma~\ttn{34}. Using $m/h\le m^{\tau}\le hg$ gives, for a constant $C$,
\[m^{\tau}2^{s}\le hg\le\log k\le X\le C\log k\le m^{\tau}2^{s+O(z^{2/3}\log z)}=m^{\tau+o(1)}.\]

In particular $\log n=\Theta(\log k)$. The estimates persist under Lemma~\ttn{11} and Section~\tagto{section.6}{6}, since they retain $k$ demands or replace them by $4k^{2}$.

\textit{Proof of Theorem~\ttn{2}.} Allow $0\le\alpha<1, \beta\ge0$ and even ratio $2^{O((\log n)^{\alpha})}(\log n)^{O(1)}$. Since $\alpha+\beta<1$, we can choose a rational $\tau$ with
\[ \frac1{2-\alpha}\le\tau<\frac1{1+\beta}.\]

Then $\alpha\tau\le2\tau-1$, so
\[ \frac{X^\alpha}g\le m^{\alpha\tau-2\tau+1}2^{-(1-\alpha)s+o(s)}=o(1),\qquad\log X+\log h=o(g).\]

The factor $2^{s}$ gives the saving even at equality. Thus the $\log$ ratio plus $\log(2h+1)$ is $o(g)$. Degree reduction loses at most a factor two in the gap. For vertex costs the \Yes{} cost per group is $O(h)$ and the \No{} rate remains $2^{1-g}$, since $k\ge2^{g}$.

Reject an unreachable terminal or empty group. Otherwise accept only a verified feasible solution strictly below the \No{} bound, scaling the directed threshold by the factor in Lemma~\ttn{11} after degree reduction. This decides SAT for large $m$, and bounded cases can be solved directly. For input bit length $L$ we have $m=O(L)$. Including construction and verification, time $n^{O((\log n)^{\beta})}$ therefore gives SAT time $2^{L^{\tau(1+\beta)+o(1)}}$, contradicting SH since $\tau(1+\beta)<1$.\done

\textbf{Weighted depth.} Before reducing degrees, replace each private path by one arc costing its length in $[1,k]$. This preserves the optimum and gives depth $2h+1$. For any rational $\beta<\gamma<1-\alpha$, take $\tau=1/(1+\gamma)$. Since $\log k\ge m^{\tau}$, the same exclusion holds at depth $O((\log k)^{\gamma})$.

\sub{A.4}{SAT running time}

For rational $0\le\alpha<1$ take $\tau=1/(2-\alpha)$. The assumed approximation for either problem would give SAT time
\[2^{L^{(1+\beta)/(2-\alpha)+o(1)}}.\]

Compare~[\ct{30}, Theorem $11.2$]. For real $\alpha$, choosing a slightly larger rational $\tau$ incurs an arbitrarily small fixed loss in the exponent of $L$.

For a polynomial-time polylogarithmic approximation the lower-order term can be made explicit. Keep $h=\lceil\sqrt m\rceil$ and take
\[ d=\left\lceil\frac{\sqrt z}{\lceil\log z\rceil}\right\rceil,\quad r=\lceil m^{1/d}\rceil,\quad g=2^{\lceil\sqrt z\rceil\lceil\log z\rceil}.\]

Now $\log r,\log D,\ell=O(\sqrt z\log z)$, so $d(r-1)\le2^{g}$ for large $m$ and $\log N_{0}=O(z)$. Lemma~\ttn{34} gives $\log t_{0}=2^{O(\sqrt z\log z)}$. The same count gives $X=O(\log k)\le\sqrt m2^{O(\sqrt z\log z)}$ and $\log X+ \log h=o(g)$. Thus SAT takes time
\[2^{\sqrt L\,2^{O(\sqrt{\log L}\log\log L)}}.\]

The decision test never accepts a false instance and accepts a true one whenever the algorithm succeeds. This gives the randomized exclusions under randomized SH~[\ct{42}, Section $7$].

\sub{A.5}{A sharper estimate using a different bit encoding}

We can improve the lower-order term for both problems using the same graph construction and the same two polynomial tests. Use only the binary encoding of~[\ct{30}, Appendix B.$2$] described in Section~\tagto{subsection.11.3}{11.3} in place of Lemma~\ttn{34}. The truth and error fractions are identical. Use $d=z=\lceil\log m\rceil$, so $r=2$. For a sufficiently large constant integer $C$ put
\[W=2^{C\lceil\log z\rceil^{2}}, h=\lceil m^{1-\tau}/W\rceil, g=\lceil m^{2\tau-1}W\rceil.\]

Now $D=4gz, \ell=O(z)$ and an address has $\lceil\log N_{0}\rceil=O(z^{2})$ bits. The $3D\ell=O(gz^{2})$ copies together need at most $gW$ bits per record and $2^{O(gW)}$ work per record, including preprocessing. Append $gW$ free seed bits to each stage record and copy them to its label. This preserves both image fractions and makes $\log t=\Theta(gW)$. Prefixes therefore still fit in $O(\log k)$ bits. Since $g\ge W$, we have $d(r-1)\le2^{g}$. The count in Appendix~\tagto{subsection.A.3}{A.3} gives
\[\log k=\Theta(hgW)=\Theta(m^{\tau}W), X=O(m/h+hgW)=O(m^{\tau}W).\]

For $\tau\ge1/(2-\alpha)$ we have $X^{\alpha}/g=O(W^{\alpha-1})=o(1)$ and $\log X+\log h=o(g)$. Thus taking equality for rational $\alpha$ gives SAT time
\[2^{L^{(1+\beta)/(2-\alpha)}2^{O_{\alpha,\beta}((\log\log L)^{2})}}.\]

This includes $2^{\sqrt L\,2^{O((\log\log L)^{2})}}$ in the polynomial-time polylogarithmic case. For DST compare~[\ct{30}, Theorem B.$1$ and Appendix B.$3$]. The weighted depth and real-exponent conclusions above also apply.

\sect{B}{Saved vertices and exact budgets}

We first prove the upper bound with $n^{O(j)}$ time. It also suffices for the upper bound at the boundary of Theorem~\ttn{2}. The more precise $n^{j+O(1)}$ bound is proved in Appendix~\tagto{appendix.C}{C}.

\textbf{A walk with witnesses.} We use~[\ct{6}, Theorem $3$(i)]. Suppose a directed walk with prescribed endpoints and budget visits a set of at most $\kappa$ vertices of value $W$, possibly visiting others. For a normalized monotone submodular function given by a value oracle, a deterministic polynomial-time algorithm finds a walk with these endpoints and budget of value $W/O(\log(2\kappa))$ or more. It needs $\kappa$, but the witnesses can be unknown. We count arithmetic and oracle queries, allowing polynomial bit factors for polynomial-bit rational answers.

In a graph of states with a fixed start, add free arcs to a common sink. Evaluate a set of states by the value of their current vertices, ignoring the sink. This preserves submodularity since a repeat of a current vertex has zero marginal. We will use the following observation several times.

\statement{35}{Lemma 35.} Suppose a walk from the start has at most $\kappa$ designated witnesses of value $W$. Every visited state can be reached from the start for at most $\Lambda\le B$, and the walk costs at most $\Lambda+A(B-\Lambda)$ for an integer $A\ge1$. One call with budget $B$ gives value at least $W/O(A\log(2\kappa))$.

\pf Keep the longest prefix costing at most $B$. If an arc remains, discard it and restart at its head with limit $B-\Lambda$. Repeat with this smaller limit. There are at most $A$ pieces, since $A$ discarded arcs with their preceding pieces would cost strictly more than $B+(A-1)(B-\Lambda)$. Both endpoints of each discarded arc survive. Restore each later piece's full initial state, including any saved vertices, by a path of cost at most $\Lambda$. Append a free sink arc to every piece. By subadditivity one of these walks of cost at most $B$ carries witnesses of value at least $W/A$. Apply the cited theorem. The algorithm needs neither $A$ nor $\Lambda$.\done

\textbf{Where to return.} Keep a current vertex and a stack of $h$ vertices. Start at the root with empty stack. Besides traversing arcs at their costs, one may save the current vertex if there is room or pop back to the most recently saved vertex, both for free. This gives $O(n^{h+1})$ states. Every pop returns to a vertex already reached, so the traversed arcs contain a rooted out-tree reaching every visited vertex.

\statement{36}{Lemma 36.} For integers $p,h\ge1$, every rooted out-tree with at most $p^{h}$ leaves admits a walk using $h$ stack positions that visits the whole tree, returns to its initial state and traverses each arc at most $p$ times. Saved vertices occur in order along the current root path, allowing repetitions. The bottom position, when used, holds the root.

\pf For $h=1$ visit each leaf on a separate trip, saving and restoring the root. Otherwise retain the vertices with more than $p^{h-1}$ leaves below them. If none remain use induction. The retained subtree has at most $p$ leaves by disjointness. Make a separate trip to each of these leaves as before. On the first visit to each retained vertex explore all branches leaving the subtree there. Each branch, including its entering arc, is rooted at that attachment and has at most $p^{h-1}$ leaves. Apply induction with the remaining $h-1$ positions. The arc sets are disjoint.\done

\statement{37}{Theorem 37.} For a normalized monotone submodular function $f$ on vertices given by a value oracle, fixed root, budget $B\ge0$ and $1\le\kappa\le n$, let
\[ W_\kappa=\max\{f(Y):Y\subseteq V(T),\ |Y|\le\kappa,\ T\text{ a rooted out-tree of cost at most }B\}.\]

For every integer $j\ge1$, a deterministic $n^{O(j)}$-time algorithm returns a rooted out-tree within budget of value at least $W_{\kappa}/O(j\kappa^{1/j})$.

\pf If the value is positive prune an optimum to paths to its witnesses. Follow a costliest root-to-leaf path of cost $\Lambda$ once. Before advancing at each vertex explore every hanging branch, including its entering arc, by Lemma~\ttn{36} with $h=2j$ and $p=\lceil\kappa^{1/(2j)}\rceil$. The walk costs at most $\Lambda+p(B-\Lambda)$. Every visited state can be restored for at most $\Lambda$ by following its tree path and saving the listed ancestors. Use Lemma~\ttn{35} with one witness per designated vertex and project. Since $\log(2\kappa)=O(j\kappa^{1/(2j)})$, the claim follows. For zero value the root suffices.\done

This handles arbitrary nonnegative rational costs with the original budget. For additive prizes compare~[\ct{30}, Theorem D.$1$].

\statement{38}{Corollary 38.} For every integer $j\ge1$, DST admits a deterministic $O(j^{2}k^{1/j})$-approximation in time $n^{O(j)}$.

\pf Check feasibility and zero optimum by reachability. Double guesses from the least positive cost until reaching or exceeding a feasible tree cost, and fix $\mathrm{OPT}\le B\le2\mathrm{OPT}$. With $u>0$ terminals left, apply Theorem~\ttn{37} with $\kappa=u$, counting the remaining terminals reached. If $u^{\prime}$ remain afterwards then $u-u^{\prime}=\Omega(u^{1-1/j}/j)$. By concavity the round costs at most
\[O(jB)(u-u^{\prime})u^{1/j-1}\le O(j^{2}B)\big(u^{1/j}-(u^{\prime})^{1/j}\big).\]

Sum over at most $k$ rounds, abandoning stalled guesses and keeping the cheapest feasible union.\done

\textbf{Choosing the parameter.} For $0<\alpha<1$ rational, take $j=\lceil2\lceil\log n\rceil^{1-\alpha}\rceil$. The logarithm of the ratio is at most $(\log n)^{\alpha}/2+O(\log\log n)$. Thus ratio $2^{(\log n)^{\alpha}}$ takes time $n^{O((\log n)^{1-\alpha})}$, solving bounded sizes directly. At $\alpha=1$ use the union of cheapest paths, of cost at most $k\mathrm{OPT}\le n\mathrm{OPT}$. For the polylogarithmic bound solve $k<4$ directly. Otherwise, for any fixed $\varepsilon>0$ take rational $0<e\le\varepsilon, u=\lceil\log k\rceil$ and $j=\lceil u/(e\lfloor\log u\rfloor)\rceil$. Then $k^{1/j}\le u^{e}$, giving ratio $O_{\varepsilon}((\log k)^{2+\varepsilon}/(\log\log k)^{2})$ in $n^{O_{\varepsilon}(H)}$ time. All roundings here use integer comparisons. Recursive greedy~[\ct{13}, \ct{33}] also attains the fixed-power exponents~[\ct{37}, Proposition $18.3$]. The quadratic dependence on $j$ stated in~[\ct{13}, Theorem $4$] used a height bound corrected by~[\ct{33}], as noted in~[\ct{28}, STOC version, footnote $1$]. Our argument uses a walk.

\sub{B.1}{Vertex costs and the exponent of the running time}

Orient each edge both ways, charging the head. Add a source with an arc to $s$ of price $c_{s}$ and a free sink per group reached from its members~[\ct{19}]. An undirected tree lifts by orientation. Pruning a directed solution to an out-tree and removing the added vertices gives the reverse conversion since each retained vertex is paid for once. For $k\le n$ use the directed algorithm on $n+k+1$ vertices with the parameter chosen using the original $n$. Since $j\le\lceil\log k\rceil$ in Theorem~\ttn{4}, the factor $3^{j}$ from replacing $n$ by at most $3n$ is polynomial.

\textbf{Why the leading coefficient costs more work.} The algorithm above uses a stack with $2j$ positions. Even listing its states can cost $n^{2j}$. A polynomial-time algorithm on that state graph proves the right order of the exponent, but gives no control over the coefficient of $j$. Theorem~\ttn{4} has just one factor of $n$ to spend at each level of recursion.

Here is the accounting behind Appendix~\tagto{appendix.C}{C}. Split the comparison tree into a connecting subtree and smaller trees hanging from it. A large child can use almost the entire remaining recursion depth. For these children we try each possible root once. Several children may have the same root. One trial there bounds the number of leaves left uncovered in every such child. If we discard that trial, we count its gain just once for the whole group.

A small child can skip $a$ levels. This saves a factor of $n^{a}$ in running time and leaves more of the allowed cost per terminal for reaching that child. We use the savings to find a walk through many attachment points. The walk needs only two stack positions. Grouping the skipped depths into scales $C,2C,4C,\ldots$ means that reaching a child which skips $a$ levels requires only $1+\log(a/C)$ nested searches. The cost in running time per such child, including the search, is bounded by
\[n^{O(1+\log a)}n^{i-a+O(1)}\]
at level $i$. A large enough constant $C$ makes the savings pay for all the searches. The remaining issue is that a search can change its earlier decisions as it proceeds. Appendix~\tagto{appendix.C}{C} bounds how many leaves disappear under all those changes together.

\sect{C}{Nested walks for Directed Steiner Tree}

We prove Theorem~\ttn{4}. To keep the running time at $n^{j+O(1)}$ we can spend one factor of $n$ per level. At level $i$ we try every vertex as a root for a call at level $i-1$. A smaller subtree can drop $a$ levels at once. We use the time saved to search for a walk visiting several such roots.

Each level adds a fixed price $p$ to the allowed cost per unit of gain. A call one level down can therefore contribute $p$ per unit to reach its root. A call $a$ levels down can contribute $ap$. The proof bounds the gain left in the comparison tree once all trials have failed.

\textbf{Credits.} We prove the result for a normalized, monotone, integer-valued submodular function $f$ on vertex sets, given by a value oracle and truncated at the quota $k\le n$. For DST count terminals. Maintain a set $Z$ of credited vertices. A call returns a tree from its root reaching a newly credited set $X$, with gain
\[f_{Z}(X)=f(Z\cup X)-f(Z).\]

It need only reach $X$. We may pass through other vertices without crediting them. Preserve $X$ when pruning and fix all tie breaking.

Order the vertices of one optimum tree as $v_{1},\ldots,v_{l}$ and put $Y_{r}=\{v_{1},\ldots,v_{r}\},Y_{0}=\varnothing$. For the proof attach $f(Y_{r})-f(Y_{r-1})$ free leaves to $v_{r}$. At credits $Z$ keep the first
\[f(Z\cup Y_{r})-f(Z\cup Y_{r-1})\]
of them active. By submodularity these counts only decrease as credits grow. They sum to $k-f(Z)$. Thus crediting $X$ deactivates exactly $f_{Z}(X)$ leaves in total and at most that many in any subcollection. An active leaf at $v$ implies $f_{Z}(\{v\})>0$. Monotonicity holds within each sequence of credits. Different histories may have incomparable credits.

\textbf{Rounding and rounds.} Test feasibility and zero optimum on the reachable and freely reachable sets. Double guesses from the least positive arc cost until reaching or exceeding the sum of arc costs. Fix $\mathrm{OPT}\le B\le2\mathrm{OPT}$. Delete arcs costing more than $B$ and round remaining costs up in units of $B/n$. Use these integers for all distances and walks. The optimum tree has at most $n-1$ original arcs, so its rounded cost is at most $2n$.

At the start of each round prune the optimum to paths to the $u=k-f(Z)>0$ active leaves and fix this tree throughout the round. Write
\[b=2^{\max\{1,\lceil(\log u)/j\rceil\}}, \lambda=4(C+1)nu, p=Kb\lambda, L=\lceil\log(2b)\rceil.\]

Here $C\ge8$ is a sufficiently large constant power of two chosen in the running time analysis, and $K$ a sufficiently large absolute integer.

\sub{C.1}{Splitting the comparison tree}

A level-$i$ comparison has between one and $b^{i}$ assigned leaves, including any deactivated later. It consists of a rooted connector and edge-disjoint subtrees called units, attached at their roots to the connector. Units contain all assigned leaves and meet only at attachments. Initially $i=j$, the connector is a point and the tree is one unit. We only use comparisons produced by the following recursion. At level zero we have a path to one leaf.

\textbf{The core.} At level $i>0$ put $m=b^{i-1}$. Size counts assigned leaves. Leave units of size at most $m$ intact. In each larger unit retain all vertices with more than $m$ descendant leaves and the edges between them. Together the retained parts and the old connector form the core, of cost $S$. Each edge from a retained vertex to a nonretained one starts a new unit rooted at its tail, consisting of that edge and its descendants.

\textbf{Long children.} A new unit of size $t\le b^{i-C}$ forms a child with a point connector at level $i-a$. Take the largest scale $a\in\{C,2C,4C,\ldots\}$ with $t\le b^{i-a}$. For any such scale, at most
\[P_{a}=\min\{b^{2a},2^{\lceil\log u\rceil}\}\]
long children have scale at most $a$. Indeed, each has more than $b^{i-2a}$ leaves and their sets are disjoint. They are also nonempty subsets of the $u$ assigned leaves. The core pruned to all long attachments has at most $b$ leaves. Each such leaf lies in a retained part with more than $m$ assigned descendants, disjoint for distinct leaves.

\textbf{Short children.} Group intact units along the old connector. Separately in each opened unit group its remaining new units along the retained part. In each tree work upwards. At $v$ the items are the units attached there and one nonempty remainder, if any, from each child. Each item has size at most $m$.

If the items total at least $m$, close each separately as a short child at $v$ and pass nothing up. Otherwise pass them together as one remainder. Close any final nonempty remainder at the root. A short child has level $i-1$ and a connector joining its root to its units' attachments. Only one remainder can cross an edge. Each comparison edge is therefore passed to at most one child.

The threshold is reached at most $b$ times on disjoint sets of at least $m$ leaves. The old connector and the opened units give at most $b+1$ final remainders, hence at most $2b+1$ distinct short roots overall. For example, at $i=C$ and $b=4$ a new singleton goes straight to level zero. Two items of size $3m/4$ meeting at a vertex close as separate short children. Two of size $m/4$ pass upwards together.

\textbf{How often an edge is charged.} Let $\Phi$ be the path cost at level zero and otherwise put $\Phi= S+\sum_{e}\Phi_{e}$, summing over children. An edge first entering a core at level $i$ lies in a newly retained part. Only units born there of size greater than $b^{i-C}$ can carry it into a child connector. Separating the old connector from each opened unit is essential. At subsequent levels only intact units can carry this edge farther. Once a unit opens, its descendants are grouped separately. By level $i-C+1$, if positive and reached, all remaining carriers open because the threshold is $b^{i-C}$. The edge follows at most one line of descent and cannot pass to level $i-C$. Thus each edge is counted in at most $C$ cores and one final path. At the top $\Phi\le2n(C+1)$.

\sub{C.2}{One short trial per vertex}

The algorithm knows the root, level and credits of a call. Only the analysis sees a comparison.

\statement{39}{Lemma 39 (Cost and surviving leaves).} For any starting credits extending those at the start of the round, a level-$i$ answer of gain $g$ costs at most $(i+1)pg$. In every comparison at this root and level at most $\Phi/\lambda$ assigned leaves remain active after crediting the answer.

At the top $\Phi/\lambda\le u/2$, so this implies that each round gains at least $u/2$. We prove the lemma by induction on $i$.

At level zero scan all vertices at rounded distance at most $p$. For each with positive marginal, buy a shortest path and credit the vertex. Integrality bounds the cost by $pg$. If the assigned leaf at $v$ survives, $v$ still has positive marginal. Its distance must exceed $p\ge\lambda$, so $\Phi/\lambda\ge1$.

At positive level start with the empty answer and update credits only on acceptance.
\begin{enumerate}
\item For each reachable vertex $v$ in fixed order, run one short trial at $v$ at level $i-1$. For distance $d$ to $v$ and trial gain $g^{\prime}$, keep the trial and a shortest path to $v$ if $pg^{\prime}>d$.
\item For $i\ge C$ try each integer movement budget $D=0,\ldots,2n\lceil\sqrt b\rceil$ in order. At each budget repeatedly buy a successful walk as defined below until the search fails.
\end{enumerate}
Prune the union. Each accepted short trial costs at most $ipg^{\prime}+d\le(i+1)pg^{\prime}$ by induction. Successful walks will satisfy the same cost bound and give positive gain.

The trial at $v$ leaves at most $\Phi_{e}/\lambda$ active leaves in each short child $e$ rooted there, by induction. Discarding the trial restores at most $g^{\prime}\le d/p$ in their union. These roots lie on the core, so $d\le S$. Later purchases can only help. In total at most
\[ \sum_{e\text{ short}}\Phi_e/\lambda+(2b+1)S/p\]
short leaves survive. For some tried $D\le2\sqrt bS$ we shall show that upon failure at most
\[ \sum_{e\text{ long}}\Phi_e/\lambda+O(LD/p)\tag{\hypertarget{dst.equation.12}{12}}\]
long leaves survive. With no long children use $D=0$ without searching. Since $L\le2\sqrt b$, the two errors sum to $O(bS/p)=O(S/(K\lambda))\le S/\lambda$ for large enough $K$. All implied constants here are independent of $C,K$. Thus \eqn{12} will complete the induction.

\sub{C.3}{Searching a walk with changing credits}

The algorithm can keep only polynomially many histories. A replacement must preserve the state, movement spent and score so that the walk can continue. It may change the credited vertices. We will bound the union of the leaves lost to all histories on one execution.

\statement{40}{Lemma 40 (History search).} Let $N\ge2$ be a power of two. A deterministic rule lists legal next letters over a finite alphabet. Starting with the empty word, construct a layered graph through layer $N$. Each state stores a legal word of its layer'$s$ length. Before layer $N$ it has exactly the transitions for legal next letters, one for each $z$, to a state storing a word ending in $z$. Along any execution of $t\ge1$ transitions, all stored words together have $O(t\log(2t))$ distinct nonempty prefixes. The number of rule evaluations and all other work are polynomial in $N$ and the alphabet size, with absolute exponents.

\pf Use phases of lengths $1,1,2,4,\ldots,N/2$. From each starting word $w$ of a phase of length $h$, apply~[\ct{6}, Lemma $6$] to suffixes $v$ with the rule evaluated at $wv$, appending directly for $h=1$. At each phase end retain one reached word per last letter and redirect to it. This bounds the number of starts per phase by the alphabet size. The construction uses the rule only to list legal letters at polynomially many states~[\ct{6}, Algorithm $4$ and Lemma $16$].

Each append and each position rewritten after a common prefix contributes at most one new prefix. The cited lemma bounds these writes in a phase by $O(h\log(2h))$ even if stopped early. Its final redirection costs at most $2h$ more. Phase lengths entered by step $t$ sum to at most $2t$.\done

\statement{41}{Lemma 41 (Actions of varying gains).} Under a deterministic rule let each action have a name and a summary from finite sets. Suppose each action gains $g\ge0$ and deactivates at most $g$ leaves, determined by replay from fixed initial credits. Give it length $1+\lfloor g/\gamma\rfloor$ for $\gamma>0$. With the horizon of Lemma~\ttn{40} the search can follow any legal proposal at each action boundary, preserving its final summary after replacement. It can take a last action even if only one position remains. In $t$ positions all complete action blocks ever stored along this execution, counted once per distinct history through their opening, have total gain $O(\gamma t\log(2t))$.

\pf The opening letter commits the entire gain and score, even if the horizon cuts the block short. Follow it by forced repetitions. Distinguish an opening from a repetition. Every letter stores the action name, final summary and number of repetitions still due. Thus replacement preserves all three and the next action can start only after a complete block. Permit stopping anywhere. A complete block of length $z$ supplies $z$ distinct prefixes ending at its letters. Different openings supply disjoint sets since parsing identifies the opening and replay fixes its gain. Sum $g\le\gamma z$ and apply Lemma~\ttn{40}.\done

\textbf{The search.} For $i\ge C$ use two stack positions as in Appendix~\tagto{appendix.B}{B}. Reserve the bottom slot for the call root, leaving $O(n^{2})$ states. At scale $a=C,2C,4C,\ldots\le i$, specify initial credits, start and end states including the stack, and a movement allowance. The outer search starts and ends at the call root with empty stack, at scale $C$ with allowance $D$. Put $T=\max\{1,D/p\}$ for all searches inside it.

At the current state offer a shortest move to any state, or buy the answer of a level-$(i-a)$ call at the current vertex without moving. If $2a\le i$, offer also a scale-$2a$ search from here to any state with any nonnegative integral allowance. Omit failed searches and allow staying put. Charge moves at their cost and nested searches at their full allowance, always within the remaining budget. Each action uses the current credits and updates them. An action of gain $g$ scores $ag/2$ plus its nested score if any.

Use Lemma~\ttn{41} with
\[N_{a}=8aP_{a}, \gamma_{a}=T/(a^{2}P_{a}).\]

The summary records the resulting stack state, cumulative movement charge and cumulative score. Action names include any selected endpoint and allowance. Replay fixes all other data. Try to complete every stored word, even the empty word, by a shortest move to the prescribed end. Return a highest scoring feasible completion, or report none.

Each unit gained at scale $a$ earns $a/2+a/4+\cdots+C/2<a$ over all enclosing searches. Its purchase costs at most $(i-a+1)p$ per unit on average by induction. Thus an outer walk of gain $g$ and score $s$ costs at most $(i+1)pg-ps+D$. Accept if $s\ge T$. This pays for movement and gives positive gain. Project only the assembled walk, since a nested search may pop to a vertex saved before it started.

\sub{C.4}{One count for all replacements}

By Lemma~\ttn{36} the core pruned to long attachments has a returning walk using these two stack positions and cost at most $\lceil\sqrt b\rceil S$. Specify one visit per attachment and shortcut between consecutive specified states, including the two endpoints. Its cost $D\le2\sqrt bS$ is tried since $S\le2n$.

Trace this walk at the failed search for $D$. Propose a purchase at each long child's attachment at its assigned scale, breaking ties arbitrarily. In a scale-$a$ interval propose the scale-$a$ purchases directly. For each intervening gap, including those at the ends, use a shortest move if it has no deeper purchases. Otherwise trace the gap at scale $2a$ and propose its returned answer. Use the gap's endpoint states and movement cost. Each proposal uses the credits currently stored, which may differ from those proposed earlier.

\textbf{Scores pay for the trace.} For an interval $I$ of scale $a$ let $A_{I}$ count its immediate proposals and $G_{I}$ sum their gains, including the gains of proposed nested answers. After each opening the stored score equals
\[aG_{I}/2+\sum_{J}\sigma_{J},\]
where $J$ runs over immediate nested proposals so far and $\sigma_{J}$ is their returned score. This follows because replacements preserve the summary. The remaining comparison segment always permits completion. If any score reaches $T$, finish immediately, even within a block. The returned score then propagates success all the way out.

At scale $a$ there are at most $P_{a}$ direct purchases and at most $P_{a}+1$ intervals, since only smaller-scale purchases divide the walk at that scale. Hence $\sum_{I:a(I)=a}A_{I}\le5P_{a}$. Before success, $G_{I}<2T/a$, so even counting complete blocks the length satisfies
\[t_{I}\le A_{I}+G_{I}/\gamma_{a}\le(5+2a)P_{a}<N_{a}.\]

Thus there is always room for the next opening. Since the search failed, every interval finishes and its displayed score is at most its returned score $\sigma_{I}$. Summing cancels the nested scores and gives $\sum_{I}a(I)G_{I}\le2\sigma_{\rm outer}<2T$.

\textbf{Count each missing leaf once.} Just before a direct proposal of gain $g_{e}$ for child $e$, at most $\Phi_{e}/\lambda+g_{e}$ of its leaves are active by induction, whether or not the proposed answer survives replacement. Consider any leaf active at the outer start but already missing at its proposal. Follow the chain of intervals containing that proposal. Some interval on this chain starts with the leaf active but the credits stored just before the next proposal on the chain make it inactive. Thus a complete block of that word deactivated it. We need only the union of these losses since the children's leaves are disjoint.

By Lemma~\ttn{41}, using $\log N_{a}=O(aL)$, the excess over $\sum_{e\text{ long}}\Phi_{e}/\lambda$ is at most
\[\sum_I\big(G_I+O(\gamma_a t_I\log N_a)\big)\le O(L)\sum_I\left(aG_I+\frac{TA_I}{aP_a}\right)=O(LT).\]

The last step uses the score bound and $\sum_{a}1/a\le2/C$. If $T=1$, all scores on the trace vanish by integrality, hence every proposed gain and every stored gain is zero. Otherwise $T=D/p$. This proves \eqn{12} and Lemma~\ttn{39}.

\sub{C.5}{Time and cost}

\noindent Each call makes at most $n$ short trials. The movement budgets are polynomially bounded and there are at most $k$ successful walks per call. Each horizon $N_a=8aP_a\le16au\le16ak$ is a power of two. For a gain $g$ the number of repetitions is
\[
 \lfloor g/\gamma_a\rfloor=\lfloor ga^2 P_a/T\rfloor\le k a^2P_a\le2a^2k^2 .
\]
Scores are integers at most $jk$, so the alphabet is polynomial. \lem{40} bounds rule evaluations. Each replays at most $N_a$ letters and tries polynomially many actions with at most one immediate subcall each. Store accepted trees, credits, endpoints, charges, scores and arcs including free arcs. Both local work and immediate subcalls per search have absolute polynomial bounds.

Dropping $a$ levels uses $1+\log(a/C)$ searches at level $i$. For an absolute $c$ independent of $C$ and $E(x)=c(1+\log(2x))$ the times therefore satisfy
\[
 R_i\le n^{E(i)}+nR_{i-1}+\sum_{\substack{a=C,2C,4C,\ldots\\ a\le i}} n^{E(a)}R_{i-a}.
\]
Choose $C$ so that $E(a)\le a/2$ for $a\ge C$. Divide by $n^i$. The first term is uniformly polynomial, $R_{i-1}/n^{i-1}$ has coefficient one, and the remaining coefficients sum to at most $\sum_{a\ge C} n^{-a/2}<1$. From the polynomial base case $R_j\le n^{j+O(1)}3^j=n^{j+O(1)}$ for $j\le\lceil\log k\rceil$.

\textit{Conclusion of the proof of Theorem~\ttn{4}.} For $\mathrm{OPT}\le B\le2\mathrm{OPT}$ each round gains at least $u/2$ at original cost per unit at most $(j+1)pB/n=O(jB)u^{1/j-1}$ since $b\le2u^{1/j}$. Charge leaves in order of deactivation. As $u^{1/j-1}$ is nonincreasing, total cost is at most
\[ O(jB)\sum_{u=1}^k u^{1/j-1}=O(j^2k^{1/j}\OPT).\]

Abandon any guess gaining less than $u/2$ in a round. Prune the union of accepted original arcs and keep the cheapest feasible tree at original costs. Guesses, rounding and distances use only a polynomial bit factor.\done

\statement{42}{Theorem 42 (Integer submodular quotas).} Let $f$ be normalized, monotone, integer-valued and submodular, given by a value oracle. For $2\le k\le n$ and integer $1\le j\le\lceil\log k\rceil$, there is a deterministic $O(j^{2}k^{1/j})$-approximation for a minimum-cost rooted out-tree of value at least $k$ in $n^{j+O(1)}$ time and oracle queries, allowing a polynomial bit factor.

\pf The proof used the function truncated at $k$ throughout. The active leaves count the remaining quota exactly and every marginal needs at most two oracle queries.\done

Examples include reaching any $k$ terminals, meeting $k$ groups and attaining matroid $\mathrm{rank}k$.

\sect{D}{Further consequences of the fixed-power bound}

Assume SH and fix $\alpha>0,\beta\ge0$ with $\alpha+\beta<1$. In each problem below ratio $2^{(\log n)^{\alpha}}$ in deterministic time $n^{O((\log n)^{\beta})}$ is excluded. For a polynomial change of order and a constant loss use any $\alpha<\alpha^{\prime}<1-\beta$ in the original bound.

\textbf{Node-weighted shallow-light trees.} In an undirected graph with vertex costs and unit lengths minimize the cost of a tree containing $s$ and all terminals subject to a radius bound from $s$ to the terminals or a diameter bound on the tree. Fix $1\le\lambda<3$ and $0<\rho\le1$. Even allowing a factor $\lambda$ increase in the bound and requiring only a fraction $\rho$ of the terminals, while keeping $s$ and comparing against the original optimum, the exclusion holds. For related partial guarantees see~[\ct{14}, Lemma $5.1$].

In the original clique construction of Section~\tagto{section.6}{6} each group leaf is at distance $D=b+1$ from $s$, where $b=h$. Choose an integer $a>\lambda/(3-\lambda)$ and put $L=aD$. Add a terminal per group joined to each member by a path of $L$ edges, using disjoint interiors and free new vertices. Since groups are nonempty, a breadth-first tree reaches all terminals within $D+L$ edges. A simple path from $s$ through a different terminal uses at least three added paths, one entering that terminal, one leaving and one entering its destination. Thus a path of length at most $\lambda(D+L)<3L$ ends through a group leaf with the entire preceding prefix in the old graph.

For radius $D+L$ the yes solution extends with one such path per group at cost at most $U$. In a no instance truncate the served paths at their leaves. They give a connected set covering at least $\rho k$ groups at cost at least $\rho k2^{g-1}$. For diameter take $a^{\prime}\ge2/\rho$ copies sharing only $s$, with bound $2(D+L)$ and yes cost at most $a^{\prime}U$. At most one copy can contain a served terminal at tree distance at least $3L$ from $s$, since two in different copies would be at distance at least $6L>2\lambda(D+L)$. Discard that copy if present. At least $\rho a^{\prime}k/2$ served terminals remain. Truncation leaves disjoint sets of choices across these copies. Their cost alone is at least $\rho a^{\prime}k2^{g-2}$, so division by $a^{\prime}U$ gives a gap of at least $\rho2^{g-2}/(h+2)$.

\textbf{Steiner Shortest Path Tree.} Minimize the number of nonterminals including $s$ in a tree giving shortest paths from $s$ to all terminals~[\ct{2}]. Hardness holds for unweighted undirected graphs of maximum degree three with all terminals equidistant, even with an additive allowance $n^{1-\delta}$ per path for fixed $0<\delta<1$, compared with the exact shortest-path optimum.

Forget directions in a feasible layered instance of Theorem~\ttn{2} on $N$ vertices. Replace each arc by a path of $a=N^{j}$ edges with fresh internal vertices, for an integer $j$ with $j\delta>2(1-\delta)$. The degree bound is unchanged and $n\le2aN^{2}$ implies $n^{1-\delta}=o(a)$. For a reachable vertex at depth $d$ the distance is $ad$. Simple paths use entire replacements. A backward step requires an extra forward step, giving length at least $ad+2a$. Thus every permitted root path goes forward for large $N$. Prune the tree to these paths. If it projects to $z$ arcs it has $az+1-k$ nonterminals. An optimal directed tree expands to an exact solution with $a\OPT_{\rm DST}+1-k$ nonterminals. Hence $az+1-k\le R(a\OPT_{\rm DST}+1-k)$ implies $z\le R\OPT_{\rm DST}$.

\textbf{Three covering problems.} The following transformations preserve the optimum of the original clique construction. For Weighted Connected Set Cover~[\ct{19}] give each group an element covered precisely by its members and force $s$ by one covered only by $s$. To distinguish sets add for each nonroot an element covered only by it and $s$.

For Subset Steiner Connected Dominating Set~[\ct{44}] add one terminal adjacent precisely to each group's members and another adjacent only to $s$. Connected sets of nonterminals dominating these terminals are exactly the original solutions. Each nonterminal has at most one terminal neighbor, but a terminal's neighbors need not form a clique. Thus the construction gives no hardness for the augmentation problems of~[\ct{44}]. For Node-Weighted Full Steiner Tree~[\ct{10}] give the added terminals cost zero and require them to be leaves. Attach each to a chosen neighbor in a spanning tree of the dominating set. Conversely deleting the terminal leaves recovers such a set.

\sect{E}{When the target ratio is attainable}

We give sufficient conditions for $O(H\log k)$ in $n^{O(H)}$ time, the question in~[\ct{30}, Section $22$]. One condition limits the number and height of pieces that form an optimum. Another limits the cost shared by many paths after exempting a few edges on each path. The algorithm need not know the pieces or exemptions.

\sub{E.1}{A single rounding argument}

Following~[\ct{30}, Section $12.4$], consider a rooted tree of choices and joints, with each occurrence separate. A completion visits the root, chooses one child at each visited choice and takes all children at each visited joint. Each leaf has a nonnegative cost and may report a label. A completion pays for all its visited leaves and receives their reports. The joint depth $J$ is the largest number of joints on a root-to-leaf path.

Give the root activation one. Nonnegative child activations sum to their parent's at a choice and equal it at a joint. For each label $t$ distribute one unit of nonnegative mass over leaves reporting it. At every node $A$ bound the mass $p_{A}(t)$ below it, including itself, by its activation $u_{A}$. Minimize the sum of leaf costs weighted by activations. A completion reporting all labels gives a feasible integral solution by sending each unit to one visited leaf.

\statement{43}{Lemma 43 (Rounding).} Given a feasible rational solution of value $V$ for $k$ labels, one can deterministically find completions jointly reporting all labels at total cost $O((J+1)\log(2k))V$, in polynomial time in the tree size and input and solution bit lengths.

\pf Sample independently at choices in proportion to activation. Each node is visited with probability $u_{A}$, so expected cost is $V$. For label $t$ let $Y_{t}$ be the sum of $p_{A}(t)/u_{A}$ over visited leaves. Ignore zero activations. Then $\mathbb{E}Y_{t}=1$. The diagonal terms of $\mathbb{E}Y^{2}_{t}$ contribute at most one. Two distinct leaves whose lowest common ancestor is a choice cannot both be visited. At a joint $A$, conditional independence of its children bounds the contribution of ordered pairs with that lowest common ancestor by $p_{A}(t)^{2}/u_{A}\le p_{A}(t)$. At each joint depth these masses sum to at most one. Thus $\mathbb{E}Y^{2}_{t}\le J+1$ and the probability of a report is at least $1/(J+1)$ by Cauchy--Schwarz.

The conditional bound $p_{A}(t)/((d+1)u_{A})$ at a node with at most $d$ remaining joints follows by the same calculation with conditional mean $p_{A}(t)/u_{A}$.

Take $r=(J+1)\lceil\log(4k)\rceil$ independent trials. The expected number of missed labels is at most $1/4$. Add the total cost divided by $2rV$, omitting this term when $V=0$ since all positive-probability outcomes then cost zero. Fix each choice to a positive-probability alternative without increasing the conditional expectation. Compute miss probabilities by averaging at choices and multiplying at joints and across trials. For expected costs use sums in place of products. The initial expectation is below one, so all labels are hit at cost at most $2rV$. The product of the probability denominators over all choices and trials and the cost denominators has polynomial bit length. We can use a basic optimal LP solution.\done

\sub{E.2}{Representing a subtree}

\statement{44}{Lemma 44.} Let $2\le q\le k$ and $h=\lceil\log_{q}k\rceil$. From a rooted binary tree of order at most $M\ge2$ with nonnegative edge costs and labels on some leaves, in $M^{O(q)}$ time one can build a tree of choices of joint depth $O(h)$. Every completion connects the root to its reports at no extra cost. For any subtree containing the root and any designation of at most $k$ labeled leaves there, some completion reports their labels at cost at most that of the subtree.

\pf We partition twice, first by size to bound the number of choices, then by the number of designated leaves to bound the depth. If $M<k$, replace $k$ by $M$ and $q$ by $\min(q,M)$, which cannot increase $h$.

\textbf{Partition rule.} A connected part may have one specified outgoing edge called the exit. Give the vertices weights of sum $W>0$ and fix an integer $d\ge2$. Mark the top. Work upwards, adding each vertex's weight to what its children pass up. Mark it if this exceeds $W/d$. Pass zero at marked vertices and the sum elsewhere. Include the head of the exit, if present, as a temporary marked leaf. Close marks under lowest common ancestors.

Fewer than $d$ weight tests succeed as they consume disjoint amounts greater than $W/d$. With the top and temporary leaf there are at most $d+1$ initial marks. Each added ancestor branches in their spanning tree, leaving at most $2d+4$ marks. Make a piece of each mark and each unmarked component. There are $O(d)$ pieces by the degree bound. An unmarked component has weight at most $W/d$ by the test at its top. It has at most one outgoing edge to a mark, including the temporary leaf. Two would have a marked lowest common ancestor in that component. Remove the temporary leaf.

\textbf{Partition by size.} Use unit weights and $d=a=\lceil M^{1/h}\rceil$. Recurse inside unmarked components with their possible exits. There are at most $h+1$ levels, since each descent divides size by at least $a$. In each call contract its pieces into a binary tree of $O(a)$ vertices, retaining the original edge for every tree edge. A contracted component has at most one outgoing edge including any exit.

\textbf{Partition by demand.} A task starts at the top of a connected part of a contracted tree. It may require reaching the original tail of one exit. Begin in the first contracted tree without a requirement. For an inherited requirement attach a temporary marked leaf at the vertex containing its tail. Enumerate all sets of at most $2q+4$ marks containing the top and any temporary leaf and closed under lowest common ancestors. Remove the temporary leaf. Choose a subtree of the resulting pieces rooted at the top piece and containing the piece with any requirement.

Pay for the chosen edges once and require all selected pieces jointly. Each must reach the original tails of its chosen outgoing edges and satisfy any inherited requirement. Unmarked components continue in the same contracted tree with at most one requirement. At a mark for a contracted component descend to its own partition with its possible requirement. A mark for an original vertex meets even two requirements immediately and reports its label if present. A task may instead pay for the unique path in the original tree from its top to its required tail and finish without reports, for free if there is no requirement. Attach costs and reports as leaves at the same joint as the subtasks. Induction gives connectivity.

In the comparison subtree, weight each contracted vertex by its number of designations and use the rule with $d=q$ whenever the total is positive. Choose the edges between pieces used by the subtree. Each inherited exit is reached within that subtree, and a part with no designations can finish by its path option. Each continuation in the same partition decreases a positive count by a factor at least $q$, and there are at most $h$ descents. Truncate at $2h+2$ steps and drop infeasible alternatives bottom up. The comparison pays no edge twice. A task guesses $O(q)$ marks among $O(a)$ vertices and makes $O(q)$ edge decisions. Even with separate copies the size is $a^{O(qh)}=M^{O(q)}$, since $a^{h}\le2^{h}M\le2M^{2}$.\done

\sub{E.3}{Catalogue trees and trees of bounded height}

A catalogue is a collection of explicit rooted out-trees whose vertices bear names from the input digraph, possibly repeated. Each edge represents a directed path between the indicated names and costs as much as that path. Write $N_{\rm cat}$ for the total order of the catalogue, rounded up to two if necessary. The catalogue may be empty.

For an integer $D\ge0$ a piece is either a connected subtree of a catalogue tree rooted at its top or a rooted out-tree of height at most $D$ on occurrences of input vertices. In the second kind of piece every edge stands for a reachable ordered pair and costs its directed distance. Height counts edges.

Start with a piece rooted at a vertex named $s$. Attach each successive piece by its top to an earlier vertex of the same name. Trees may be reused. Count costs with multiplicity and count names only at the vertices of pieces. Let $\mathrm{OPT}_{b,D}$ be the least cost of an assembly of at most $b$ pieces containing all terminal names. Projection and pruning give a DST of at most the assembly cost. For $D=0$ the second kind of piece contributes just a point.

\statement{45}{Theorem 45.} For integers $b\ge1$ and $2\le q\le k$ put $\ell_{b}=1+\lceil\log b\rceil$ and $h=\lceil\log_{q}k\rceil$. If $\mathrm{OPT}_{b,D}$ is finite, a deterministic algorithm finds a DST of cost
\[O\big((\ell_{b}+D+h)\log k\big)\mathrm{OPT}_{b,D}\quad\text{in time}\quad n^{O(\ell_{b}+D)}N^{O(q)}_{\rm cat}.\]

For an empty catalogue omit $h$ and $N^{O(q)}_{\rm cat}$. The output need not satisfy the piece or height bounds.

\pf A task $(v,y)$ must reach $y$ from $v$ and may report terminals. Start at $(s,s)$. A task can finish locally or guess two names $w,z$ and require the four tasks
\[(v,w),\quad (w,y),\quad(w,z),\quad(z,z).\tag{\hypertarget{dst.equation.13}{13}}\]

The first reaches $w$, from which the next two reach $y$ and $z$. Thus the reports are connected. A task $(v,v)$ may finish empty.

\textbf{Balancing attachments.} In a comparison assembly keep the two occurrences of every attachment separate, joining them by a red arc of cost zero. There are fewer than $b$ red arcs. Designate one occurrence of each terminal to report it. Maintain a witness occurrence for the request $y$ in each task.

Finish locally with no red arc. With one red arc, delete it to obtain an upper and a lower tree. Write $z$ for the common name of its endpoints. With $r\ge2$ red arcs we can detach whole child branches at a vertex named $z$ so that each resulting tree has at most $2r/3$ red arcs. The trees share the split vertex and partition the edges. To see this, descend through a child branch with more than $2r/3$ red arcs, counting its entering arc, while possible. After a descent at least $\lfloor2r/3\rfloor\ge r/3$ red arcs remain below. At the stopping vertex take a branch with at least $r/3$ red arcs or accumulate smaller branches until reaching $r/3$. The last addition keeps the count below $2r/3$ in the latter case.

\textbf{One request suffices.} If the witness lies in the lower tree, set $w=z$ and assign the upper and lower trees to the first two tasks in \eqn{13}. Finish the other two empty. Otherwise let $w$ name the lowest common ancestor in the upper tree of the witness and the split vertex, using the upper endpoint in the single-arc case. At this ancestor detach the child branches towards the witness and the split vertex. Omit a branch if its target is the ancestor itself. The two branches, when present, are distinct. Assign the upper remainder, these two branches rooted at the ancestor, and the lower tree to the four tasks in order. A missing branch gives a point.

All cuts use occurrences. Give each designation to a part containing it. No paid edge is repeated. Each recursive task keeps at most two thirds of the red arcs, so $\lceil\log_{3/2}b\rceil+1$ splits along a path suffice. Guessing two names per split with four children costs $n^{O(\ell_{b})}$ in size before local finishes. Each final part lies in a single original piece.

\textbf{Catalogue finish.} Guess an occurrence named $v$ and a descendant named $y$, allowing equality. There are at most $N^{2}_{\rm cat}$ guesses. Charge the unique path between them once and set its edge costs to zero in this copy. Each subtree at the chosen occurrence of $v$ can now be joined to that path. Give every terminal occurrence a private free reporting leaf and use free binary trees to bound outdegrees by two. Apply Lemma~\ttn{44} with $M=O(N_{\rm cat})$. Include the path charge as a fixed leaf cost at a joint. The comparison already contains the path.

\textbf{Height-bounded finish.} At a vertex occurrence report its name if it is a terminal. A request for its own name is satisfied immediately. With a level left, use a joint of $k+1$ independent slots. Each slot can do nothing or pay for a shortest path to a reachable name and continue there one level lower. If a request remains, force the first slot to continue with this request. The other slots have no request. At height zero allow only satisfied requests. Each used slot joins its path payment and continuation at a joint. The size is $n^{O(D+1)}$ and joint depth $O(D+1)$ since endpoints are chosen separately. Prune the comparison to the designations and witness. Every vertex now has at most $k+1$ children, and the first slot can follow the witness.

At every task choose among the splits and local finishes. Discard infeasible alternatives bottom up. The comparison gives a completion of cost at most $\mathrm{OPT}_{b,D}$. The local finishes are alternatives, so the stated bounds follow by applying Lemma~\ttn{43} once to the entire tree and projecting the union.\done

We will also use this construction before rounding. With an empty catalogue and $D=1$, any rooted tree of at most $b$ distance edges can use one piece per edge. For $b\ge1$ this takes size $n^{O(\ell_{b})}$ and joint depth $O(\ell_{b})$. The comparison can designate any subset of at most $k$ reports without specifying it in advance.

\sub{E.4}{The number of simple paths}

\statement{46}{Theorem 46.} For $k\ge4$ and each fixed $\eta>0$, DST admits a deterministic $O_{\eta}(\log^{2}k/\log\log k)$-approximation in time
\[\mathrm{poly}(|I|)(1+\Pi)^{O_{\eta}((\log k)^{\eta})},\]
where $|I|$ is the input length and $\Pi$ counts simple root-to-terminal paths.

\pf Reject unreachable terminals. Enumerate the path tree as in Section~\tagto{subsection.7.1}{7.1}. Attach a private free reporting leaf to each terminal occurrence, including internal occurrences. Suppress every unary nonroot, storing the replaced path and summing its costs. Binarize for free. All leaves are reports, so there are exactly $\Pi\ge k$ leaves and $O(1+\Pi)$ vertices. For example a single long chain ending in the only terminal now has just one report. A pruned optimum lifts at equal cost. In projecting a solution expand the stored paths and pay once per distinct input arc.

Fix rational $0<\rho<\min\{\eta,1\}$ and put $q=\lceil\lceil\log k\rceil^{\rho}\rceil$. Apply Lemma~\ttn{44} with $M=O(1+\Pi)$, designating one report of each label in the lifted optimum. The joint depth is $O_{\eta}(H)$. Apply Lemma~\ttn{43} to an optimal LP solution and project. The extra work is polynomial in the input length and the size of the expansion. This gives the stated bound.\done

When $\Pi\le n^{(\log k)^{1-\varepsilon}}$, take $\eta=\varepsilon/2$. Then $(\log k)^{1-\varepsilon/2}=O_{\varepsilon}(H)$, so the time is $n^{O_{\varepsilon}(H)}$.

\lead{Time on the path-count classes.}Fix rational $0\le\gamma<1$. On instances with $4\le k\le n$ and $\Pi\le n^{\lceil(\log n)^\gamma\rceil}$, the infimum exponent $\beta\ge0$ in $n^{O((\log n)^\beta)}$ for ratio $O(\log^2 k/\log\log k)$ is $\gamma$ under SH. For $\beta>\gamma$, take $0<\eta<\beta-\gamma$ in \thm{46} and use $\log_n(1+\Pi)=O((\log n)^\gamma)$. \co{17} excludes $\beta<\gamma$ already for a polylogarithmic ratio. Attainment for this sharper ratio at $\beta=\gamma$ remains open.

\sub{E.5}{Consequences for small descriptions}

Give each terminal a private sink on a free arc and use the sinks as terminals. Prune an optimum out-tree to the sinks and suppress unary nonroots, charging the cost of each replaced path to its new edge. Call this the compressed tree. A partition into rooted subtrees partitions its edges into nonempty connected sets. Parts may meet at vertices.

\statement{47}{Corollary 47.} For $k\ge4$ and fixed $a>0$, DST has a deterministic $O_{a}(H\log k)$-approximation in time $n^{O_{a}(H)}$ if the compressed tree of some optimum can be partitioned into at most $2^{aH}$ rooted subtrees of height at most $aH$.

\pf Take parts in order of nondecreasing depth of their tops. All root tops have the same name and a nonroot top is already present in the part containing its entering edge, whose top has smaller depth. Replacing each edge by a shortest path gives pieces of the second kind at no increase in cost. Put $q=\lceil\log k\rceil, h=\lceil\log_{q}k\rceil$. Then $h\le H\le2h$ since $\log k\le q\le(\log k)^{2}$. Apply Theorem~\ttn{45} in the augmented graph with empty catalogue, $D=2\lceil a\rceil h$ and $b=2^{D}$. Delete the private sinks on projection.\done

\statement{48}{Corollary 48.} For $k\ge4$ and fixed $a>0$, the same ratio and time hold if either some optimum arborescence has at most $2^{aH}$ nonleaves whose indegree in the input is at least two, or after adding private sinks some optimum arborescence has at most $2^{aH}$ vertices with at least two children.

\pf In the first case call an input vertex of indegree at least two a merge. For each start build the tree of simple path prefixes stopping at the first merge after the start. The start and last arc determine any nonempty prefix by following unique entering arcs backwards from the tail of the last arc. Thus the total order is polynomial in $n$. Cut the optimum at each nonroot merge with children, retaining the merge in both pieces. Every piece occurs in the prefix tree of its top and each arc is paid for once.

In the second case each nonleaf of the compressed tree contributes one star. Counting the root separately gives at most $1+2^{aH}$ stars, each of height one with distance costs. In both cases use $D=1, q=\lceil\sqrt{\lceil\log k\rceil}\rceil, h=\lceil\log_{q}k\rceil$ and $b=1+2^{\lceil a\rceil h}$. For $k\ge4$ we have $q\le\log k$, so $h\ge H$ and $\ell_{b},h,q=O_{a}(H)$. Theorem~\ttn{45} applies.\done

The two kinds of pieces can occur together. Take $k$ a power of two and $k$ directed diamonds in series followed by a perfect binary out-tree with $k$ terminal leaves, all arcs of unit cost. Every solution uses all $k$ merges as nonleaves and branches at the $k-1$ internal vertices of the binary tree. There are $k2^{k}$ root-to-terminal paths and $n=\Theta(k)$. One shortest path to the last merge and one catalogue piece from there attain the optimum.

\sub{E.6}{Cost shared by many terminal paths}

Let $T$ range over compressed trees of feasible out-trees. Write $c_{e}$ for the cost of $e, m_{e}$ for the number of private sinks below it, and $c(T)=\sum_{e}c_{e}$. The edges with $m_{e}>t$ together with the root form the core. It may consist of the root alone. For $P\subseteq E(T)$ put
\[F_T(t,P)=\sum_{\substack{e\notin P\\m_e>t}}c_e,\qquad S_T(P)=\sum_{e\notin P} m_e c_e.\]

Thus $S_{T}(P)$ sums root-to-sink costs with $P$ free. We will pay for each edge in $P$ at most once.

\statement{49}{Theorem 49.} Let $2\le k\le n, 1\le t\le k, 2\le q\le k$ and $D\ge0$ be integers. Put $h=\lceil\log_{q}k\rceil$ and $d=h+D+\lceil\log(2t)\rceil$. In time $n^{O(d)}$ a deterministic algorithm finds a DST of cost at most
\[O(d\log k)\min_{T,P}\left\{c(T)+\sum_{\substack{e\notin P\\m_e>t}}\min\{2qh,2m_e/t\}c_e\right\},\]
where $P$ has at most $D$ edges on each root-to-leaf path of $T$.

The sum is at most both $((2q+1)h-1)F_{T}(t,P)$ and $2S_{T}(P)/t$.

\pf Call the core edges in $P$ exceptional. Remove them from the core. In each component mark the tail of every edge leaving it in $T$, giving that mark the weight $m_{e}$ of its edge. Keep multiple marks at a vertex separate. The marks partition the sinks below the top of the component. Each mark of weight greater than $t$ leads across an exceptional edge to a component of that total weight. Each lighter mark, including equality, leads to a hanging branch outside the core.

\textbf{Grouping marks.} In a rooted tree and for a threshold $B$, put each mark heavier than $B/2$ alone at its vertex. Process other marks bottom up. At a vertex accumulate individual marks and the nonempty remainders of children, including their entering edges, until the weight exceeds $B/2$. Close this group and start again. Pass up the last nonempty remainder or close it at the root. Each item weighs at most $B/2$. The groups span edge-disjoint rooted subtrees since only one remainder goes up each edge. Every group weighs at most $B$ except singletons heavier than $B$. All groups weigh more than $B/2$ except possibly one rooted at the top.

\lead{A comparison tree.}Start at the root with $i=h$. A task at level $i$ consists of a rooted subtree of a component and marks of total weight at most $tq^i$. When $i>0$, group the marks at $B=tq^{i-1}$ and connect the task root to each group root by its downward path, possibly empty. There are at most $2q+1$ groups.
\begin{itemize}
\item If the group weighs at most $B$, continue in its subtree at level $i-1$.
\item Otherwise the group is a single mark. Follow its exceptional edge and continue in the new component at level $i$. Its total weight is the weight of the mark, at most $tq^i$.
\end{itemize}
\noindent An exceptional mark of weight $w$ can become a singleton while $w\le B$. In this case keep it at its tail and continue reducing the level. Since $w>t$, the threshold eventually falls below $w$ and the second rule crosses the edge exactly once. Only marks for hanging branches can reach level zero. Attach those branches and finish with the resulting tree of at most $t$ sinks.

Each root path uses at most $h$ level decreases and at most $D$ exceptional edges, since successive exceptional edges on that path are nested in $T$. Repeated calls at a fixed level always move into a different component.

\textbf{Counting paths through one edge.} A connecting path using an ordinary core edge $e$ serves more than $B/2\ge t/2$ sinks below $e$. The possible small group needs no path. These sets of sinks are disjoint even across levels. Indeed, the comparison routes to a given sink concatenate to its downward path in $T$, which uses $e$ at most once. Thus at most $2m_{e}/t$ such paths use $e$.

Also, $e$ belongs to a single component and at most one task there per level by edge disjointness. Each task has weight at most $qB$, so fewer than $2q$ paths per level use $e$. This gives the second bound $2qh$. Local finishes use $e$ at most once more. Exceptional edges and hanging branches are used at most once.

\textbf{Enumeration.} Provide $h+2D$ steps from $s$. At each vertex either finish locally or use one step for a joint of up to $2q+1$ independent slots. Each slot chooses a reachable endpoint, pays the distance and continues there, with a zero charge for staying put. An exceptional edge is represented by a further single-slot step. The number of slots and the independent endpoint choices cost a factor $n^{O(1)}$ per step. For a local finish suppress unary nonroots and use the construction after Theorem~\ttn{45} on at most $2t$ distance edges in the augmented graph. This takes size $n^{O(\log(2t))}$ and joint depth $O(\log(2t))$ without knowing the assigned sinks. The whole tree of choices has size $n^{O(d)}$ and joint depth $O(d)$. The comparison gives a completion of the cost in braces, for every $T,P$. Solve one LP and apply Lemma~\ttn{43}. Expand the selected distance paths, delete the private sinks and pay once per input arc in the union. Each reported terminal is reached.\done

\statement{50}{Corollary 50.} For $k\ge4$ and fixed $a>0$, DST has a deterministic $O_{a}(H\log k)$-approximation in time $n^{O_{a}(H)}$ whenever some compressed optimum $T$ has a set $P$ meeting each root-to-leaf path in at most $aH$ edges and satisfying $S_{T}(P)\le2^{aH}\mathrm{OPT}$. This includes unit-cost layered digraphs of height at most $2^{aH}$.

\pf In Theorem~\ttn{49} take $q=k, D=2\lceil a\rceil\lceil\log_{\lceil\log k\rceil}k\rceil$ and $t=\min\{k,2^{D}\}$. Thus $h=1, aH\le D=O_{a}(H)$ and $d=O_{a}(H)$. If $t=k$ the sum is empty. Otherwise it is at most $2S_{T}(P)/t\le2\mathrm{OPT}$. For unit costs each nonroot terminal requires a distinct entering arc and each root path costs at most the height. Hence $P=\varnothing$ suffices.\done

\lead{Branch distances and shared costs.}Recall $\rho_{\rm br}=kR_{\rm br}/\OPT$ from \prop{32}. For any fixed $A>0$, the condition
\[
                    \rho_{\rm br}\le(\log\log k)^{AH}
\]
also suffices for ratio $O_A(H\log k)$ in time $n^{O_A(H)}$. Indeed for large $k$ take $j=\lceil AH\rceil$ in \prop{32}. Then $j^2\rho_{\rm br}^{1/j}=O_A(H^2\log\log k)=O_A(H\log k)$. If $\rho_{\rm br}\le 2^{O(H)}$, taking $j=H$ gives $O(H^2)$. A private tail may cost the entire optimum without increasing $R_{\rm br}$. For instance, on a star with a single positive arc we have $R_{\rm br}=0$.

The two sufficient conditions are incomparable, even with a unique optimum. A unit arc from $s$ to a vertex with $k$ free terminal children gives $\rho_{\rm br}=k$. Exempting this one arc gives $S_T(P)=0$ in \co{50}.

Conversely, take a directed unit path $s,v_1,\ldots,v_k$ with all $v_i$ terminals. Add an arc of cost two from $s$ to each $v_i$ for $i\ge2$. The path is the unique optimum since each terminal requires an entrance of cost at least one. Thus $\rho_{\rm br}\le2$, and even $j=1$ gives a constant ratio. In the compressed tree every $v_i$ with $i<k$ remains a branch. The $k$ successive path edges have multiplicities $k,k-1,\ldots,1$, with the last edge extended to the last sink. For any fixed $a>0$, at most $aH$ of these edges can be exempted. Hence
\[
 S_T(P)\ \ge\ \sum_{i=1}^{k-\lfloor aH\rfloor}i=\Omega(k^2)
       \quad\text{whereas}\quad 2^{aH}\OPT=k^{1+o(1)} .
\]
The shortcuts bound the branch distances even though none belongs to the optimum.

\sub{E.7}{Two catalogues can lose a logarithmic factor}
The unit-cost conclusion of \co{50} can hold even when the two specific catalogues in \co{48} admit no near-optimal assembly with $2^{O(H)}$ pieces. We compare the catalogue of prefixes stopped at the first subsequent merge and the catalogue of distance stars, with one arm to each other reachable vertex. Each piece is a connected subtree rooted at its top. As in \ssx{E.3}, a name is available only at a piece vertex. Internal vertices of paths realizing star arms do not count. We charge each arm its full distance, with multiplicity even when the paths overlap.

Let $k=2^\ell$ for $\ell\ge2$. In a perfect binary out-tree with $k$ leaves replace each internal position by $k$ copies. Leave each terminal at its own leaf. For each parent and child include all arcs between their copies in the downward direction. Add a root $s$ with arcs to all copies of the top position and give all arcs unit cost. There are $k^2+1$ vertices and $k^{\ell+1}$ root-to-terminal paths. Every solution must enter all $2k-1$ positions, and one copy per position suffices. The height is $\ell+1$.

For $1\le b\le k$ the least assembly cost with at most $b$ pieces from these two catalogues alone is
\[
                       \Theta\big(k(1+\log(k/b))\big).
\]
Order pieces so that the top of each piece is already reached, starting at $s$. Assign each terminal to the first piece containing it. Thus no terminal is assigned to a piece at its top. A star assigned $u>0$ terminals pays at least $u\log u$, since these terminals are at a common distance $a$ and there are at most $2^a$ of them. A prefix piece from $s$ stops at the second internal layer, and from an internal copy it stops at the next layer. It is assigned at most two terminals and pays at least $u\ge u\log u$ for $u=1,2$. Pad the counts with zeros. Convexity gives $\sum u\log u\ge k\log(k/b)$, and every assembly costs at least $\OPT=2k-1$.

For $b=1$ use one star at $s$. Otherwise take $q=2^{\lfloor\log b\rfloor-1}$ and one copy of each position down to depth $\log q$, the top being at depth zero. Use a star at $s$ to reach the chosen top copy. From each chosen copy above depth $\log q$ buy arms to its two chosen children, and at depth $\log q$ buy arms to all descendant terminals. This uses $2q\le b$ pieces at cost $2q-1+k\log(k/q)$, and $q>b/4$. Thus $b=2^{O(H)}$ gives loss $\Theta(\log k)$ for these two catalogues. This does not restrict the other pieces of \thm{45}.

\sect{F}{The size of explicit tree expansions for DST}

Hajiaghayi and Yun~[\ct{30}, Sections $12.4$ and $22$] ask how much one can shorten descriptions in their rounding framework. We study trees with separate occurrences of each task, arbitrary arities and fractional distance charges. Our bounds depend on the depth, the allowed loss and the number of bits used to select a tree after the costs are known.

\sub{F.1}{The model and the bounds}

Fix a feasible digraph with root $s, n$ vertices and $k$ distinct terminals other than $s$. Add a private sink $t^{\prime}$ and a free arc $tt^{\prime}$ for each terminal, outside the count $n$. An expansion is a finite tree of choices and joints with the activation LP of Lemma~\ttn{43}. A completion selects one child of each visited choice and all children of each visited joint. A leaf is empty or specifies an abstract edge to a distinct reachable vertex. Its cost is the directed distance, evaluated after costs are given. It may be realized by any path between its endpoints. It can report $t$ only if its head is $t^{\prime}$. An empty leaf costs zero and reports nothing. Reachability in the following rules uses abstract endpoints only.
\begin{enumerate}
\item In the local model each node has a start. The root starts at $s$, a choice passes its start to each child, and an edge leaf starts at its tail. Every completion at a joint must reach all child starts from its start.
\item In the global model every root completion must reach the tail of every edge it uses from $s$. Internal nodes need no starts.
\end{enumerate}
The local rule implies the global rule by induction and includes the split expansions of~[\ct{30}, Section $12.4$]. Choices among edge leaves are allowed. The size counts all nodes. The joint depth is the largest number of joints on a root-to-leaf path. A description records only the lists on a root-to-joint path, including its last joint. It omits edge heads and requests. Locally list the child starts in a fixed order. In the global model list, in vertex order, each $v\ne s$ for which some child has a completion using an edge leaving $v$ and no edge ending at $v$. This list is defined for general inputs. Lemma~\ttn{53} establishes its properties on acyclic inputs. Thus the number of distinct descriptions is at most the number of joints.

Write $u_{A}$ for activation at $A$ and $p_{A}(t)\le u_{A}$ for label mass below $A$. Sampling as in Lemma~\ttn{43} gives second moment at most $J+1$ for each label estimator at joint depth $J$ and visits $A$ with probability $u_{A}$. With fixed shortest paths the expected trial cost equals the LP value. At joint depth $J$, Lemma~\ttn{43} gives deterministic rounding with loss $O((J+1)\log(2k))$ in polynomial time for rational solutions. The union of the paths connects all reports.

An expansion fixed before seeing costs serves an assignment at factor $C$ if the LP value is at most $C\mathrm{OPT}$. Routing active edges with a congestion bound and charging every traversal can only increase this value, by flow decomposition. For each input without costs minimize the size, or the number of descriptions, subject to serving all nonnegative rational costs. Take the maximum of these minima over inputs with the given $n,k$. For $k\ge2, C\ge1$ and $J$ a positive integer or $\infty$ put
\[L(k,J,C)=\min_{1\le j\le J,\ j\text{ integral}} j\left\lceil\frac{k^{1/j}}{1+C/j}\right\rceil.\tag{\hypertarget{dst.equation.14}{14}}\]

\statement{51}{Theorem 51.} For $k\ge4, n\ge k^{2}+1, 1\le C<k$ and joint depth at most $J$, the worst-case minimum size and minimum number of descriptions are both $n^{\Theta(L(k,J,C))}$ in either model. The lower bounds hold for fractional solutions on layered graphs. The upper bounds use integral solutions in the local model.

\statement{52}{Theorem 52.} For $k\ge4, n\ge k^{2}+1, C\ge1$ and integral $B\ge0$, allow at most $2^{B}$ expansions of unrestricted joint depth, one to be selected after seeing the costs. Charge the largest size in the family. Its worst-case minimum $S$ in either model satisfies
\[1+\log_{n}S=\Theta(L(m,\infty,C)), m=\max\{2,\lceil k/(1+B/\log n)\rceil\}.\]

The same estimate holds for the number of descriptions.

The selection may use unlimited computation as in~[\ct{30}, Section $19$]. Both theorems concern explicit occurrences. Sharing subproblems remains open.

In Theorem~\ttn{51} with fixed $C$ the exponent has order $dk^{1/d}, d=\min\{J,\lfloor\log k\rfloor\}$. At $J=\Theta(H)$ it has order $Jk^{1/J}$ even for $C=O(J)$. At unrestricted depth,
\[L(k,\infty,C)=\Theta\left(1+\frac{\log k}{\log(2+C/\log k)}\right).\tag{\hypertarget{dst.equation.15}{15}}\]

Thus even $C=O(\log k)$ requires size $n^{\Omega(\log k)}$. Size $n^{O(H)}$ requires $C\ge(\log k)^{1+\delta}$ for some fixed $\delta>0$ and all large $k$. At $C=k$ one joint with a separate edge to each sink suffices. These comparisons apply before rounding.

\sub{F.2}{What a joint must reveal}

For the lower bounds the input, including the reporting arcs, is acyclic.

\statement{53}{Lemma 53.} Globally a subtree needs $v\ne s$ if some completion uses an edge leaving $v$ and none ending there. At a joint list all vertices needed by at least one child in a fixed vertex order. With these or the local lists,

\noindent (a) every edge tail is $s$ or listed by a strict ancestor, and (b) if a joint $A$ first lists $v\ne s$ on its path, every completion there contains an abstract path to $v$ from $s$ or from a vertex listed by a strict ancestor.

\pf In the local model follow starts upwards through choices and use reachability at joints. Globally a need passes through choices, is listed at the first parent joint and is impossible at the root. This proves (a). For (b), $A$ cannot need $v$. Fix a child completion witnessing its need for $v$. Every tuple at the other children must supply an entrance, or $A$ would need $v$. Those same children still supply it when the first child changes its completion. Trace entrances backwards. Acyclicity ends the trace at $s$ or a vertex needed by $A$ and thus listed earlier.\done

\stat{54}{Lemma 54}{Fix paths realizing the abstract edges and a feasible fractional solution. For any $B_t$ containing $t,t'$ but not $s$, one can redistribute one unit of label $t$ among leaves entering $B_t$ from outside. New masses $q_A(t)$ add over children and satisfy $q_A(t)\le u_A$. Rational activations allow rational masses.}
\pf Give a leaf capacity $u_A$ for an entrance and zero otherwise. At each internal node sum child capacities and cap at $u_A$. If every completion enters, capacity equals activation by induction. At a choice every child forces entry. At a joint some child does, since otherwise we could combine avoiding completions.

If reporting $t$ implies entry at $A$, capacity is at least $p_A(t)$. This holds at leaves and by summation if the implication holds at every child. Otherwise a child can report without entry. Then $A$ is a joint and some other child forces entry. Apply the implication at the root by global reachability. Pass one unit down respecting capacities, filling successive children until the amount is exhausted.\done

\sub{F.3}{Counting descriptions on a path}

\statement{55}{Lemma 55.} Let $k,b\ge2, C\ge1,W\ge16Ck$ integral. A layered graph on $1+bk+k$ vertices admits $b^{k}$ assignments in $\{1,W\}$ such that an expansion with $S$ descriptions and joint depth at most $J$ serves at most a fraction $Sb^{-R_{0}}$ at factor $C$, where
\[R_0=\max\left\{0,\frac{L(k,J,C)}{65}-1,J\left(\frac{k^{1/J}}{32(1+C/J)}-1\right)\right\}.\]

Omit the last term for $J=\infty$. The same bound holds on $1+bk+k(k+1)/2$ vertices with all terminals in the last layer, for costs in $\{1,k,W\}$ when $W\ge16Ck^{2}$.

\pf Use $b$ copies at each position $1,\ldots,k$ of a spine. Put $s$ at layer zero and position $i$ at layer $i$. Join $s$ to the first copies and join consecutive positions by all forward arcs. All copies at $i$ can exit to terminal $z_{i}$ at layer $i+1$. In the last-layer version this exit enters a common private path with $k-i$ more arcs to $z_{i}$. Call the exit head, its continuation and the reporting sink $B_{i}$. For counting only, give all of $B_{i}$ layer $i+1$.

A map $f$ selects one copy per position. Charge $a$ for the selected spine arcs and exits, one for the private continuations and $W$ for all other input arcs. Here $a=1$ in the first version and $a=k$ in the second. The optimum is $2k$ in the first version since reaching $z_{k}$ requires all spine positions, and at most $5k^{2}/2$ in the second. Thus in a serving solution with fixed shortest paths the expected number of arc traversals advancing a layer is at most $5Ck/2$, since each costs at least $a$.

Use Lemma~\ttn{54} with $B_{i}$. A leaf carries mass for at most one label since $B_{i}$ cannot be left. The path of a leaf carrying label $i$ crosses its target layer $j=i+1$, meaning that it starts before $j$ and ends at or beyond $j$. Discard this mass if a joint on its path lists a wrong copy. The first such joints form an antichain and each visit forces cost at least $W$ below the joint by Lemma~\ttn{53}(b). At each such joint $A$ at most $ku_{A}$ mass can be lost. The retained mass is $\alpha k$ with $\alpha\ge1-5Cka/(2W)\ge27/32$.

\textbf{Intervals and capacities.} Start at the root with the interval $[2,k+1]$ of targets. A joint $A$ splits each current interval $I$ after every distinct listed spine position in $I$ below $\max I$. Pass the resulting partition to all children. Choices leave it unchanged. No strict ancestor lists a spine position in $I\setminus\{\max I\}$. Write $r_{A}$ for the number of cuts in the interval under consideration. Call $A$ capped on $I$ if it is a first joint on its path or makes a cut in $I$.

At a leaf $F$ put $x_{F}(j)=u_{F}$ when its path crosses layer $j$, and zero otherwise. At other nodes put
\[z_A(j)=\sum_{D\text{ child of } A}x_D(j),\quad x_A(j)=\begin{cases}\min\{u_A,z_A(j)\}&\text{if capped on the interval of }j,\\z_A(j)&\text{otherwise}.\end{cases}\]

No upper bound by $u_{A}$ is needed at an uncapped joint. The excesses $e_{A}(j)=z_{A}(j)-x_{A}(j)$ telescope to
\[\sum_{A,j}e_{A}(j)\le\sum_{F,j}x_{F}(j)\le5Ck/2.\]

Root capacity is at most one, since activations add through initial choices and every first joint is capped.

Each $x_{A}$ is nonincreasing on each incoming interval $I$. At a leaf the tail is outside $I\setminus\{\max I\}$ if on the spine, by Lemma~\ttn{53}(a). An exit head or later vertex cannot start a crossing. At internal nodes summation and capping suffice on each part. To compare across parts, $x_{A}(j)$ dominates the probability of some visited edge below $A$ crossing $j$, by the union bound and visit probability $u_{A}$. If the last cut in $I$ is at $w$, its copy is listed for the first time. Each visit forces a path from before $\min I$ to $w$ by Lemma~\ttn{53}(b). Hence $x_{A}(j)=u_{A}$ throughout $I$ up to $w$, proving monotonicity.

\textbf{A suffix estimate.} On each retained leaf path count cuts only in the intervals of its target. Let $R$ be the largest count on a path carrying positive retained mass. Such a path has at most $\min\{J,1+R\}$ capped joints. Take any finite positive integer $D$ bounding this number and put $\sigma=1+C/D$.

Pass the retained masses upwards by summation. At capped nodes only, multiply the incoming mass at target $j$ by
\[\frac{\exp(-z_A(j)/(\sigma u_A))}{\sigma(1+r_A)}.\]

Ignore zero activations. On every incoming interval $I$ the resulting mass on $[\ell,\max I]$ is at most $x_{A}(\ell)$ for each $\ell\in I$. At leaves this follows by monotonicity and $q_{F}(i)\le u_{F}$. At uncapped nodes the partition stays unchanged, so add the bounds.

On one part $P$ at a capped node let $y_{j}$ be incoming mass and $Y_{j}=\sum_{i\in P,i\ge j}y_{i}$. By induction $Y_{j}\le z_{A}(j)$. Before dividing by $1+r_{A}$, the discounted suffix is at most $z_{A}(j)$ and also at most $u_{A}$, by telescoping
\[\frac{y_j}{\sigma}e^{-z_A(j)/(\sigma u_A)}\le u_A\big(e^{-Y_{j+1}/(\sigma u_A)}-e^{-Y_j/(\sigma u_A)}\big),\qquad Y_{\max P+1}=0.\]

This uses $e^{x}\ge1+x$. Thus each part suffix starting at $j\ge\ell$ contributes at most $x_{A}(j)\le x_{A}(\ell)$. There are at most $1+r_{A}$ such suffixes, as required.

\textbf{Counting.} Sample a leaf proportionally to retained mass. Over its capped joints,
\[\mathbb E\sum_A\frac{z_A(j)}{u_A}\le D+\frac{5C}{2\alpha},\qquad\prod_A(1+r_A)\le(1+R/D)^D.\]

\noindent Indeed $x_A(j)\le u_A$ at a cap. Sampling uses the \emph{undiscounted} retained mass. Thus the probability of visiting $A$ with target $j$ is at most $q_A(j-1)/(\alpha k)\le u_A/(\alpha k)$. Sum the excesses for the expectation and use AM--GM with zero padding for the product. At most one unit arrives at the root by the suffix bound. Jensen's inequality gives
\[1\ge\frac{\alpha k\exp(-(D+5C/(2\alpha))/\sigma)}{[\sigma(1+R/D)]^D},\qquad k^{1/D}\le32(1+C/D)(1+R/D)\]
since $(32/27)e^{80/27}<32$. For finite $J$ use $D=J$. Taking $D=\min\{J,1+R\}$ also gives $L(k,J,C)\le 33D+32R\le65(1+R)$. Thus $R\ge R_{0}$.

For $R>0$, the description through the last joint on a path attaining $R$ fixes at least $R$ distinct correct positions. Cuts never repeat on that path. Any fixed description therefore accounts for at most $b^{k-R_{0}}$ maps if used as this witness. For $R_{0}=0$ it suffices that some joint exists, since choices alone give total leaf activation one. Summing proves the claim.\done

\textbf{When the exponent is small.} Use $n-k-1$ centers with arcs from $s$ and free arcs from each center to all terminals. A chosen center costs one to enter and all others cost $k$, so $\mathrm{OPT}=1$. Serving at factor $C<k$ requires a description listing the chosen center and no other center. Indeed, redistribute masses to terminal entrances by Lemma~\ttn{54}. Each first joint listing another center forces cost at least $ku_{A}$, paying for all mass below it. Without the desired description every remaining positive-mass leaf must start at $s$ by Lemma~\ttn{53}(a) and pays at least its mass. These disjoint charges total at least $k$. Thus $n-k-1$ descriptions are needed.

\sub{F.4}{Exact cost with only two prices}

\statement{56}{Theorem 56.} For $k\ge2, n\ge k^{2}+1$ and integral $J\ge1$, define $P(k,J)$ using nonnegative integers $r_{i}$. Put
\[b=\left\lfloor\frac{n-2}{k-1}-\frac k2\right\rfloor,\quad P(k,J)=\min\left\{\sum_{i=1}^J r_i:\prod_{i=1}^J(1+r_i)\ge k\right\}.\]

On some layered graph with all terminals in the last layer, serving every assignment in $\{1,2\}$ at factor one and joint depth at most $J$ requires at least
\[b^{P(k,J)}\ge b^{\lceil J(k^{1/J}-1)\rceil}\]
descriptions in either model.

\pf Use $b$ copies at each spine position $1,\ldots,k-1$ and a single terminal $t_{k}$ at position $k$. Keep all arcs between consecutive positions, with $s$ at zero. All copies at $1\le i<k$ can enter a common private branch of $k-i$ arcs ending at $t_{i}$. This takes $2+(k-1)b+k(k-1)/2$ vertices before isolated padding. Select one copy per position. Charge one for selected spine arcs, exits from selected copies and private continuations, two for all other input arcs. Thus $\mathrm{OPT}=m=k+k(k-1)/2$.

\begin{figure}[htbp]
\centering
\begin{tikzpicture}[x=1.98cm,y=.55cm,>=stealth,
 v/.style={circle,fill=navy,inner sep=1.65pt},every node/.style={font=\small},
 light/.style={->,thin,navy!38},paid/.style={->,thick,teal}]
\node[v,label=left:$s$] (s) at (0,0) {};
\foreach \i in {1,2,3}{
 \node at (\i,1.9) {position \i};
 \foreach \j in {1,2,3}{\node[v] (p\i\j) at (\i,2-\j) {};}
}
\foreach \i/\y in {1/-5,2/-3.6,3/-2.2,4/0}{\node[v,label=right:$t_\i$] (t\i) at (4,\y) {};}
\node[v] (u) at (2,-5) {};\node[v] (v) at (3,-5) {};\node[v] (w) at (3,-3.6) {};
\foreach \i in {1,2,3}{
 \draw[light] (s)--(p1\i);
 \foreach \j in {1,2,3}{\draw[light] (p1\i)--(p2\j);\draw[light] (p2\i)--(p3\j);}
 \draw[light] (p1\i)--(u);\draw[light] (p2\i)--(w);
 \draw[light] (p3\i)--(t3);\draw[light] (p3\i)--(t4);
}
\foreach \a/\b in {s/p13,p13/p22,p22/p31,p31/t4,p31/t3,p13/u,u/v,v/t1,p22/w,w/t2}{\draw[paid] (\a)--(\b);}
\end{tikzpicture}
\caption{The exact-cost instance for $k=4$, $b=3$. The ten dark arcs have cost one. Each light arc has cost two. The two exits at an unlisted position must still be supplied together.}
\end{figure}
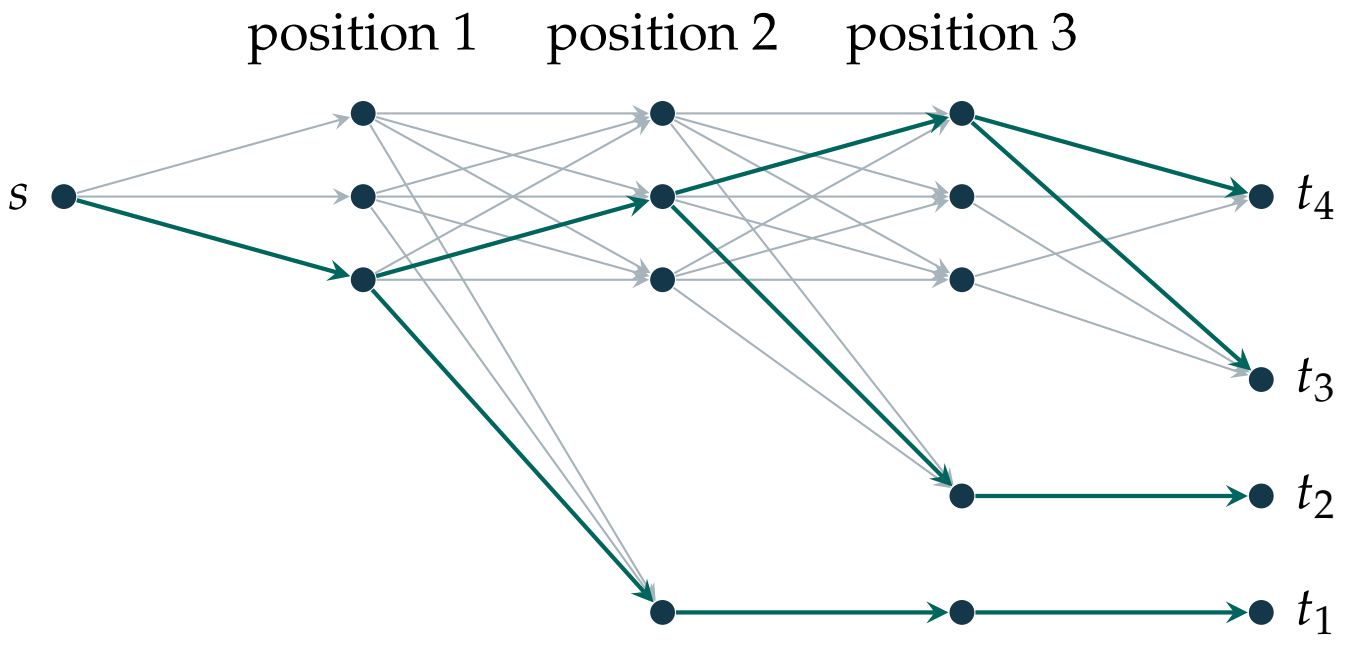

\textbf{Every entrance is tight.} Let $X_{A}(i)$ count expected traversals entering spine position $i$ below $A$, zero if missed. Count entries to each private vertex likewise, writing $Y_{A}(i)$ for entries to the first private vertex at $i$. Sample a serving solution with fixed shortest paths. For each spine position apply Lemma~\ttn{54} to label $k$ with the suffix of spine positions starting there and the sink $t^{\prime}_{k}$. For a private vertex use its branch suffix and reporting sink. In every case the set can be entered only by the counted arcs.

Each of the $m$ root counts is at least one. At cost at most $m$ all are one and no cost-two arc is traversed with positive probability. By Lemma~\ttn{53}(b) the first listing of a wrong copy would force a cost-two arc. Hence every spine copy listed at a joint of positive activation is the selected copy of its position. For each count the redistributed masses at leaves are bounded by the corresponding expected counts and sum to the same value. Equality holds at all leaves and hence all nodes. In particular every count below $A$ is at most $u_{A}$.

\textbf{An unlisted position keeps both exits together.} If no strict ancestor lists position $i<k$, then
\[X_{A}(i)\ge X_{A}(i+1), X_{A}(i)\ge Y_{A}(i).\]

A joint first listing $i$ forces entry by Lemma~\ttn{53}(b). At a leaf either exit requires entering $i$ first, since a tail at $i$ would require an earlier listing by Lemma~\ttn{53}(a). In all other cases sum over children. Both inequalities are equalities at the root by tightness of every entrance. Since the counts add over children, equality propagates to all children as long as their parent has left $i$ unlisted.

All counts equal the activation along initial choices and at the first joint, since the counts are bounded by activation and both add through choices. No such positive branch can end at a leaf, which cannot take both exits of position one. Take a first joint of positive activation. Start with interval $[1,k-1]$. Maintain an interval of unlisted positions with positive entry counts. At the current joint remove its $r$ distinct listings there and retain a longest gap. If this gap $[a,c]$ is nonempty, each child satisfies
\[X(a)=\cdots=X(c+1)=Y(a)=\cdots=Y(c).\]

Some child has this common value positive. Follow positive entries through choices. A leaf cannot take both exits of $a$, so another joint is reached. This preserves the invariant.

From length $m_{0}$ the gap has length $m^{\prime}$ with $m^{\prime}+1\ge(m_{0}+1)/(1+r)$. Finiteness forces an empty gap, giving $\prod(1+r)\ge k$. Pad to $J$ by zeros. All counted positions are distinct and correct, so this description fixes at least $P(k,J)$ positions. A description fixing $p$ positions accounts for at most fraction $b^{-p}$ of the maps. Counting and AM--GM finish the proof.\done

\noindent To read off the exponent, $n\ge k^2+1$ gives $b=\Omega(n/k)=\Omega(\sqrt n)$. For $J\le\log k$ we have $k^{1/J}\ge2$, hence $P(k,J)\ge Jk^{1/J}/2$. For larger $J$ use $J(k^{1/J}-1)\ge\ln k$. Thus the exponent in base $n$ is at least $\Omega(dk^{1/d})$ with $d=\min\{J,\lfloor\log k\rfloor\}$. For unrestricted depth take the actual finite depth of the expansion.

In particular, at $J=2H$ the exponent is $\Omega(H\sqrt{\log k})$. For every $J=O(H)$ it is $\omega(H)$. These conclusions concern fractional solutions even with all terminals last. The two-price construction uses tightness of each entrance, whereas \lem{55} allows loss by discounting mass at selected joints.

\statement{57}{Corollary 57.} For fixed $C\ge1, n\ge k^{2}+1$ and all sufficiently large $k$, the global worst-case minimum size at joint depth at most $J$ is $n^{\Theta_{C}(dk^{1/d})}$ where $d=\min\{J,\lfloor\log k\rfloor\}$. The lower bound holds with all terminals in the last layer and costs in $\{1,\ldots,\lceil16Ck^{2}\rceil\}$. Even at unrestricted depth these restrictions give size $n^{\Omega(\log k/\log(2+C/\log k))}$ uniformly for $1\le C\le k^{1/10}$.

\pf Use the last-layer case of Lemma~\ttn{55} with $b=\lfloor n/(4k)\rfloor=\Omega(\sqrt n)$ and $W=\lceil16Ck^{2}\rceil$, padding by isolated vertices. For $L\ge130$ this gives $n^{\Omega(L)}$. For smaller $L$ use the center instance with exits of cost one, the chosen entrance of cost $k$ and other entrances of cost $W$. Now $\mathrm{OPT}=2k$. Without the desired description the disjoint charges give at least $k$ per unit of mass and hence $k^{2}>2Ck$ for the stated range and large $k$. The upper bound and evaluation of $L$ follow below.\done

\sub{F.5}{Upper bounds and the optimal depth}

For the exact expansion we group the binary splits of~[\ct{30}, Section $12.4$] by the number of resulting pieces. A task $(v,Y)$ starts at $v$ and must reach all names in $Y$ in every completion. It can finish with an edge $(v,w)$ if $Y\subseteq\{v,w\}$, reporting $t$ for $w=t^{\prime}$, or finish empty for $Y\subseteq\{v\}$. A split guesses $z$ and a partition $Y=Y_{1}\mathbin{\dot\cup} Y_{2}$, allowing empty parts, and requires
\[(v,Y_{1}\cup\{z\}), (z,Y_{2}).\]

Putting all tasks produced by several splits at one joint preserves local reachability, since the upper task of every split reaches its attachment.

\statement{58}{Lemma 58.} Let $1\le m\le2k, 1\le j\le\lceil\log(2k)\rceil$ be integers. For a task with $O(\log(2k))$ requests admitting an out-tree of at most $m$ abstract edges, there is a local expansion of joint depth at most $j$, size and construction time $n^{O(jm^{1/j})}$. Each such comparison tree has a completion representing its edges once and reporting its private sink heads. With no requests for $1\le t\le k$ one can represent paths to any subset of at most $t$ private sinks at no extra cost, in size $n^{O(\log(2t))}$ and joint depth $O(\log(2t))$, without knowing this subset.

\pf In the balancing argument of Theorem~\ttn{45} color every edge red. A piece of $a\ge2$ edges then splits at a vertex into two connected pieces of between $a/3$ and $2a/3$ edges. Pass each request to a piece containing it and add the attachment to the upper requests. This takes at most $\lceil\log_{3/2}(2k)\rceil$ splits along a path.

Put $p=\lceil m^{1/j}\rceil$. Enumerate ordered binary split trees with at most $3p$ leaves per block, requiring all resulting tasks at one joint. Each task finishes or passes to the next block, possibly unchanged, and all finish in the last block. Truncate paths at the indicated split bound and prune infeasible alternatives bottom up. Each split adds at most one request along a path, so has $n^{O(1)}$ options. The $2^{O(p)}$ shapes and $n^{O(p)}$ alternatives per block give the size and time bounds even with separate occurrences.

With $i$ blocks left a comparison piece has at most $p^{i}$ edges. Split while a piece exceeds $p^{i-1}$. If a split occurs each final piece has more than $p^{i-1}/3$ edges, giving fewer than $3p$ pieces. Single edges and points can finish immediately. For nonempty comparisons one may also require every block to split or finish, omitting empty finishes. This yields the exact construction in the split model with only nonempty edge finishes. Split once if a piece has two to $p^{i-1}$ edges. The same bounds hold. Finally, prune to the designated sinks and suppress unary nonroots. At most $2t$ edges remain, realized by arc-disjoint paths. Take $m=2t$ and $j=\lceil\log(2t)\rceil$.\done

\statement{59}{Lemma 59.} For $m\ge1$ designated private sinks in an out-tree and integral $b\ge1$, partition the sinks among at most $2m/b+1$ edge-disjoint subtrees rooted at original vertices with one to $b$ assigned sinks each. Edges may be unused.

\pf Put a unit mark at the tail of each designated sink edge. Group the marks at threshold $b$ as in Theorem~\ttn{49}, then attach the designated edges. Every group has at most $b$ sinks and all but possibly the last have more than $b/2$.\done

\statement{60}{Theorem 60.} For $2\le k\le n$, integral $1\le J\le\log k$ and $1\le C\le k$, a local expansion of joint depth at most $J$ can be built before seeing costs in time and size
\[n^{O(J\lceil k^{1/J}/(1+C/J)\rceil)}.\]

For every assignment an integral solution costs at most $C\mathrm{OPT}$ in distances and can be routed at congestion at most $C$ and cost at most $C\mathrm{OPT}$.

\pf For $C<4J$ apply Lemma~\ttn{58} with $m=2k, j=J$ to the compressed optimum. Its paths are arc-disjoint and $1+C/J<5$. Otherwise put
\[p=\lceil k^{1/J}\rceil, t=\min\{p,\lfloor C/(4J)\rfloor\}, r=\lceil p/t\rceil.\]

Size $n^{O(Jr)}$ suffices since $p\le2k^{1/J}$ and $\lfloor C/(4J)\rfloor\ge C/(8J)$.

Start at task $(s,J)$. A task $(v,0)$ chooses an edge to any reachable private sink and reports it. At $(v,i)$ with $i>0$ choose a reachable original vertex $x$, possibly $v$, a list of one to $2r+1$ original vertices $y$ allowing repetitions, and an abstract out-tree on at most $4r+4$ original vertices from $x$ reaching all listed vertices. All abstract edges require reachable endpoints. A joint takes $(v,x)$ if nonempty and all tree edges. For each listed $y$ add one to $2t+1$ separate child tasks $(y,i-1)$, guessing the multiplicity. Prune infeasible alternatives. There are $n^{O(r)}$ alternatives, using names, parent indices and multiplicities, and $O(rt)=O(p)$ children per joint. Level zero has at most $k$ alternatives.

At level $i$ compare with a tree rooted at $x$ with at most $p^{i}$ assigned sinks, initially $x=s$. Charge the path from $v$ to $x$ to the parent level. Apply Lemma~\ttn{59} at $tB, B=p^{i-1}$. List the at most $2r+1$ subtree roots. Connect them from $x$ within the tree and suppress unlisted unary nonroots. The result has at most $4r+4$ vertices and its edges use disjoint paths. Inside each listed subtree apply the lemma again at $B$. Request a child task for each of the at most $2t+1$ smaller trees. This task connects to the smaller tree root or, for $i=1$, directly to its only sink.

Per level the connecting trees use each arc at most once and the paths charged by child tasks at most $2t+1$ times, by edge disjointness at both partitions. Every optimum arc therefore occurs at most $J(2t+2)\le4Jt\le C$ times, proving both guarantees.\done

\textbf{Exact cost and unit congestion.} For $C=1$ and any integer $J\ge1$ let $d=\min\{J,\lfloor\log k\rfloor\}$. Use Lemma~\ttn{58} with $m=2k, j=d$, requiring each block to split or finish and using only nonempty edge finishes. Set activations to the indicators of the resulting completion and give each label's unit mass to its unique reporting edge. Route the compressed edges along the original arc-disjoint paths. This has congestion one and costs $\mathrm{OPT}$, while the shortest-distance charges total at most $\mathrm{OPT}$. Lemma~\ttn{43} bounds the second moment by $d+1$ and yields a deterministic $O(d\log(2k))$-approximation in $n^{O(dk^{1/d})}$ time.

\textit{Proof of Theorem~\ttn{51}.} Minimize Theorem~\ttn{60} over $j\le J$. Restricting to $j\le\lfloor\log k\rfloor$ costs at most a constant since at that depth the objective is at most $4\lfloor\log k\rfloor$ and each larger depth costs at least $\lfloor\log k\rfloor$. Use Lemma~\ttn{55} with $W=16k^{2}$ and $b=\lfloor(n-k-1)/k\rfloor=\lceil n/k\rceil-2\ge\sqrt n/2$, padding by isolated vertices. This yields $n^{\Omega(L)}$ for $L\ge130$. For smaller $L$ use the center example.

For fixed $C$ minimize $jk^{1/j}$ up to constants. Its minimum over positive reals is at $\ln k$, giving the stated order $dk^{1/d}$. At $J=\Theta(H)$ and $C=O(J)$ the final term of Lemma~\ttn{55} gives $\Omega(Jk^{1/J})$ since $k^{1/J}$ tends to infinity. Take $j=J$ for the upper bound.

For \eqn{15} put $x=\log k, y=\log(2+C/x)$. At $j=\lceil x/y\rceil\le2x$, we have $k^{1/j}\le2+C/x\le 2(1+C/j)$. Conversely let $j$ attain $L=L(k,\infty,C)$. Then $j\le L$ and
\[x\le j\log(L/j)+j\log(1+C/j)\le L+L\log(1+C/L)\]
since $z\log(1+C/z)$ increases and $z\log(1/z)\le1$ on $(0,1]$. For $L<x$ this gives $w=x/L\le 1+y+\log w$, hence $w=O(y)$. Use also $L\ge1$.\done

\sub{F.6}{Selection after seeing costs}

\textit{Proof of Theorem~\ttn{52}.} For $C\ge k$ one fixed star suffices and $L(m,\infty,C)=1$. Every feasible expansion needs a joint. Assume $C<k$.

\textbf{Independent copies.} For $2\le a\le k$ take $g=\lfloor k/a\rfloor$ copies of the short graph of Lemma~\ttn{55} with $a$ terminals each, sharing only $s$. Use $b=\lfloor(n-k-1)/k\rfloor, W=64k^{2}$, the remaining $k-ga$ terminals on direct unit arcs from $s$, and isolated padding. The order before padding is $1+bga+k\le n$. Draw the maps independently and uniformly. Then $\mathrm{OPT}\le2k$.

Restrict an expansion with at most $S$ descriptions to one copy by mapping external vertices to $s$, erasing external reports and replacing external edge leaves by empty leaves at $s$. No path from a nonroot vertex of a copy can leave it. Thus abstract reachability survives, local lists map coordinatewise and global needs at retained nonroot vertices are unchanged in every subtree. Use the induced vertex order. The number of descriptions cannot increase.

Keep the activations and masses for retained labels. These restrictions are feasible and their costs sum to at most the full cost. If the full assignment is served, at least $g/2$ restricted LPs have optimum at most $8Ca$, since fewer than $k/(4a)<(g+1)/4$ can exceed this. For a fixed expansion these events are independent. Each restricted optimum depends only on its copy's map, even though the full solution may depend on all maps. With $L_{a}=L(a,\infty,4C)$, Lemma~\ttn{55} applies as $W\ge16(4C)a$. A union bound over subsets of copies and then over expansions yields
\[1\le2^{B+g}(Sb^{1-L_{a}/65})^{g/2}\]
if every assignment is served. The bound is automatic when the parenthesis exceeds one. Since $b=n^{\Omega(1)}, g\ge k/(2a)$ and $L_{a}\ge L(a,\infty,C)/4$ by \eqn{14},
\[ L(a,\infty,C)=O\left(1+\log_n S+\frac{aB}{k\log n}\right).\]

Take $a=m$ when $m>2$, giving $aB/(k\log n)\le2$. For $m=2$ use $L(2,\infty,C)\le2$.

\textbf{One request per piece.} For $2\le a\le k$ split a compressed optimum as in Theorem~\ttn{45}, using only the balancing step with all edges counted as red. Start with no request. Split only pieces with more than $a$ edges and omit empty parts. Thus no edge is deleted, and all attachments and lowest common ancestors are original vertices. Each task has at most one request. There are $O(k/a)$ final tasks. Indeed the pieces split with sizes in $((3/2)^{i}a,(3/2)^{i+1}a]$ are edge-disjoint since every child has at most two thirds of its parent's edges. Sum $2k/((3/2)^{i}a)$ over $i\ge0$ and use the constant arity.

Record just the start and any required endpoint of each task, in $O((k/a)\log n)$ bits. Enumerate such records before seeing costs. Check that the directed pairs from starts to required endpoints together reach all starts from $s$, as holds for the comparison by \eqn{13}. Require all tasks at one joint. A request at the start is already satisfied. For any other request at $z$ temporarily attach a free private sink there. Use Theorem~\ttn{60} with bound $a+1$ on the number of sink heads, optimizing depth as above. Distinct sinks may have the same parent. Its construction works for any nonempty subset up to this bound by using actual subtree counts. Allow all reachable sink names at finishes. For $C\ge a+1$ use $a+1$ independent optional sink edges. Tasks without requests may finish empty.

To force a temporary report take a choice over leaves making it and fix the choices on the path to that leaf. This preserves every completion making the report and at most squares the size. Forbid the temporary sink as a task start since no split needs a leaf as its attachment. Replace edges to this sink by edges ending at $z$, empty if already there, dropping the temporary report. Distances and child starts are preserved. Drop infeasible records. Every completion now connects the starts. The comparison pays at most $C$ times the cost of the disjoint original paths in its pieces. The size is $n^{O(L(a,\infty,C))}$, since $a+1\le2a$.

Fix a constant $K_{0}\ge1$ bounding the fixed-length record by $K_{0}(k/a)\log n$ bits. For $B<2K_{0}\log n$ use one expansion from Theorem~\ttn{51}, since $k=O(m)$. Otherwise choose
\[a=\max\{2,\lceil K_{0}k\log n/B\rceil\}.\]

Then $a\le k$, the record fits and $a=O(m)$. Multiplying the first argument in \eqn{14} by a fixed constant increases the minimum by at most a constant factor.\done

For fixed $\varepsilon>0$, even $k^{1-\varepsilon}\log n$ bits leave exponent $\Theta(\log k)$ for $C=O(\log k)$. At $C=1$ and size $n^{O(H)}$, Theorem~\ttn{52} requires at least $k2^{-O(H)}\log n$ bits, and $O(k2^{-H}\log n)$ suffice.

\sect{G}{Diameter thresholds and hierarchy gaps}

Let $D$ and $r_{s}$ be the diameter and root eccentricity of the input graph, in edges. All $K\ge1$ groups are disjoint. Restrict to the component of $s$ and reject empty groups. Write $\mathcal{H}_{j}=\sum^{j}_{i=1}1/i$ and let $\gamma_{j}$ be the worst integrality gap of the ordinary weighted Set Cover LP on at most $j$ elements.

\textbf{Two relaxations.} Minimize $\sum_{v}c_{v}x_{v}$ with $0\le x_{v}\le1$ and $x_{s}=1$. The separator LP requires $x(S)\ge1$ whenever $S$ meets every path from $s$ to some group, allowing endpoints. For the flow LP split each vertex into an entrance and an exit joined by an arc of capacity $x_{v}$. Replace each edge by two links from exits to entrances. Send one unit per group from the entrance of $s$ to a group sink with links from the exits of its members. All links have capacity one and capacities apply separately to each commodity. The projections onto $x$ coincide by $\max$-flow $\min$-cut. Indeed, a cut of capacity less than one crosses only split arcs in the forward direction, and these give a separator. Conversely deleting the split arcs of a separator disconnects the sink. For the hierarchies use Boolean purchase and flow variables. Simple paths suffice for integral solutions.

\sub{G.1}{An exact reduction to Set Cover}

\statement{61}{Theorem 61.} For groups of leaves, the worst gap of either LP is $\gamma_{K+1}$ under $D\le3$, and $\gamma_{K}$ under $r_{s}\le2$. A deterministic polynomial-time algorithm achieves ratio $\mathcal{H}_{K}$ against either LP in the first case and $\mathcal{H}_{\max\{1,K-1\}}$ in the second. For arbitrary groups and $r_{s}\le1$ the problem is solvable exactly in polynomial time.

\pf Buy $s$ and discard its group if any. With $r_{s}\le1$ take a cheapest member of each remaining group. Each group is itself a separator, so this is optimal even against the LP. This also handles graphs of order at most two. Suppose some groups remain and their members are leaves. Let $P$ be their parents. If $r_{s}\le2$, all parents are $s$ or adjacent to $s$. Otherwise $D\le3$ and $P$ is a clique, since paths between leaves with different parents spend one edge at each end.

\textbf{Stars.} Use one element per remaining group. Unless all parents are $s$ or adjacent to $s$, add one element $\ast$ for connecting to the clique. In this case $s\notin P$. A star at $p\in P$ offers any subset of the groups represented at $p$. Pay for $p$ unless it is $s$, and for a cheapest incident leaf in each chosen group. Even with no groups chosen, a star may include $\ast$ by paying also for the interior of a cheapest $s$--$p$ path avoiding $P$ internally, if one exists.

With $c_{s}$ subtracted, the integral and fractional optima equal those of this Set Cover instance. Indeed, a cover connects all chosen parents to $s$. Conversely, in a connected solution assign one chosen leaf per group to its parent. If needed follow a path from $s$ up to its first parent in $P$, and give $\ast$ to the star there. Its interior uses no parent or leaf.

Given a fractional cover, set $x_{v}$ for $v\ne s$ to the total weight of stars using $v$, capped at one. A separator avoiding $s$ for group $i$ must meet all stars serving $i$ or, when $\ast$ is present, all stars serving $\ast$. Otherwise the surviving stars give a path, using the parent clique if necessary. Thus the separator has mass at least one.

Conversely decompose each unit flow into simple paths, discarding cycles. Let $a_{pi}\le x_{p}$ be the mass ending in group $i$ at leaves of $p$. For $\ast$ use the flow of one remaining group and let $a_{p\ast}\le x_{p}$ be its mass first entering $P$ at $p$. Each column sums to one. At $p$, for $0<z\le x_{p}$, give weight $dz$ to the star serving all elements $i$ with $a_{pi}\ge z$, ignoring empty sets. Parent $p\ne s$ costs at most $c_{p}x_{p}$, and leaf costs are bounded by the LP charges on disjoint sets of leaves. The extra path interiors cost at most their average charge in the one flow used for $\ast$. They avoid $s$, parents and leaves, so all costs fit in $\sum_{v\ne s}c_{v}x_{v}$.

\textbf{Tightness of the reduction.} For the reverse gap inequality, take a weighted Set Cover instance on $K+1$ elements, designating one element $\ast$. Duplicate an element to pad if needed. Make a clique of set vertices with their given prices. Join a free root exactly to the sets containing $\ast$. For every other incidence attach a free leaf to its set and group leaves by element. Here $D\le3$. The sets containing any one element separate the root from the corresponding group, or from every group for $\ast$. Conversely a fractional cover on the set vertices, with free vertices bought fully, satisfies every separator. Indeed a surviving set for each of $\ast$ and $i$ gives a path to group $i$. The same argument works integrally. For the $K$-element version omit $\ast$ and join $s$ to all set vertices. Then $r_{s}\le2$ as well. The extra element can matter. With $K=2$ take all three pairs on $\{\ast,1,2\}$ at unit price. The fractional value is $3/2$, by assigning half to each pair and summing the three constraints. The integral value is two. The two-element cover LP itself is integral, as is also clear from the rounding below.

\lead{Rounding.}On $m$ elements take the cheaper of greedy and a cheapest full set if one exists. Return a free full cover immediately. Charge each newly covered element its greedy cost per new element, scaling down proportionally if the full set wins. A proper nonempty set $S$ receives total charge at most $\mathcal H_{|S|}c(S)$ since with $j$ of its elements left the price is at most $c(S)/j$. Every full set receives at most its cost. Weight by a fractional cover and sum to get factor $\mathcal H_{\max\{1,m-1\}}$. Adding $c_s$ preserves it. At each parent sort cheapest leaf prices for uncovered groups and try prefixes with and without $*$, also testing a full set. This takes polynomial time.

\lead{Approximation and formulation lower bounds.}In the $K$-element construction give every set cost $K$ and all other vertices cost one. If $a$ is the minimum cover size, the optimum is $Ka+K+1$. For fixed $0<\epsilon<1$, a polynomial-time $(1-\epsilon)\ln K$ approximation gives a cover of size at most $(1-\epsilon)(1+2/a)\,a\ln K$. For $a\ge4/\epsilon$ the ratio is at most $(1-\epsilon/2)\ln K$, and smaller covers can be found by enumeration. This contradicts~[\ct{21}, Corollary~1.5] unless $\mathrm P=\mathrm{NP}$.

The same split graph transfers lower bounds based on Set Cover slack matrices, including for prices in $\{0,1,\Gamma\}$. Give only the set vertices their respective costs. For any cover, take the root and all chosen set vertices. Attach one leaf per element at a chosen set containing it, breaking ties independently of prices. The resulting solution is connected and has the same cost. For an inclusion-minimal cover, each chosen set has a private element, so its solution is inclusion-minimal as well. Conversely projection preserves the optimum. Thus the matrix of solution costs minus optimum costs for Set Cover is a submatrix of the corresponding matrix for the split graph. Any protocol for this latter matrix restricts to the former with unchanged resource bounds. For related formulations see~\ci{5}.

The matching changes in computational hardness at diameter four for leaf groups and diameter two for arbitrary groups follow from \sx{6}, including budgeted and unrooted coverage.

\sub{G.2}{Rounding the flow hierarchy at selected layers}
For a layered digraph rooted at $s$ in layer zero write $D_h$ for the number of transitions. Use Boolean purchases $X_e$ and Boolean flows $Y_e^t$ of one unit from $s$ to each terminal $t$, with $0\le Y_e^t\le X_e\le1$ and $X(\delta^-(v))\le1$. The cut system keeps the purchases and bounds and requires $X(\delta^+(S))\ge1$ when $s\in S$ and some terminal lies outside. We specify when it includes the indegree bounds. Both integral optima equal the minimum out-tree cost. We consider gaps on feasible inputs.

We count $r$ rounds using moments through degree $2d$, $d=r+1$, for Lasserre. Impose $\mathcal E[1]=1$, the Boolean identities, the equalities times monomials within the degree bound, $\mathcal E Q^2\ge0$ for $\deg Q\le d$, and $\mathcal E[uQ^2]\ge0$ for each inequality slack $u$ and $\deg Q\le d-1$. Sherali--Adams uses the original constraints multiplied by products of up to $r$ literals, with Boolean reduction. All bounds tolerate an additive constant in the indexing.

For arbitrary costs the path-tree rounding of Rothvo{\ss}~\ci{47} uses $O(D_h)$ rounds. Hajiaghayi and Yun~[\ct{30}, Corollary 18.3] give matching round bounds for the flow system, allowing zero costs. At unit costs we can skip layers and pay for shortest paths between the layers we keep. The issue is how to charge many different histories ending at the same arc.

\stat{62}{Theorem 62}{On unit-cost layered digraphs, for any positive integers $j,b$ with $b\ge2$ and $b^j\ge D_h$, the flow Lasserre gap after $j+5$ rounds is $O(bj^2\log(2k))$. Terminals need not lie in the last layer. The same bound holds after $D_h+O(1)$ rounds of Sherali--Adams for the cut system with indegree bounds and hence also for flow.}

\pf Write $\mathcal E$ for the Lasserre functional and $F=\sum_e\mathcal E X_e$. On any set of at most $d$ variables it induces an ordinary distribution, since an assignment indicator equals its square modulo Boolean identities. Its masses are nonnegative and consistent under restriction. Zero events persist in all such extensions. Flows have total one at each layer up to their terminal and zero beyond, by summing balances. We identify a layer with the arcs entering it. In any marginal on two selected layers of one commodity, positive mass requires a path between the specified arcs. Indeed, after conditioning on the two flows the first moments still form a unit flow, using both arcs with certainty.

\lead{Agreement before meeting.}Condition on two commodities using the same arc $e$. They agree on their arc at every preceding layer with probability one, in the corresponding pair marginals. To see this, record their two arcs at consecutive layers. The four-index entries are nonnegative. Summing over the two arcs at either layer gives the marginal at the other layer by two applications of the layer equations. For each commodity successive arcs join by conservation. If the later arcs coincide, the earlier arcs enter the same vertex and must coincide by the purchase indegree bound. Induction backwards proves the claim. This uses only the two conditioning variables and four flow entries at a time. In detail, nonincident pairs have zero mass by conditioning on one arc and using the flow balances. Distinct arcs entering one vertex have zero joint use by conditioning on both and applying capacity and indegree. Both zeros extend to the four-index table.

\lead{A sparse history.}Fix at most $j$ strictly increasing positive layers ending at the layer of $e$. A \textbf{history} $P$ lists one arc per selected layer and ends at $e$. Put $M_{P,t}=\prod_{f\in P}Y_f^t$ for any terminal in that layer or later. With empty maximum zero,
\[
                      \sum_{P:\,P\text{ ends at }e}\max_t\mathcal E M_{P,t}
                         \le\mathcal E X_e .                                      \tag{\hypertarget{dst.equation.16}{16}}
\]

If there is no eligible terminal the claim is immediate. Otherwise choose a maximizing commodity for each $P$ and write $M_P$ for its monomial. If $P\ne P'$ then $\mathcal E[M_PM_{P'}]=0$. Indeed their product contains a factor of degree at most four specifying a meeting at $e$ and a disagreement earlier. For a single commodity use uniqueness at a layer. This factor has zero expectation by the preceding argument.

Here the product may use more variables than a local distribution. A Boolean monomial of degree at most $d$ with zero expectation has zero norm, so its moment against any monomial of degree at most $d$ vanishes by Cauchy--Schwarz. Enlarge the zero factor within the product to degree $\min\{d,\deg(M_PM_{P'})\}$ first, then pair it with the remaining factor of degree at most $d$. Also $\mathcal E[X_e M_P]=\mathcal E M_P$ by capacity in the marginal containing the history and $X_e$. Thus
\[
          0\le\mathcal E\Big(X_e-\sum_P M_P\Big)^2
             =\mathcal E X_e-\sum_P\mathcal E M_P.
\]
This proves \eqn{16} without any charge for the layers skipped.

\lead{Choosing the layers.}Choose a uniform offset $U$ modulo $b^j$. For a terminal at layer $a$ and $i=j-1,j-2,\ldots,0$ take
\[
            a_i=\max\big(\{0\}\cup\{l:1\le l\le a,\ l\equiv U\bmod b^i\}\big).
\]
Start at $a_j=0$. The layers are nondecreasing and $a_0=a$. By nesting we can replace $a$ by $a_i$ to compute all coarser values. Keep repeated layers as zero-length steps, ignoring duplicates and layer zero in products. Each jump has length at most $b^{i+1}$, including the first.

Form a tree of these arc histories, identifying equal prefixes at the same scale. At zero use $s$. For each terminal the masses $\mathcal E M_{P,t}$ sum to one at every scale and give the preceding masses on truncation, by the layer equations. A terminal gives zero mass to histories with a different layer schedule. Set each node's activation to its maximum mass over terminals. The root has activation one and activations do not increase down paths. Keep only positive nodes. Connect successive heads by paths of the prescribed lengths, using the two-layer observation or reachability from $s$. The last head is the terminal by flow balance.

For fixed $i$ and a positive layer $l$ on its grid, \eqn{16} bounds total activation ending there by the fractional purchase cost of that layer. Indeed the layer determines the earlier schedule. The probability of being on the grid is $b^{-i}$. Hence the expected sum of jump lengths times activations is at most
\[
                        \sum_{i=0}^{j-1} b^{i+1}b^{-i}F=jbF .
\]
Fix an offset attaining this bound. Apply the rounding of \lem{43} to the tree. Make each node a joint. For each child insert a choice between taking it with probability the activation ratio and skipping it for free. Charge each jump at a cost leaf of the chosen child and report terminals at the bottom. This has joint depth at most $j+1$ and the indicated masses are feasible. Projection and pruning prove the bound. For real moments one may use just the expectation proof of \lem{43}.

\lead{Cut system with indegree bounds.}With $D_h+2$ Sherali--Adams rounds grow a path backwards from each terminal, assigning each suffix the moment of its purchase product. Given a positive suffix, the cut entering its vertices forces total conditional purchase at least one at its first vertex, since all other vertices already have their unique entrances. Thus extending backwards conserves mass until reaching $s$. For a fixed prefix $P$, condition on its purchases and sum the remaining suffix products backwards from $t$. At each step indegree bounds the sum over one-arc extensions by the current product moment. Thus all completions together have mass at most the purchase moment of $P$. The sum of prefix moments ending at $e$ is at most $\mathcal E X_e$ by the same backward summation. All products use at most $D_h$ arcs. Group full prefixes by their selected arcs. Each group has one common bound for all terminals, proving \eqn{16}. Flow implies the lifted cuts by summing balances. The same rounding applies.\done

\lead{The round threshold.}Put $x=\log k$ and $D_h\le2^{x^\theta}$ for fixed $0<\theta<1$. Taking $j=\lceil x^\theta/\log x\rceil$ and $b=\lceil 2^{x^\theta/j}\rceil\le x+1$ gives a polylogarithmic gap in $O(x^\theta/\log x)$ flow Lasserre rounds. Theorem~\ttn{64} proves necessity up to constants. For $r=\lfloor x^\beta\rfloor$, $0<\beta<\theta$, take $j=r-5$ and the same rule for $b$. The log gap is at most $(1+o(1))x^{\theta-\beta}$, matching the power in \thm{66}. The square used for \eqn{16} has no analogue giving the same bound at comparable depth in Sherali--Adams, by \thm{67}.

\sub{G.3}{A common construction for the lower bounds}
The constructions below prescribe a sum of $h$ vectors that the allowed vectors cannot realize. We can put the violation at any one stage. To check a constraint we place it at a stage that is only partially read. We isolate this argument so that changing the tests will require only a count of linear forms and an integral bound.

Fix $r\ge1$, $d=r+1$ and $h=3d+1$. At each stage list all vectors in a subspace $U\subset V$ over $\F_2$. Fix $v_*\notin U$. Use $M$ tests and $t\ge2$ seeds. Each vector in $V$ has one record per seed, including the seed. A prefix is a sequence of records realizable by listed vectors. For each test there are $t$ labels per stage. A proposed answer maps records to labels by a public rule. We require the following.
\begin{enumerate}
\item For every $v\in V$ the true answer gives a bijection from seeds to labels. Whenever $\sum_i v_i=v_*$ the true answers give a legal reply. Legality depends only on the test and the answers.
\item A \textbf{packet} is a fixed list of linear forms on $V$. One packet determines the record at any specified seed. One packet also determines the inverse record for a specified test and label under the true answer. In either case the list may depend on the request but is fixed before reading any values.
\item For any collection of at most $4h$ packets some $\Delta\in v_*+U$ annihilates all their forms.
\end{enumerate}
Put $k_0=Mt^h$ and $\ell_i=k_0/t^{i-1}$. Use \sx{4} with a single arc of price $\ell_i$ from a prefix to each choice at stage $i$, followed by unit exits appending its records. A terminal specifies a test and $h$ labels. From each full prefix give it one unit arc if some legal reply produces those labels. Assume that choices of total price $P_0$ with free exits serve at most $\lambda P_0$ terminals, $\lambda\ge 1/(2k_0)$.

\stat{63}{Lemma 63}{After $r$ rounds of both hierarchies the directed flow and cut gaps are at least $1/((2h+1)\lambda)$. The graph has $2h+1$ transitions, and for records of at most $S$ bits its order $n_w$ satisfies $\log n_w=O(\log|U|+hS+\log k_0)$. At unit costs and maximum total degree three the gap loses at most a constant factor, the order is polynomial in $n_w$ and the height is $O(k_0^2\log(2n_w))$. The root is first and all terminals are last. On chordal graphs the same order of gap holds for flow and separator systems with $K=4k_0^2$ disjoint groups, at most $h+2$ integer prices in $[1,K]$, and the two diameter and eccentricity pairs of \lem{12}.}

\pf A \textbf{view} reads fewer than $h$ stages completely and at most $2h$ packets at each other stage. Choose one partially read stage as the \textbf{exception}. Draw the other vectors independently and uniformly from $U$, filling the exception by $\sum_i v_i=v_*$. The readings are uniform on an affine space. To move the exception, apply condition 3 to the at most $4h$ packets at the two partial stages together and add the resulting $\Delta$ at both. This bijection preserves all readings. Restrictions agree by using an exception valid for the larger view.

For any particular record at the exception, adding a suitable $\Delta$ at that stage alone realizes the record by a listed vector. We need this separately for each record. Its realizing vector need not give the answer used to witness a final arc.

\lead{Purchases and flows.}Activate a prefix if its records agree with the sampled vectors at their seeds. At each active prefix buy the sampled choice and all its exits if the choice is listed. For each terminal invert its labels. The resulting records exist, and the sum makes the true reply legal. Buy the final arc from this prefix. Route the commodity along this sequence, omitting just the choice and exit at the exception. Although the path is broken there, any one balance or capacity constraint will read the stages it needs in full, forcing the exception elsewhere.

A purchase at a choice or exit tests its parent prefix and the current vector. A final purchase uses one inverse per stage. A flow uses the route and at most one full stage. For an indegree test at a prefix only its parent records and preceding choice are needed. At most one entering exit is bought, since its seed is part of the record. A terminal has just one selected entrance. Balance at a prefix uses a single route and both adjacent choices. At a choice it uses only that stage in full. A capacity constraint may also test a fixed prefix. Thus each variable needs at most one full stage and two packets per other stage. A whole elementary constraint needs at most two full stages and four packets per other stage, and holds pointwise with Boolean inequality slack.

\lead{Positivity.}Evaluate a monomial through degree $2d$ in the union of its variable views. Three monomials of degree at most $d$ use at most $3d<h$ full stages and $6d<2h$ packets at each other stage. Two such monomials and an elementary constraint fit the same bounds since $2d+2\le3d$. Expand each degree-at-most-$d$ monomial in binary Fourier characters of its readings, extending arbitrarily off their support. A character is a sign $(-1)^f$ of a linear form. Retain its view. For two characters the expected product in their common view is $0$ or $\pm1$ by affine uniformity. In a triple, two nonzero pair entries force the third to be their product, since both products are constant there. The character matrix is therefore a direct sum of signed rank-one blocks. Taking the indicated linear combinations proves moment positivity.

Each equality multiplied by a monomial of degree at most $2d-1$ fits too, since $2d+1<h$. It holds pointwise there. For each elementary slack $u$ and $\deg Q\le d-1$, Booleanity gives $\mathcal E[uQ^2]=\mathcal E[(uQ)^2]\ge0$. For a cut, sum balances for one outside terminal over the source side. Modulo equalities the cut slack is a sum of outgoing capacity slacks and incoming flows. This gives all required inequalities, including those for literal products by squaring. For each seed sequence through stage $i-1$, exactly one prefix matches in a view also reading stage $i$ in full. Thus the cost is at most $\sum_i(t^{i-1}\ell_i+t^i)+k_0\le(2h+1)k_0$. First moments imply reachability. The integral lower bound is $k_0/\lambda$ by hypothesis. Counting prefixes, choices and terminals gives the order bound.

\lead{Chordal graphs.}Use \ssx{6.1} with a deterministic unit choice after each vector stage representing the resulting prefix. It has one exit leaving that prefix unchanged. Buy the root, the active prefixes, the selected choices and one group leaf per inverse route. Route split flows forward on these paths, omitting the missing choice and incident links. Links use only one full stage since deterministic vertices separate choices. Clique links within levels have zero flow. The same view counts hold, including at group sinks since one inverse identifies the leaf. For a separator delete its split arcs and sum balances on the reachable side. Its slack is a sum of crossing capacity slacks, reverse flows and purchases on unused separator arcs. The expected prefix cost is $\sum_i t^i\le hk_0$. Forward paths charge only vector choices for the integral bound. Apply \lem{12} with shared readings in all copies and zero new purchases and flows. The moment cost is at most $1+(2h+1)K$, against integral cost at least $K/\lambda$.

\lead{Unit costs and degree three.}For the directed graph put
\[
               b=\lceil\log n_w\rceil,\qquad P=k_0(b+1).
\]
Use the pruned binary trees of depth $b$ and the connectors of \lem{11}. Between the ports of an arc $e$ of price $c_e$ place a private path of $Pc_e$ unit arcs. Prices agree within each transition, so the graph remains layered. Its order is polynomial in $n_w$, the root has outdegree at most two and total degree is at most three throughout. Since $\sum_i\ell_i\le2k_0$ and $h\le k_0$, the height is $O(Pk_0)$. Projection of complete paths gives integral optimum at least $P\OPT$.

Copy the variables along private paths. On a tree arc use each commodity's total flow through the ports below it, and on a connector use its total inflow at the vertex. Use the following purchases.
\begin{itemize}
\item On inward arcs sum purchases on descendant ports. On a connector take the total entering purchase.
\item At a prefix with another choice, including $s$, use on each outward arc the sum of purchases on its descendant ports. At most one choice is bought.
\item At a choice vertex or a full prefix set every outward arc purchase equal to the total entering purchase. There are at most $k_0$ outward ports at such a vertex.
\end{itemize}
\noindent Inward sums over disjoint port sets respect the indegree bound. Each commodity uses at most one port on each side. In the last case a commodity using an outgoing arc must also enter the vertex, proving capacity. The tree sums give conservation, including at a connector by the old balance.

\noindent Each sum on one side reads at most one full stage. At a prefix the two sides use the preceding and following choices separately. An entering purchase at a terminal uses just that terminal's inverse. At a full prefix the last rule avoids reading the inverses of all incident terminals. Thus each new variable still reads at most one full stage. Each elementary constraint fits in two full stages and four packets per other stage. In such a view with the exception elsewhere the preceding checks hold pointwise. The same moment and cut arguments apply.

Let $F$ be the weighted first-moment cost. Private paths cost $PF$. Inward trees, connectors and outward trees at prefixes with another choice cost at most $(2b+1)F$, by charging paths of length $b$ to their ports. Each remaining outward tree has at most $bk_0$ arcs, charged to the entering purchase. These trees cost at most $bk_0F$ altogether. Thus the cost is $O(PF)$ and the gap loses only a constant factor.\done

\lead{Padding.}Whenever $k_0$ is a power of two, \eqn{11} gives exactly $2^x$ terminals for any integer $x\ge\log k_0$, using $p=x-\log k_0$. Reuse the same moments in each copy. Buy all connecting arcs. Each commodity follows its unique connecting path, then uses the flows in its own copy. All flow constraints reduce to old ones or constants, and cut inequalities follow from flows. The fractional cost grows by at most a factor $3\cdot2^p$ since it was at least one. Thus the gap loses only a constant factor.

\sub{G.4}{Gaps for a growing number of rounds}
Put $\Gamma(y,r)=\max\{y/r^2,\sqrt{\frac{y\log y}{r}}\}$ for $y>1$. The first term gives the order of the log gap for fixed $r$ in the directed case. The second takes over when $r^3>y/\log y$.

\stat{64}{Theorem 64}{Fix $c>0$ and $0<\theta<1$. There are $\gamma,\delta>0$ such that for every sufficiently large integer $x$ and every integer $1\le r\le\gamma x^\theta/\log x$ the following gaps hold after $r$ rounds of both Sherali--Adams and Lasserre. In each case $\log n=\Theta(x)$.}
\begin{enumerate}[label=\textit{(\roman*)}]
\item \textit{The directed flow and cut systems of \ssx{G.2} have gap at least}
\[
                     (\log n)^c\,2^{\delta\Gamma(x^\theta,r)}
\]
\textit{on a unit-cost layered digraph with $k=2^x$ terminals, height at most $2^{x^\theta}$ and maximum total degree three. The root is first and all terminals are last.}
\item \textit{The flow and separator systems of \app{G} have gap at least}
\[
                     (\log n)^c\,2^{\delta\Gamma(y,r)}
\]
\textit{on chordal graphs with $K$ disjoint groups, $y=\log K=\Theta(x^\theta)$ and at most $3r+6$ distinct integer prices in $[1,K]$. For groups of leaves $D=4$ and $r_s=3$. For arbitrary groups $D=r_s=2$.}
\end{enumerate}
\noindent The instances may depend on $r$. In (i) the gap is superpolylogarithmic for $r=o(x^\theta/\log x)$. In (ii) we obtain gaps exceeding $(\log n)^c$ even for $\Omega(\log K/\log\log K)$ rounds. In \ssx{G.5} we strengthen (i) for $r=\lfloor x^\beta\rfloor$ with fixed $0<\beta<\theta$.

\lead{Idea.}Use the short labels of \sx{10} to encode a field answer. To invert a label we will read all its candidate records in advance, one block at a time. Repetitions then amplify the gap while still allowing the correction of \lem{63}.

\pf Put $d=r+1$ and $h=3d+1$. Let $Q=2^L$ and identify $\F_Q$ with $\F_2^L$ in a fixed basis. For $v\in\F_2^m$ the true answer to a test $\xi\in\F_Q$ is
\[
                        P_v(\xi)=\sum_{i=1}^m v_i\xi^i .
\]
The absence of a constant term ensures that for $v\ne0$ every prescribed value has at most $m$ preimages. This also covers nonzero prescribed values. Evaluation is binary-linear in $v$.

\lead{A vector shift.}Fix a small constant $\eta>0$. For a table $f:\F_2^L\to\F_2^a$ use the construction of \eqn{6} with $a$ in place of the output dimension $r$ there. Choose the constant $\sigma$ called $\delta$ in \lem{23} with $H_2(2\sigma)+2\sigma<\eta$ and $\sigma/16<\eta$. Then $a=\lfloor\sigma L/16\rfloor=\Theta_\eta(L)$, $a\le\eta L$ and the seed $Y$ has $q=O_\eta(L)$ bits.

Use coordinate $i$ of \eqn{6} for the scalar table $f_i$, with the same seed and shift for all coordinates. In the stored sums of \sx{10} this replaces multiplication of a coefficient vector by a table bit with coordinatewise multiplication by the table value. The table stored at $Y$ therefore uses at most
\[
 a\sum_{j\le 2\sigma L}\binom Lj2^j
     \le a\,2^{L(H_2(2\sigma)+2\sigma)}\le Q^\eta
\]
bits for large $L$. Each stored entry is already a vector of length $a$. For fixed $Y$ all its bits are linear in $f$. Its answer satisfies
\[
       \Phi_{Y+\Delta_\xi(b)}(\xi)=\Phi_Y(\xi)+f(\xi)\odot b
                  \qquad (b\in\F_2^a),
\]
where $\odot$ denotes coordinatewise multiplication.
\lead{One field answer.}Choose a constant $u=u(\eta)$ such that $ua\ge16L$ for large $L$. There is a binary linear code $C:\F_2^L\to\F_2^{ua}$ of distance at least $3L$. A random matrix fails with probability at most $2^{L-ua(1-H_2(1/4))}<1$. Split the output into $u$ blocks $C_j$ of $a$ bits each. Use the vector shift on $f_j=C_j\circ P_v$. Each stored bit at a fixed seed is linear in $v$.

A record consists of seed pairs $(Y_j,b_j)$ together with the stored tables at $Y_j$ for $1\le j\le u$. There are $t_0=2^{u(q+a)}$ records per vector and as many labels, with $\log t_0=\Theta_\eta(L)$. Given the record, test $\xi$ and proposed answer $z$, output the pairs
\[
 Y'_j=Y_j+\Delta_\xi(b_j),\qquad
 z_j=\Phi^{(j)}_{Y_j}(\xi)+(\mathbf1+C_j(z))\odot b_j .
\]
For fixed $Y'_j$ we have
\[
 z_j=\Phi^{(j)}_{Y'_j}(\xi)
             +\big(\mathbf1+C_j(P_v(\xi))+C_j(z)\big)\odot b_j .
\]
For the true answer all multipliers are one. The output determines each $b_j$ and then each $Y_j$, so the map is a permutation. For any fixed wrong answer, at least $3L$ output bits across the blocks are fixed once the $Y'_j$ are fixed. Its image occupies at most a fraction $Q^{-3}$ of the labels.

\lead{Fixed linear readings.}We use two kinds of lists of linear forms in $v$, called packets. All the forms in a packet are specified before any of their values are known.
\begin{enumerate}
\item For a fixed tuple of seed pairs, read its stored tables. This tests any prescribed record with those seeds.
\item For a fixed test $\xi$ and label $((Y'_j,z_j))_j$, read in each block $j$ the table at every seed $Y'_j+\Delta_\xi(b)$ for $b\in\F_2^a$. This includes $Y'_j$ itself. For the true answer,
\[
                b_j=z_j+\Phi^{(j)}_{Y'_j}(\xi).
\]
The readings already include the table at the recovered $Y_j$. They give the entire inverse record without having to know $P_v(\xi)$.
\end{enumerate}
\noindent The second list takes a union over code blocks, so it reads at most $u2^a$ tables. Each packet has $O_\eta(Q^{2\eta})$ forms. At most $(1+Q)t_0=2^{O_\eta(L)}$ packets are possible.

\lead{Two repetitions.}Let $B\ge1$ be the number of independent test coordinates and put $J=\min\{B,8h\}$. At a stage we will use one vector per coordinate and $J$ independent seed tuples for that vector. To make the parity invisible even with this repetition, assume
\[
                 C_\eta hJ(L+Q^{2\eta})<m,\qquad
                 Q\ge\max\{m^2,8eh\},                              \tag{\hypertarget{dst.equation.17}{17}}
\]
where $C_\eta$ is sufficiently large and $e$ is the base of natural logarithms. We verify these conditions below. The bound on $m$ involves $J$ because we must preserve all the readings of a single vector. Readings of different vectors can be preserved separately.

Take the union of the spans of all collections of at most $4hJ$ packets. There are at most $(1+(1+Q)t_0)^{4hJ}$ such collections and each span has dimension $O_\eta(hJQ^{2\eta})$. By \eqn{17} the union has size less than $2^m$. Choose $w$ outside it, identifying vectors and linear forms by the dot product, and fix $v_*$ with $w^\top v_*=1$. The same packet family is used in every coordinate. Thus a single $w$ works for all $B$ coordinates.

\lead{The graph.}At stage $i\in[h]$ list all tuples $(v_{i,b})_{b\in[B]}$ in $(\ker w^\top)^B$. A test is $\xi\in\F_Q^B$. The true answer in position $(i,b)$ is $P_{v_{i,b}}(\xi_b)$. A reply $(z_{i,b})$ is legal if
\[
                 \sum_{i=1}^h z_{i,b}=P_{v_*}(\xi_b)
                        \qquad (b\in[B]).
\]
In coordinate $b$ concatenate $J$ copies of the label map using independent seeds, the same test coordinate and the same proposed field answer. Group the $BJ$ elementary records into one stage record. In \lem{63} take $V=(\F_2^m)^B$, $U=(\ker w^\top)^B$ and target $(v_*,\ldots,v_*)$. One packet there combines $J$ readings per coordinate. Thus any $4h$ packets permit a correction in each coordinate by the choice of $w$, giving condition 3. Linearity and inversion give the other two conditions. Use the weighted graph of \ssx{G.3} with unit exits and final arcs and
\[
         M=Q^B,\qquad t=t_0^{BJ},\qquad k_0=Mt^h,\qquad
         \ell_i=k_0/t^{i-1}.
\]

\lead{Integral cost.}An error is a nonzero difference $z_{i,b}-P_{v_{i,b}}(\xi_b)$. Flag a row with $s\ge B/(8h)$ errors. Then $Js\ge B$, since $s\ge1$ when $B<8h$. For a fixed choice and test the image fraction of this row is at most $Q^{-3Js}$. Taking the union over at most $Q^B$ row replies gives fraction at most $Q^{-2B}$.

Before the first flag there are fewer than $B/8$ errors in total. Pad the array of differences by zeros. The number of possible arrays is at most
\[
 \mathcal A=\sum_{j\le B/8}\binom{hB}{j}(Q-1)^j
 \le (8hQ)^{B/8}(1+1/(8h))^{hB}
 \le (8ehQ)^{B/8}\le Q^{B/4}.
\]
The first inequality follows by weighting the $j$th term by $(8hQ)^{B/8-j}$. With a fixed history and test, the array determines the labels before the flag.

For a fixed sequence of choices and a fixed array of errors in an entirely unflagged reply, legality prescribes a value of $P_{v_*+\sum_i v_{i,b}}(\xi_b)$ for each $b$. The subscript has parity one, so the polynomial is nonconstant. Each coordinate allows at most $m$ of the $Q$ inputs. The test and the array determine the reply. Hence at most $\mathcal A(m/Q)^B M$ unflagged legal test--reply pairs are possible. We need pairs because two replies to one test can give different earlier labels.

Fix one arrival at each reached nonempty prefix. Apply the variant of \lem{10} with $A=\mathcal A$, $\xi=Q^{-2B}$ and $\eta=\mathcal A(m/Q)^B$. Choices of total price $P_0$ serve at most
\[
   \mathcal A\big(Q^{-2B}+(m/Q)^B\big)P_0 \le (Q^{-7B/4}+Q^{-B/4})P_0\le 2Q^{-B/4}P_0 .
\]

\lead{Cost and size.}Use \lem{63} with $\lambda=2Q^{-B/4}\ge1/(2k_0)$. The gap is $\Omega(Q^{B/4}/h)$. There are $2^{B(m-1)}$ root choices and each record uses $O_\eta(BJ(Q^\eta+L))$ bits. Hence
\[
          B(m-1)\le\log n_w=O_\eta(Bm+hBJ(Q^\eta+L)).
\]

\lead{Parameters.}Choose a constant $A>8(c+2)$ and $\eta>0$ with $2A\eta<1-\theta$. Take $L=\lceil A\log x\rceil$ and $C_1$ such that $\log t_0\le C_1L$. Take a sufficiently small constant $\lambda_0>0$. Since $h=3r+4\le7r$, we can choose $\gamma>0$ small enough that $hL\le\lambda_0 x^\theta$ throughout the range. Set
\[
 \tau=\frac{\lambda_0 x^\theta}{hL}\ge1,\qquad
 B=\left\lfloor\max\{\sqrt{\tau},\tau/h\}\right\rfloor,\qquad
 m=\lfloor x/B\rfloor .
\]
The terminal count allows $hBJL$ of order $x^\theta$, whereas the log gap grows with $BL$. Thus we want $BJ$ of order $\tau$. Since $J=\min\{B,8h\}$, we can afford at least $\lfloor\sqrt\tau\rfloor$ coordinates even when $\tau/h$ is small. More precisely,
\[
 \tau/4\le BJ=\min\{B^2,8hB\}\le 8\tau,\qquad
 BL\ge \tfrac12\max\{\sqrt{\frac{\lambda_0 x^\theta L}{h}},\lambda_0 x^\theta/h^2\}.
\]
For the upper bound use $B^2$ if $\sqrt{\tau}\ge\tau/h$ and $8hB$ otherwise. The lower bounds use $\lfloor u\rfloor\ge u/2$ for $u\ge1$.

Now $Bm=x-O(B)=\Theta(x)$, $Q\ge\max\{m^2,8eh\}$ and
\[
 BhJ(L+Q^{2\eta})=O(x^\theta+x^{\theta+2A\eta}/L)=o(x),
\]
proving \eqn{17}. Thus $\log n_w=\Theta(x)$. Also $\log k_0=BL+hBJ\log t_0=\Theta(x^\theta)$ since $\log t_0=\Theta_\eta(L)$, and $\log k_0\le(1+C_1)hBJL\le x^\theta/4$ for $\lambda_0\le1/(32(1+C_1))$.

\lead{Unit costs.}The ports in \ssx{G.3} give $\log D_0\le2\log k_0+O(\log x)$. Use \eqn{11} with $p=x-\log k_0$, a nonnegative integer since $k_0$ is a power of two. Reuse the moments as in \ssx{G.3}. We get $k=2^x$, $\log n=\Theta(x)$ and
\[
          \log(D_0+p)\le x^\theta/2+O(\log x)\le x^\theta .
\]
Both conversions lose only constant factors. In
\[
          Q^{B/4}/h=(2^{BL/8}/h)\,2^{BL/8}
\]
the first factor is at least $x^{A/8}/h$, absorbing $(\log n)^c$ and all constant losses. The second gives (i) since $BL=\Omega_{\theta,c}(\Gamma(x^\theta,r))$.

\lead{Vertex costs.}Apply the chordal part of \lem{63} before padding. The first clique and the polynomial size bound give $\log n=\Theta(x)$. As $y=\log K=2+2\log k_0=\Theta(x^\theta)$, we have $\Gamma(y,r)=\Theta_{\theta,c}(\Gamma(x^\theta,r))$. Decrease $\delta$ if necessary. At $r=\lfloor\gamma x^\theta/\log x\rfloor$ we have $r=\Theta_{\theta,c}(y/\log y)$.\done

\lead{The endpoint $D_h\le k$.}For $\theta=1$ the flow Lasserre threshold is also $\Theta(x/\log x)$, allowing $\log n=\Theta(x^2)$ in the lower bound. The upper bound in \ssx{G.2} applies unchanged. For the lower bound run the proof of \thm{64}(i) with parameter $x^2$ and exponent $1/2$. Before padding, $\log k_0\le x/4$ and $\log D_0\le x/2+O(\log x)$. Now pad to $2^x$ terminals. The height is at most $2^x$, and the root choices and size bound still give $\log n=\Theta(x^2)$. The round range extends to $\gamma x/(2\log x)$ and the gap estimate uses $\Gamma(x,r)$.\par

\stat{65}{Corollary 65}{For each fixed $r\ge1$ both hierarchies have gaps $n^{\Omega_r(1)}$ for all systems of \lem{63}, including the directed graph with $2h+1$ transitions and prices in $[1,k_0]$, its unit-cost degree-three version and both chordal families. In the directed examples $\log k_0=\Theta_r(\log n)$. At unit costs and height at most $2^{x^\theta}$, $k=2^x$ with integer $x$, the worst fixed-round gap is $2^{\Theta_{r,\theta}(x^\theta)}$ for fixed $0<\theta\le1$.}

\pf One can fix a large field in \eqn{17} and increase $B$. We give an elementary proof instead, so the fixed-round bounds and the separations in Sections~\tagto{subsection.G.6}{G.6} and~\tagto{subsection.G.7}{G.7} can be read without \sx{10}. We use only \lem{10} and the common construction of \ssx{G.3}.

\lead{A binary test.}Fix $h=3(r+1)+1$, $L=64h^2$ and an integer $p>4h(L+1)$. Use $B$ independent coordinates over $\F_2$. The space $V$ is the set of $B$-tuples of $p\times p$ matrices. In $U$ every matrix $F$ has trace zero. Each stage lists $U$. In every coordinate the target is the matrix $T$ with a single one at $(1,1)$. In each coordinate the test is any pair $u,v\in\F_2^p$, including zero vectors. Truth is $u^\top Fv$, and the $h$ proposed bits must sum to $u^\top Tv$ in each coordinate.

At each stage in each coordinate use $L$ separate seeds $(z,\sigma)\in\F_2^p\times\F_2$ for the same matrix and proposed bit $b$. Store $(z,\sigma,Fz)$ and output
\[
        (w,\ell)=(z+\sigma v,\ u^\top Fz+\sigma(1+b)).
\]
For fixed $w$ we have $\ell=u^\top Fw+\sigma(1+b+u^\top Fv)$. Thus truth gives a permutation and error halves the image. To invert truth, read $Fw$ and $Fv$ and recover $\sigma=\ell+u^\top Fw$, $z=w+\sigma v$ and $Fz=Fw+\sigma Fv$.

\lead{The correction.}In each coordinate a packet needs at most $L+1$ fixed images. For a record read $Fz$ at its $L$ seeds. For an inverse read $Fw$ for the $L$ labels and $Fv$ once. All arguments are fixed in advance. For $4h$ packets choose a nonzero $a$ orthogonal to all the arguments and $c$ with $a^\top c=1$. Then $ca^\top$ has trace one and kills all these arguments. Doing this separately in each coordinate gives exactly condition~3 of \lem{63}. Linearity gives the sum rule.

\lead{Counting.}Flag a stage with at least $2B/L$ wrong bits. For a fixed choice and test each wrong bit halves the image in all $L$ copies of its seed space. Hence a fixed flagged answer gives at most a $2^{-2B}$ fraction of the labels. Taking the union over at most $2^B$ answers gives a fraction at most $2^{-B}$. Before the first flag, or in a wholly unflagged reply, there are at most $h(2B/L)=B/(32h)$ errors. Padding the pattern by zeros gives at most
\[
       A=\sum_{j\le B/(32h)}\binom{hB}{j}
        \le (32eh^2)^{B/(32h)}\le 2^{B/8}
\]
patterns. For the first inequality weight a term of index $j$ by $(32h^2)^{B/(32h)-j}\ge1$ and apply the binomial theorem. The second uses $h\ge7$. At a fixed history and test the pattern determines the earlier labels. For a fixed sequence of choices and an unflagged error pattern, legality prescribes $u^\top(T+\sum_i F_i)v$ in each coordinate. This matrix has trace one, hence is nonzero. It sends a uniform $v$ to a nonzero vector with probability at least $1/2$, in which case the bit is fair. Thus either specified value has probability at most $3/4$. By independence the fraction of passing tests is at most $(3/4)^B$. Since the test and pattern fix the reply, there are at most $A(3/4)^BM$ unflagged legal test--reply pairs for this choice sequence. The flagged version of \lem{10} gives $\lambda=A(2^{-B}+(3/4)^B)=2^{-\Omega(B)}$.

Here $M=2^{2pB}$, $t=2^{(p+1)LB}$ and $k_0=Mt^h$. Thus $\lambda\ge1/(2k_0)$ and the record length and $\log|U|$ are $O_r(B)$. Thus $\log n=\Theta_r(B)$ by \lem{63}, since already $\log k_0=\Theta_r(B)$. For the height bound take $B=\lfloor c_0x^\theta\rfloor$ with $c_0>0$ small and pad by \eqn{11}. Before padding even the order at unit costs is at most $2^{x^\theta/2}$ for large $x$. Thus $\log n=\Theta(x)$ and the height is at most $2^{x^\theta/2}+x$. Conversely singleton cuts cost at least $k$ altogether and the union of $k$ paths costs at most $k$ times the height.\done

\sub{G.5}{Hierarchy gaps for fixed powers of the logarithm}
We obtain a log gap close to $x^\theta/r$ by using one polynomial answer per stage as in \app{A}. Every wrong answer fails at many evaluation points, so we can charge the first error by \lem{10} without counting error patterns.

\stat{66}{Theorem 66}{Fix $0<\theta\le1$. For a sufficiently large absolute integer $C$ put $W=2^{C\lceil\log\log x\rceil^2}$. For every sufficiently large integer $x$ and every integer $1\le r\le x^\theta/W^2$, there is a unit-cost layered digraph on which both the flow and cut systems of \ssx{G.2} have gap at least $2^{x^\theta/(4rW)}$ after $r$ rounds of either Sherali--Adams or Lasserre. It has $k=2^x$ terminals, $\log n=\Theta(x)$, height at most $2^{x^\theta}$ and maximum total degree three. The root is first and all terminals are last. In particular for fixed $0\le\beta<\theta$ the gap after $\lfloor x^\beta\rfloor$ rounds can be at least $2^{x^{\theta-\beta-o(1)}}$.}

\gap The gap exceeds $2^{x^\alpha}$ for $\alpha>0$ and $\alpha+\beta<\theta$. When $\theta<1$ this is the range in \thm{6}(ii). In that case \thm{64} covers more rounds and gives a larger bound for fixed $r$.

\pf Put $h=3r+4$, $z=\lceil\log x\rceil$ and $g=\lfloor x^\theta/(rW)\rfloor$. Thus $g\ge W-1$ and $\log x=o(g)$. We use one vector $v\in\F_2^x$ per stage and show that the two evaluations of \app{A} admit the fixed linear readings of \lem{63}.

\lead{First evaluation.}Index the $x$ coordinates by different squarefree monomials in $z$ variables. Let $P_v$ be the polynomial with these coefficients. A test $\xi=(\xi_1,\ldots,\xi_z)$ consists of $z$ binary polynomials in $T$ of degree below $2g$, including zero. There are $M=2^{2gz}$ tests. The answer $y_v=P_v(\xi)$ has degree at most $z(2g-1)$. Allow any binary polynomial of degree below $D=4gz$ as a proposal, where $D$ denotes the reply length here.

At each stage list all vectors in $\ker w^\top$, where $w\ne0$ will be chosen below. For $w^\top v_*=1$ the legality condition on the proposed polynomials $y_1,\ldots,y_h$ is
\[
                          \sum_{i=1}^h y_i=P_{v_*}(\xi).
\]
 For any listed sequence $v_1,\ldots,v_h$, the vector $v_*+\sum_i v_i$ is nonzero. Its polynomial is nonzero, so by the root bound over $\F_2[T]$ in \ssx{A.1} the fraction of tests allowing all true answers is at most $z2^{-2g}\le2^{-g}$.

\lead{Second evaluation.}Use $3D$ distinct points of a field $\mathbb K$ of characteristic two with $3D\le|\mathbb K|<(3D)^2$. Put $\ell=\log|\mathbb K|=O(\log x)$. Form the binary table $T_v$ of $P_v$ on $\mathbb K^z$, with $N_0=\ell|\mathbb K|^z$ bits. Each bit is linear in $v$ over $\F_2$. At a point $a$ request the $\ell$ bits at $(\xi_1(a),\ldots,\xi_z(a))$, which give $y_v(a)$. Compare with the bits of the proposed polynomial at $a$. A wrong polynomial agrees at fewer than $D$ points, so more than $2D$ bit queries disagree. All $3D\ell$ queries use separate records, even at repeated addresses.

\lead{Inverting a label.}Use the binary encoding of Hajiaghayi and Yun~[\ct{30}, Appendix B.2, (32)] as in \ssx{A.5}. We need two properties of its construction. For a fixed seed $Y$ each bit of the stored answer $A_v(Y)$ is a sum of bits of $T_v$ with coefficients depending only on $Y$. Thus these are fixed linear readings of $v$. For address $i$ there is a shift $\Delta_i$ and a bit $f_i(Y)$ read from $A_v(Y)$ such that
\[
      f_i(Y)+f_i(Y+\Delta_i)=T_v(i).
\]
The record stores $Y$, a side bit $\sigma$ and $A_v(Y)$. For proposed bit $b$ the label is
\[
                   (Y+\sigma\Delta_i,\ f_i(Y)+\sigma(1+b)).
\]
Fixing the first output $Y'$ leaves two seeds, $(0,Y')$ and $(1,Y'+\Delta_i)$. Their last outputs are complementary for truth and equal for error. To invert a true label $(Y',u)$ read both stored answers. Choose side zero if $u=f_i(Y')$ and side one otherwise. The answer at the chosen seed is already available, so this recovers the entire record without knowing the true bit.

\lead{From bits to polynomials.}Concatenate the $3D\ell$ bit labels. The number $t$ of possible labels is a power of two and equals the number of seed tuples. Truth gives a permutation. For a fixed wrong polynomial, each of at least $2D$ wrong bits halves the image independently. The image fraction for the union over all wrong polynomials is at most $2^D 2^{-2D}=2^{-D}$.

\lead{Fixed readings.}We again have two types of packets. For any fixed composite seed, read its stored answers to test a specified record. For a fixed test and composite label, read both candidate answers at each query to invert the label. We take the union of these pairs of readings over the queries. The list is fixed before any side bit is known and uses only $6D\ell$ stored answers.

As $\log N_0=O(z^2)$, each query uses $2^{O((\log z)^2)}$ seed and stored bits by~\ci{30}. Thus a record, a packet testing it at fixed seeds and a packet inverting a fixed label each use at most
\[
                      S=g\,2^{C_0\lceil\log\log x\rceil^2}
\]
bits for an absolute $C_0$, including the factor $3D\ell$. We may take $\log M,\log t\le S$. Choose $C$ so that $S\le g\sqrt W$. There are at most $(1+M)t$ packets. The union of the spans of all collections of at most $4h$ packets therefore has size at most
\[
                    (1+(1+M)t)^{4h}\,2^{4hS}=2^{O(hS)}.
\]
 These packets were specified on all of $\F_2^x$, independently of $w$. Since $hS=O(x^\theta/\sqrt W)=o(x)$, we can choose $w$ outside this union and then choose $v_*$.

\lead{Integral and moment costs.}Use the weighted graph of \ssx{G.3} with $k_0=Mt^h$ and $\ell_i=k_0/t^{i-1}$. By \lem{10} the integral cost is at least
\[
                      k_0/(2^{-g}+2^{-D})\ge k_0 2^{g-1}.
\]
Use \lem{63} with $V=\F_2^x$, $U=\ker w^\top$ and $\lambda=2^{-g}+2^{-D}\ge1/(2k_0)$. The simultaneous readings allow the correction $\Delta$ with $w^\top\Delta=1$ by linear algebra. Linearity gives the legal sum and the two-seed inversion gives a full record. Thus the moment cost is at most $(2h+1)k_0$ and the gap is $\Omega(2^g/h)$.

\lead{Size and padding.}The root has $2^{x-1}$ choices and a prefix uses at most $hS$ bits, so $\log n_w=\Theta(x)$ and $\log k_0=O(hS)=o(x^\theta)$. The ports give $\log D_0\le2\log k_0+O(\log x)=o(x^\theta)$. Since $M$ and $t$ are powers of two, $p=x-\log k_0$ is a nonnegative integer. Apply \eqn{11} and reuse the moments as in \ssx{G.3}. This gives exactly $2^x$ terminals and height $D_0+p\le2^{x^\theta}$. The log gap is at least $g-O(\log h)\ge x^\theta/(4rW)$ eventually. The fixed-power conclusion follows since $W=x^{o(1)}$.\done

\lead{An alternative using \lem{34}.}The fixed-power conclusion also follows without the encoding of~\ci{30}. Take $\nu=\lceil z^{1/3}\rceil$, $a=\lceil x^{1/\nu}\rceil$ and $W=2^{Cz^{2/3}\log(2z)}=x^{o(1)}$. Use $x$ distinct monomials with exponents in $\{0,\ldots,a-1\}^\nu$, tests with $\nu$ coordinates and $D=2g\nu a$. The fraction of tests allowing all true answers is at most $\nu(a-1)2^{-2g}\le 2^{-g}$. Since $\log a=O(z^{2/3})$, $\ell=O(z)$ and $\log N_0=O(z^{4/3})$, \lem{34} gives $3D\ell\log t_0=g\,2^{O(z^{2/3}\log(2z))}\le g\sqrt W$ for large $C$, absorbing constant factors. For each coloring the stored parities are linear. The address and first output fix the two candidate records. Read both and use the same inversion.

Here $t$ need not be a power of two. Retain $k_1=2^{\lfloor\log k_0\rfloor}$ demands, keeping all purchases and the original $k_0$ for the ports. The flows restrict to these demands. By \lem{10} the integral cost is still at least $k_1 2^{g-1}\ge k_0 2^{g-2}$. Use $p=x-\log k_1$ in \eqn{11}.

\sub{G.6}{One lower bound for cuts and flows}

A feasible cut solution supports a unit flow to each terminal. We show that even the higher purchase moments can be shared by cut Lasserre and flow Sherali--Adams. We use the two formulations with indegree bounds in \ssx{G.2}. The flow formulation is the one in~[\ct{30}, Section~18.1].

\stat{67}{Theorem 67}{There is an absolute $a>0$ with the following property. Fix $0<\theta\le1$. For each sufficiently large integer $x$, set $r=\lfloor2^{a x^\theta}\rfloor$ and $d=r+1$. There is a unit-cost layered digraph with $k=2^x$ terminals, $\log n=\Theta(x)$, height at most $2^{x^\theta}$ and maximum total degree three, with the root first and all terminals last. On this graph a distribution on Boolean purchases has expected cost at most $2^{-a x^\theta}\OPT$. Its moments through degree $2d$ satisfy $r$ rounds of cut Lasserre and extend to $2d-1$ rounds of flow Sherali--Adams.}

\noindent In particular the gap holds even if we impose both systems and equate every shared moment. Only the cut system tests positive semidefiniteness. Individual samples can violate cuts. On these graphs $O_\theta(x^\theta/\log x)$ rounds of flow Lasserre suffice for a polylogarithmic gap by \thm{62}. For both cut hierarchies and for flow Sherali--Adams the threshold is $2^{\Theta(x^\theta)}$ rounds. Indeed, squaring products of literals gives the cut Sherali--Adams lower bound, and \thm{62} gives the upper bounds.

\lead{Proof plan.}We start from a four-transition example in which a random path to each terminal uses just two paid arcs. We route the few terminals of a local query through distinct copies. Buying the two arcs of a route could reveal its presence even after the terminal is forgotten. \lem{69} compensates for this change by adjusting the distribution on the observed arcs before buying the route. At merges, parity hides which entrance the route uses. The same merges give many independent chances to enter a cut.

\lead{Words and pairs.}We use a product instance of the Zosin--Khuller construction~\ci{53} in the form of Li and Laekhanukit~[\ct{36}, Section~3].

\stat{68}{Lemma 68}{For each integer $B\ge1$ put $k_0=16^B$ and $m=15^B$. There is a layered graph of order $2^{O(B)}$ with four transitions and $k_0$ terminals. It has a feasible fractional flow solution of cost $F=2k_0$ with all purchases $1/m$ and
\[
                   \OPT\ge (5/4)^{B/2} F .
\]
Every root-to-terminal path has exactly two paid arcs. Prices are integers in $[0,k_0]$ and agree within each transition.}

\pf The root is in layer zero. Layers one and four are separate copies of $[16]^B$. Between them put two copies of the tuples $S=(S_1,\ldots,S_B)$ of unordered pairs of distinct letters. Write $a\in S$ when $a_i\in S_i$ for every $i$. The arcs and their prices are
\[
 s\xrightarrow{\ m\ }a\xrightarrow{\ 0\ }S\xrightarrow{\ 2^B\ }S'
      \xrightarrow{\ 0\ }y,\qquad a\in S,\quad y\in S,
\]
where $S'$ is the twin of $S$. There are $120^B$ tuples.

For each terminal $y$ choose uniformly among the $m$ words $a$ differing from $y$ in every coordinate and take $S_i=\{a_i,y_i\}$. These paths are arc-disjoint for fixed $y$, since $S$ and $y$ determine $a$. Buy $1/m$ on every arc. The four nonroot layers have indegrees $1,2^B,1,m$, respectively, so the indegree bounds hold. The cost is
\[
                 F=(16^B m+120^B2^B)/m=2k_0 .
\]

In an integral solution keep the union of one path to each terminal. Keep one reachable parent $a(S)$ for each used middle arc $SS'$ and assign each terminal to one such arc reaching it. Write $u$ for the number of distinct retained parents and $v$ for the number of used middle arcs. Let $j(y)$ count agreements between $y$ and the parent of its assigned arc. Integral paths may have any number of agreements.

For a fixed parent the sum of $3^{j(y)}$ over its assigned terminals is at most $(3+15)^B$, by allowing every word. For a fixed middle arc the sum of $3^{-j(y)}$ over its assigned terminals is at most $(1/3+1)^B$, since each pair offers one agreement and one disagreement with its fixed parent. By Cauchy--Schwarz,
\[
 k_0^2\le \Big(\sum_y3^{j(y)}\Big)\Big(\sum_y3^{-j(y)}\Big)
       \le u\,18^B\,v(4/3)^B=uv\,24^B .
\]
Thus the cost is at least $15^B u+2^B v\ge2\sqrt{30^Buv}\ge F(5/4)^{B/2}$.\done

\lead{Opening the gates of a path.}A \textbf{gate} is the bit buying a paid arc. We identify a gate configuration with its set of open gates. Let $q\ge1$ be an integer and $m\ge32q^3$. Define a reference law $\mu$ on any finite set of gates. Choose one common bias, taking $p=1/(2q)$ with probability $\alpha=32q^3/m$ and a fixed $p_0\in[0,p]$ otherwise. Given the bias, open the gates independently at that rate. Write $\mu_D$ for the restriction to $D$.

\stat{69}{Lemma 69}{Let $H$ be a random set of at most two gates, each gate belonging to $H$ with probability at most $1/m$. There are consistent laws $\eta_D$ on subsets of $D$, for all $|D|\le q$, such that if $W$ has law $\eta_D$ independently of $H$, then $W\cup(H\cap D)$ has law $\mu_D$.}

\pf Let $T_D$ act on column vectors of probabilities by adjoining an independent $H\cap D$ to the sampled subset of $D$. We solve
\begin{equation}\tag{\hypertarget{dst.equation.18}{18}}
                              T_D\eta_D=\mu_D .
\end{equation}
Put $h=\Pr(H\cap D\ne\varnothing)\le q/m$. Write $T_D=(1-h)I+U$, where $U$ accounts for the outcomes hitting $D$, with their original probabilities. For a pattern $W\subseteq D$ of size $j$,
\[
       \mu_D(W)\ge \tfrac12\alpha p^j,\qquad
       (U\mu_D)(W)\le h p^{j-2}\le \tfrac14\mu_D(W).
\]
Indeed $(1-p)^q\ge1/2$. For fixed $H$ hitting $D$, producing $W$ requires that all gates of $W\setminus H$ were already open. This has probability at most $p^{j-2}$ under either bias, a trivial bound for $j<2$. Thus $(U\mu_D)(W)/\mu_D(W)\le2q/(m\alpha p^2)=1/4$.

The map only adds gates, so the system is triangular in order of increasing cardinality, with diagonal at least $1-h\ge1/2$. Inductively suppose $0\le\eta_D(V)\le2\mu_D(V)$ for $V\subsetneq W$. Their contribution at $W$ is at most $2(U\mu_D)(W)\le\mu_D(W)/2$. Subtracting it in \eqn{18} and dividing by the diagonal proves the same bounds at $W$. The solution has mass one since $T_D$ preserves mass. Restriction to $D'\subseteq D$ commutes with adjoining the same random set $H$, so uniqueness gives consistency.\done

\sub{G.7}{Proof of Theorem 67}
Put $q=2d+2$ and $L=8d$. Take $q$ copies of the graph of \lem{68} with $m=15^B\ge32q^3$. Connect a new root to the copy roots by an outward binary tree. For each terminal join its $q$ copies by an inward binary tree ending at this terminal. Use depth $\lceil\log q\rceil$ for all leaves of all these trees, pruning unused branches but keeping unary steps.

In each copy use the trees and connectors of \lem{11}, with common depths. Omit the inward tree at the copy root and the outward tree at each terminal copy. A paid arc $e$ of price $c_e$ becomes a private path of $Pc_e$ unit arcs between its ports. Its gate buys the entire path or none of it. Free arcs become single fixed unit arcs. All outward arcs and connectors are fixed.

\lead{Switches.}At \emph{every} inward binary merge, including those in the final trees, put $L$ successive switches on two tracks. A switch has all four arcs from its two inputs to its two outputs. Its bit buys the straight or the crossed matching. Between successive switches use one fixed arc per track. From the last switch only track zero continues, by a fixed arc to the merge output. The bought matchings carry input $i$ to this output exactly when the parity of the $L$ bits is $i$. A unary step is a fixed path of the same length $2L$.
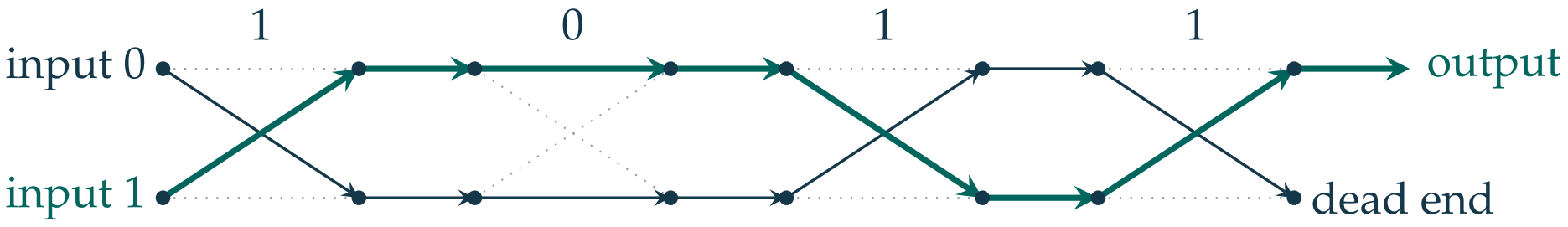
\begin{figure}[ht]

\centerline{\begin{tikzpicture}[x=40pt,y=29pt,>=stealth,
     pass/.style={->,teal,line width=1.35pt},other/.style={->,navy,line width=.65pt},
     off/.style={dotted,black!40,thin},font=\small]
\foreach \i/\bit/\inrow/\outrow in {0/1/0/1,1/0/1/1,2/1/1/0,3/1/0/1}{
  \pgfmathsetmacro{\A}{1.75*\i}
  \pgfmathsetmacro{\B}{\A+1.1}
  \node[navy,above] at (\A+.55,1.09) {$\bit$};
  \draw[off] (\A,\inrow) -- (\B,1-\outrow);
  \draw[off] (\A,1-\inrow) -- (\B,\outrow);
  \draw[other] (\A,1-\inrow) -- (\B,1-\outrow);
  \draw[pass] (\A,\inrow) -- (\B,\outrow);
  \draw[pass] (\B,\outrow) -- (\A+1.75,\outrow);
  \ifnum\i<3 \draw[other] (\B,1-\outrow) -- (\A+1.75,1-\outrow);\fi
  \foreach \j in {0,1} {
    \fill[navy] (\A,\j) circle (1.65pt);
    \fill[navy] (\B,\j) circle (1.65pt);
  }
}
\node[left,navy] at (0,1) {input $0$};
\node[left,teal] at (0,0) {input $1$};
\node[right,teal] at (7,1) {output};
\node[right,navy] at (6.35,0) {dead end};
\end{tikzpicture}}
\caption{A merge with four switches. Solid arcs are bought. The highlighted path starts on track one. The bits have odd parity. Under the uniform law on odd strings any three bits are independent and fair.}
\end{figure}

Let $P$ be the number of arcs outside the private paths. All arcs now cost one. Switch inputs have one predecessor and two successors, and outputs have two predecessors and at most one successor. The fixed arcs separate consecutive merges. Thus the maximum total degree is three and the root has outdegree at most two. Common depths, equal merge lengths and uniform prices within transitions preserve layering.

Project one path per terminal and take their union in the base graph. Each distinct paid arc in the union requires a complete private path in some copy. Hence the integral cost is at least $P\OPT$, where $\OPT$ refers to the base graph.

\lead{The purchase distribution.}Buy all fixed arcs. Sample the gates independently across copies from $\mu$ in \lem{69} with $p_0=4d/m\le 1/(2q)$. Independently give each switch a fair bit.

\lead{Extension to flows.}For any query of at most $q$ variables, assign the terminals whose flows are queried uniformly to distinct copies. Call these terminals marked. In each copy let $D$ consist of the gates read by queried purchases, counting each gate once.

For a marked terminal $y$ sample its base path as in \lem{68}. Its two paid gates form a set $H$ satisfying \lem{69}, since each paid arc is used with probability at most $1/m$. In its copy sample $W$ from the corresponding $\eta_D$ independently of the path. Open all gates of the path and report $W\cup(H\cap D)$ on $D$. In unassigned copies use $\mu_D$. Make these choices independently across copies given the assignment. We need only the small marginals of $\eta$, even though $\mu$ is a global law.

Extend each sampled path from the common root through its copy and final tree. At every merge it uses, choose a uniform string of $L$ bits with parity equal to the input track. Make these choices independently and keep unused switches independent and fair. Different routes use disjoint merges, since they use distinct copies and distinct final trees. They may share fixed outward arcs. Report flows as path indicators and switch purchases by the selected matchings.

\lead{Consistency.}Deleting observations while the marked set stays fixed uses restriction in \lem{69} and restriction of the same paths. When a terminal loses its last flow observation, fix the assignment and the other routes. At each merge used by the forgotten route the remaining queries read at most $q<L$ bits, independent and fair under either parity. Other flows read no bits there. Thus these switch observations are independent of the forgotten path. Averaging over the path restores $\mu_D$ by \eqn{18}, even with its copy fixed. The surviving assignment is uniform. Dropping all marks recovers the purchase law on the queried variables.

Any $2d-1$ literals and one row of the flow system involve at most $(2d-1)+3=q$ variables by the degree bound. Their common law satisfies the row pointwise. Each route is bought and complete, and each switch buys one entrance per output. Only flows require conservation. A bought arc need not have a bought predecessor. Taking expectations gives all lifted rows with purchase moments agreeing through degree $2d$.

\lead{Cuts.}Fix $U$ containing a terminal and excluding the root. A fixed entering arc suffices. Otherwise suppose some merge has its output inside and an input outside. Let $a_i,b_i$ count the inputs and outputs in $U$ at its $i$th switch. If $b_i>a_i$, either matching enters. Otherwise the fixed arcs imply
\[
                1\ge a_1\ge b_1\ge a_2\ge b_2\ge\cdots\ge a_L\ge b_L\ge1 .
\]
All counts equal one. Exactly one matching per switch enters, giving $L$ independent fair trials.

If no merge has output inside and an input outside, fix one copy. Tracing the final tree backwards puts the terminal copy inside $U$. The initial outward tree puts the copy root outside. Represent them by their inward and outward tree roots, respectively, and internal vertices by the points just after their connectors. The representatives in $U$ define a base cut. Each entering arc has tail port outside by the fixed outward arcs and head port inside by backward tracing. A free crossing would give a fixed entrance. Thus at least $m$ paid arcs cross by unit flow with capacities $1/m$. Choose one entering arc on each of their private paths. Their purchases read distinct gates.

\lead{The square test.}Condition on the bias in each copy. The bits are now independent. Unless an entrance is certain, we have independent indicators $Z_i$ of distinct entering purchases. Their sum $S$ has mean $M\ge4d$, since $L/2=mp_0=4d$. A switch bit may be complemented to use $Z_i$ as its coordinate. Fix all other bits. A purchase polynomial $Q$ of degree at most $d$ still has degree at most $d$, even when several purchases read one bit.

Put $p_i=\mathbb E Z_i$, $Q_i=Q|_{Z_i=1}$. Multiply $Q^2\le2Q_i^2+2(Q-Q_i)^2$ by $p_i$ and sum to get
\[
 M\mathbb E Q^2\le 2\mathbb E[S Q^2]+2\sum_i\mathbb E\operatorname{Var}_i Q
             \le 2\mathbb E[S Q^2]+2d\mathbb E Q^2 .
\]
Indeed $p_i\mathbb E Q_i^2=\mathbb E[Z_i Q^2]$ and $p_i\mathbb E(Q-Q_i)^2=\mathbb E\operatorname{Var}_i Q$ by varying bit $i$ alone. Expand $Q$ in the orthogonal basis of products of centered bits. The variance sum counts the squared norm of each term once per bit in its support, hence at most $d$ times. Thus $\mathbb E[SQ^2]\ge d\mathbb E Q^2$. Averaging and adding the other entering purchases proves the cut test. All remaining purchase constraints hold pointwise and the moment matrix comes from the global distribution.

\lead{Cost and parameters.}Each gate opens with probability at most $\alpha p+p_0=(16q^2+4d)/m$. Since $\sum_e c_e=mF$, the expected cost is at most $P[1+qF(16q^2+4d)]$.

The trees, switches and hence $P$ have size polynomial in $2^B$ and $q$, as does the order $n_0$ after subdivision. By \lem{68}, for $c=\tfrac12\log(5/4)>0$ and a suitable absolute $C\ge1$ we have $\log n_0\le C(B+\log q)$ and $\log(\mathrm{gap})\ge cB-C\log q$. Put $B=\lfloor\epsilon x^\theta\rfloor$. Choose $\epsilon>0$ small and then $a>0$ small enough that
\[
   C(\epsilon+a)<1/2,\qquad 3a<\epsilon\log 15,\qquad (C+2)a<c\epsilon .
\]
As $\log q=ax^\theta+O(1)$, eventually $m\ge32q^3$, the order is at most $2^{x^\theta/2}$ and the gap at least $2^{2a x^\theta}$.

Apply \eqn{11} with $b=x-4B\ge0$ padding levels to get $2^x$ terminals. Reuse identical purchase and flow variables in corresponding positions of the $2^b$ copies. Buy the connecting arcs. Outside its own copy each commodity uses its fixed prefix and is zero elsewhere. This substitution preserves polynomial degree and the flow tests as in \ssx{G.3}. A cut containing a terminal and lacking a fixed entrance restricts to a terminal cut in the copy containing that terminal.

Both the optimum and the expected cost transform as $A\mapsto 2^b A+2^{b+1}-2$. Since the expected cost is at least one, the gap decreases by at most a factor three and is at least $2^{a x^\theta}$ eventually. The height is at most $x+2^{x^\theta/2}\le2^{x^\theta}$ for large $x$, and $\log n=\Theta(x)$.\done

\sub{G.8}{Budgeted coverage at diameter three}
Here we maximize the number of groups met by a connected set containing $s$ within a given budget. Ignore empty groups and vertices outside the component of $s$. The group of $s$, if any, is credited upon buying $s$. We assume the root is affordable.

\stat{70}{Theorem 70}{For disjoint groups of leaves and either diameter at most three or root eccentricity at most two, a deterministic polynomial-time algorithm attains a fraction $1-1/e$ of optimum coverage without exceeding the budget. This is best possible unless $\mathrm{P}=\mathrm{NP}$. For arbitrary disjoint groups at root eccentricity at most one the problem is solvable exactly in polynomial time.}

\noindent We give the unit-profit assignment argument here. For a matroid rank extension see our manuscript in preparation~\ci{8}. In Generalized Maximum Coverage~\ci{17}, opening a facility $v$ costs $f_v$ and assigning a group $g$ to it costs $a_{vg}$, possibly infinite. All finite costs are nonnegative rationals. We count distinct groups assigned to open facilities within budget $B$.

\stat{71}{Lemma 71}{A deterministic polynomial-time algorithm assigns at least a fraction $1-1/e$ of the optimum number of groups within budget.}
\pf Reserve a fixed number of assignments at three guessed facilities. Keep the facilities fixed but allow the reserved groups to change after every purchase. This permits assignments outside the triple to use groups currently reserved.

\lead{Initialization.}Enumerate all sets of at most three facilities. For each affordable set open it and take the groups in order of their cheapest assignment costs until no more fit. Keep the best feasible result over these and all subsequent trials.

For a triple $T$ guess the total number $\ell$ of groups it serves, trying every integer from three to the number of groups. Put $t=\lfloor\ell/3\rfloor$, $p_g=\min_{v\in T}a_{vg}$ and $p(A)=\sum_{g\in A}p_g$. If $Z$ is the set committed outside $T$, keep a minimizing reservation $A$ in
\[
 F(Z)=\min\{p(A): |A|=\ell,\ A\cap Z=\varnothing\}.
\]
Start with $Z=\varnothing$ and pay $C_0=\sum_{v\in T}f_v+F(\varnothing)$. Skip infeasible trials.

\lead{Greedy step.}Among $v\notin T$ and $X$ disjoint from $Z$ with $1\le |X|\le t$, minimize the finite cost per new group
\[
 \frac{\Delta(v,X)}{|X|},\qquad
 \Delta(v,X)=f_v+\sum_{g\in X}a_{vg}+F(Z\cup X)-F(Z).
\]
Stop if there is no move or this move exceeds the remaining budget. Otherwise pay the charge, assign $X$ to $v$, add $X$ to $Z$ and recompute $A$. All charges are nonnegative. The changes in $F$ telescope and paying the opening on every use only overestimates cost. The count $\ell+|Z|$ increases by $|X|$ even when $X$ meets the previous reservation.

\lead{Implementation.}For each $v$ scan the groups outside $Z$, recording the minimum cost for each pair of counts assigned to $v$ and $T$, bounded by $t$ and $\ell$. Initially only $(0,0)$ is feasible at cost zero. Skip a group or raise one count at cost $a_{vg}$ or $p_g$, respectively. The entry $(j,\ell)$ gives the minimum combined assignment cost for $|X|=j$. Each accepted move increases the count, so the total work is polynomial.

\lead{Exchange.}Fix an optimum of value $M$. Assign each covered group once and drop unused facilities. Initialization handles at most three facilities. Otherwise let $T$ be the three largest by count, $S$ their assigned groups, $\ell=|S|$ and $R$ the remaining optimum groups. Each outside facility serves at most $t=\lfloor\ell/3\rfloor$. Write $L=B-C_0\ge0$.

At count $q=\ell+|Z|<M$ let $m=M-q$. Choose $m$ groups $Y$ from $R\setminus Z$ using as few members of the current reservation $A$ as possible. This is possible since $|R|=M-\ell$. At least $m$ optimum groups lie outside $A\cup Z$. Thus
\[
 |Y\cap A|=\max\{0,m-|R\setminus(A\cup Z)|\}\le |S\setminus(A\cup Z)|.
\]
Match $U=Y\cap A$ injectively to $S\setminus(A\cup Z)$ and write $D'$ for the image.

Partition $Y$ by optimum facility. Each nonempty part $X$ is an allowed move from the same state. Replace $X\cap A$ in the reservation by its partners. These partners lie outside $A\cup Z\cup Y$ and are distinct over all parts. Thus
\[
 \sum_X \big(F(Z\cup X)-F(Z)\big)
    \le p(D')-p(U)\le p(S)-F(\varnothing).
\]
For the second inequality compare the initial reservation with $(S\setminus D')\cup U$. The openings and assignments of the parts cost at most $B-\sum_{v\in T} f_v-p(S)$, since each outside optimum facility occurs only once. Thus the charges total at most $L$ for total gain $m$. The greedy price per new group is at most $L/m$.

\lead{Stopping.}If $L=0$ the trial reaches $M$ at no further cost. Otherwise a greedy move of charge $\Delta$ gains at least $m\Delta/L$ groups. It leaves a deficit of at most $m(1-\Delta/L)\le m\exp(-\Delta/L)$. Count the first rejected move just in this analysis. If the trial stopped below $M$, the exchange guarantees such a move and the charges including it exceed $L$. Multiplying the bounds from the initial deficit $M-\ell$ gives deficit at most $(M-\ell)/e$ with this move included. Deleting it loses at most $t$ groups. The final count is at least
\[
 M-(M-\ell)/e-t\ \ge\ (1-1/e)M,
\]
since $3t\le\ell$. This proves \lem{71}.\done

\lead{Proof of \thm{70}.}For root eccentricity at most one, buy cheapest group members in increasing order of cost. Disjointness gives optimality. This also treats graphs of order at most two. For leaf groups let $P$ consist of the parents of all remaining members.

If every parent is $s$ or adjacent to $s$, run the facility algorithm from the start $\{s\}$. Otherwise $P$ is a clique by \ssx{G.1}. In this case run it only from affordable starts reaching a parent, trying a cheapest $s$--$p$ path for each $p\in P$. Keep $\{s\}$ separately as a feasible answer in case no further group can be met.

In each trial every parent belongs to the start or is adjacent to it. Open parents at their unpaid costs and assign groups at the prices of their cheapest leaves there. Compare with an optimum meeting a remaining group. In the clique case follow a path in it to a chosen leaf up to the first parent in $P$. This prefix has no internal parent in $P$ or group leaf. The trial for its endpoint pays at most the price of the prefix. In the other case use just $s$ as the prefix. The unpaid parents and one chosen leaf per remaining group met by the optimum fit the residual budget. Apply \lem{71}. Crediting the group of $s$, if any, preserves the guarantee.

For hardness use the split graph in \ssx{G.1} for Max $b$-Cover on $K$ elements. Charge $K$ per set vertex and one elsewhere. With budget $1+bK+K$ any $b$ sets and one leaf per covered element fit. Buying $b+1$ sets leaves nothing for a leaf. The optimum coverage is preserved, so Feige's bound~\ci{23} applies.\done

\par\bigskip\phantomsection\pdfbookmark[1]{AI disclosure}{disclose}
\noindent{\color{navy}\large\bfseries AI disclosure}\par\nobreak\smallskip
\noindent We used large language models to develop proof strategies, test arguments, search for counterexamples, and revise the exposition. The authors are responsible for checking the mathematical arguments and take full responsibility for the results and their presentation.

\clearpage
\begingroup
\renewcommand{\refname}{\color{navy}References}
\pdfbookmark[1]{References}{refs}
\fontsize{9.85}{11.7}\selectfont

\endgroup


\begin{thebibliography}{99}
\markboth{References}{References}
\interlinepenalty=10000
\setlength{\itemsep}{2pt}\setlength{\parskip}{0pt}\setlength{\parsep}{0pt}
\bibitem{r1}\hypertarget{dst.cite.r1}{}B. Alon, A. Beimel, and O. Lasri. Simplified PIR and CDS protocols and improved linear secret-sharing schemes. In TCC 2025, Part II, 365--398. See also ePrint 2024/1599.
\bibitem{r2}\hypertarget{dst.cite.r2}{}O. Asher, Y. Dinitz, S. Dolev, L. Raviv, and B. Schieber. The Steiner shortest path tree problem. arXiv:2509.06789, 2025.
\bibitem{r3}\hypertarget{dst.cite.r3}{}Y. Azar, D. Panigrahi, and O. Vardi. Approximation barriers for Directed Steiner Tree, Santa Claus, and unrelated machine makespan. arXiv:2612.30711, 2026.
\bibitem{r4}\hypertarget{dst.cite.r4}{}E. Bamas, B. Laekhanukit, S. Li, and L. Rohwedder. Improving the state-of-the-art for Directed Steiner Tree is not harder than for Santa Claus or Directed Telephone Multicast. arXiv:2612.28993, 2026.
\bibitem{r5}\hypertarget{dst.cite.r5}{}A. Belgi and Z. Nutov. Formulation size and integer variables for Directed Steiner Tree and Group Steiner Tree. Manuscript in preparation.
\bibitem{r6}\hypertarget{dst.cite.r6}{}A. Belgi and Z. Nutov. Group Steiner Tree and Directed Submodular Orienteering. arXiv:2612.31745v1, 2026.
\bibitem{r7}\hypertarget{dst.cite.r7}{}A. Belgi and Z. Nutov. Sharing subproblems in rounding for Directed Steiner Tree. Manuscript in preparation.
\bibitem{r8}\hypertarget{dst.cite.r8}{}A. Belgi and Z. Nutov. Sharp approximation thresholds for budgeted Steiner trees of bounded depth. Manuscript in preparation.
\bibitem{r9}\hypertarget{dst.cite.r9}{}A. Belgi and Z. Nutov. Superpolylogarithmic hardness of approximation for Directed Steiner Tree and Node-Weighted Group Steiner Tree. arXiv:2612.31515v1, 2026.
\bibitem{r10}\hypertarget{dst.cite.r10}{}A. Biniaz, A. Maheshwari, and M. Smid. On the hardness of full Steiner tree problems. Journal of Discrete Algorithms 34, 118--127, 2015.
\bibitem{r11}\hypertarget{dst.cite.r11}{}R. D. Carr, S. Doddi, G. Konjevod, and M. V. Marathe. On the red-blue set cover problem. In SODA, 345--353, 2000.
\bibitem{r12}\hypertarget{dst.cite.r12}{}P. Chalermsook, S. Das, B. Laekhanukit, and D. Vaz. Beyond metric embedding: Approximating group Steiner trees on bounded treewidth graphs. In SODA, 737--751, 2017.
\bibitem{r13}\hypertarget{dst.cite.r13}{}M. Charikar, C. Chekuri, T.-Y. Cheung, Z. Dai, A. Goel, S. Guha, and M. Li. Approximation algorithms for directed Steiner problems. Journal of Algorithms 33(1), 73--91, 1999.
\bibitem{r14}\hypertarget{dst.cite.r14}{}C. Chekuri, M. T. Hajiaghayi, G. Kortsarz, and M. R. Salavatipour. Approximation algorithms for node-weighted buy-at-bulk network design. In SODA, 1265--1274, 2007.
\bibitem{r15}\hypertarget{dst.cite.r15}{}C. Chekuri, R. Jain, S. Kulkarni, D. W. Zheng, and W. Zhu. From Directed Steiner Tree to Directed Polymatroid Steiner Tree in planar graphs. In ESA, 42:1--42:19, 2024.
\bibitem{r16}\hypertarget{dst.cite.r16}{}Q. Chen and W. Zhu. Almost tight approximation algorithm for Group Steiner Tree. arXiv:2612.22755, 2026.
\bibitem{r17}\hypertarget{dst.cite.r17}{}R. Cohen and L. Katzir. The generalized maximum coverage problem. Information Processing Letters 108(1), 15--22, 2008.
\bibitem{r18}\hypertarget{dst.cite.r18}{}M. Cygan, G. Kortsarz, and B. Laekhanukit. On subexponential running times for approximating directed Steiner tree and related problems. arXiv:1811.00710, 2018.
\bibitem{r19}\hypertarget{dst.cite.r19}{}G. D'Angelo and E. Delfaraz. An approximation algorithm for the connected maximum coverage problem in directed graphs. arXiv:2504.07725, revised August 2026.
\bibitem{r20}\hypertarget{dst.cite.r20}{}E. D. Demaine, M. Hajiaghayi, and P. N. Klein. Node-weighted Steiner tree and group Steiner tree in planar graphs. In ICALP, LNCS 5555, 328--340, 2009.
\bibitem{r21}\hypertarget{dst.cite.r21}{}I. Dinur and D. Steurer. Analytical approach to parallel repetition. In STOC, 624--633, 2014. arXiv:1305.1979v3.
\bibitem{r22}\hypertarget{dst.cite.r22}{}Z. Dvir and S. Gopi. 2-server PIR with subpolynomial communication. Journal of the ACM 63(4), Article 39, 2016.
\bibitem{r23}\hypertarget{dst.cite.r23}{}U. Feige. A threshold of $\ln n$ for approximating set cover. Journal of the ACM 45(4), 634--652, 1998.
\bibitem{r24}\hypertarget{dst.cite.r24}{}Z. Friggstad and R. Mousavi. An $O(\log k)$-approximation for Directed Steiner Tree in planar graphs. In ICALP, LIPIcs 261, 63:1--63:14, 2023.
\bibitem{r25}\hypertarget{dst.cite.r25}{}N. Garg, G. Konjevod, and R. Ravi. A polylogarithmic approximation algorithm for the group Steiner tree problem. Journal of Algorithms 37(1), 66--84, 2000.
\bibitem{r26}\hypertarget{dst.cite.r26}{}R. Ghuge and V. Nagarajan. Quasi-polynomial algorithms for submodular tree orienteering and directed network design problems. Mathematics of Operations Research 47(2), 1612--1630, 2022.
\bibitem{r27}\hypertarget{dst.cite.r27}{}P. Gopalan. Constructing Ramsey graphs from Boolean function representations. Combinatorica 34(2), 173--206, 2014.
\bibitem{r28}\hypertarget{dst.cite.r28}{}F. Grandoni, B. Laekhanukit, and S. Li. $O(\log^2 k/\log\log k)$-approximation algorithm for directed Steiner tree: A tight quasi-polynomial time algorithm. SIAM Journal on Computing 52(2), STOC19-298--STOC19-322, 2023.
\bibitem{r29}\hypertarget{dst.cite.r29}{}V. Grolmusz. Superpolynomial size set-systems with restricted intersections mod 6 and explicit Ramsey graphs. Combinatorica 20(1), 71--86, 2000.
\bibitem{r30}\hypertarget{dst.cite.r30}{}M. Hajiaghayi and C. Yun. Tight approximation bounds for Group Steiner Tree and Directed Steiner Tree. arXiv:2612.22610v2, 2026.
\bibitem{r31}\hypertarget{dst.cite.r31}{}E. Halperin and R. Krauthgamer. Polylogarithmic inapproximability. In STOC, 585--594, 2003.
\bibitem{r32}\hypertarget{dst.cite.r32}{}J. Håstad. Some optimal inapproximability results. Journal of the ACM 48(4), 798--859, 2001.
\bibitem{r33}\hypertarget{dst.cite.r33}{}C. S. Helvig, G. Robins, and A. Zelikovsky. An improved approximation scheme for the group Steiner problem. Networks 37(1), 8--20, 2001.
\bibitem{r34}\hypertarget{dst.cite.r34}{}B. Laekhanukit. Approximating directed Steiner problems via tree embedding. In ICALP, LIPIcs 55, 74:1--74:13, 2016.
\bibitem{r35}\hypertarget{dst.cite.r35}{}B. Laekhanukit. On the integrality gap of directed Steiner tree LPs with relatively integral solutions. arXiv:2412.10744v3, 2025.
\bibitem{r36}\hypertarget{dst.cite.r36}{}S. Li and B. Laekhanukit. Polynomial integrality gap of flow LP for directed Steiner tree. In SODA, 3230--3236, 2022.
\bibitem{r37}\hypertarget{dst.cite.r37}{}W. Li. The time complexity of constant-factor approximation for Santa Claus. Hexagon 2612.03787v1, 2026.
\bibitem{r38}\hypertarget{dst.cite.r38}{}X. Li. What does the refutation of the Exponential Time Hypothesis mean for learning theory? Hexagon 2610.00613v2, 2026.
\bibitem{r39}\hypertarget{dst.cite.r39}{}Y. Liu. Logarithmic-query information-theoretic PIR and short-key full-threshold distributed point functions from PRGs. Hexagon 2612.03547v2, 2026.
\bibitem{r40}\hypertarget{dst.cite.r40}{}C. Lund, L. Fortnow, H. Karloff, and N. Nisan. Algebraic methods for interactive proof systems. Journal of the ACM 39(4), 859--868, 1992.
\bibitem{r41}\hypertarget{dst.cite.r41}{}W. Mader. Existenz $n$-fach zusammenhängender Teilgraphen in Graphen genügend großer Kantendichte. Abh. Math. Sem. Univ. Hamburg 37, 86--97, 1972.
\bibitem{r42}\hypertarget{dst.cite.r42}{}MIT Hardness Group, J. Brunner, E. D. Demaine, F. Frei, T. Gomez, M. Hecher, J. Li, and J. Lynch. ETH is dead, long live SH. arXiv:2611.02650v2, 2026.
\bibitem{r43}\hypertarget{dst.cite.r43}{}M. Naor, L. J. Schulman, and A. Srinivasan. Splitters and near-optimal derandomization. In FOCS, 182--191, 1995.
\bibitem{r44}\hypertarget{dst.cite.r44}{}Z. Nutov. Parameterized algorithms for node connectivity augmentation problems. In ESA, LIPIcs 308, 92:1--92:12, 2024.
\bibitem{r45}\hypertarget{dst.cite.r45}{}S. Ragavan. Doubly-efficient 2-server PIR with quasi-polylogarithmic communication. Hexagon 2612.01006v2, 2026.
\bibitem{r46}\hypertarget{dst.cite.r46}{}B. Reed and D. R. Wood. Forcing a sparse minor. arXiv:1402.0272, 2014.
\bibitem{r47}\hypertarget{dst.cite.r47}{}T. Rothvoß. Directed Steiner Tree and the Lasserre hierarchy. arXiv:1111.5473, 2011.
\bibitem{r48}\hypertarget{dst.cite.r48}{}N. Shah and V. Viswanathan (contributors). It Ain't Easy Being Santa Claus. Hexagon 2612.04013v1, 2026. Results generated by GPT-6.3 Astra under their supervision.
\bibitem{r49}\hypertarget{dst.cite.r49}{}R. E. Stearns and H. B. Hunt III. Power indices and easier hard problems. Mathematical Systems Theory 23(4), 209--225, 1990.
\bibitem{r50}\hypertarget{dst.cite.r50}{}S. Szeider. After ETH: the $k\times k$ Clique Hypothesis. Zenodo 23797196, version 4, 2026.
\bibitem{r51}\hypertarget{dst.cite.r51}{}R. Thomas and P. Wollan. An improved linear edge bound for graph linkages. European Journal of Combinatorics 26, 309--324, 2005.
\bibitem{r52}\hypertarget{dst.cite.r52}{}A. Zelikovsky. A series of approximation algorithms for the acyclic directed Steiner tree problem. Algorithmica 18(1), 99--110, 1997.
\bibitem{r53}\hypertarget{dst.cite.r53}{}L. Zosin and S. Khuller. On directed Steiner trees. In SODA, 59--63, 2002.
\end{thebibliography}
\end{document}